\documentclass[11pt]{article}

\usepackage[letterpaper,margin=2.0cm]{geometry}

\usepackage{graphicx}

\usepackage{booktabs}

\usepackage{longtable}

\usepackage{array}

\usepackage{hyperref}

\usepackage{xurl}

\makeatletter
\renewcommand{\@biblabel}[1]{#1.}
\makeatother

\usepackage{caption}

\begin{document}

{\Large\bfseries Disjointed aging-associated transcriptomic changes and local cell-type fraction shifts across mammals and invertebrates\par}\vspace{12pt}

Abolfazl Alipour\footnote{ORCID: 0000-0002-9757-8823. Correspondence: Abolfazl Alipour reza@kavoxlabs.com}

{\footnotesize Kavox Labs\par}

\section*{Abstract}

Aging is widely understood as a collection of processes that show up as a person gets older. A similar but distinct question is whether those processes share one uniform signature across different cell types, tissues, organs, and species. This question was tested from four angles: within-cell concentration of transcription on certain genes, agreement of gene changes across cell types, tissues, and species, changes in cell-type fractions, and whole-profile drift. We used data from maturity to old age in humans (30 to 97 years old) and mice (18 to 30 months), plus fly and worm. Within single cells, aging was associated with concentration of gene expression on fewer genes in human heart and blood: spread and stricter mature-silent ectopic counts fell in both, and Shannon entropy fell in blood. In the brain, the pattern did not hold: no overall change across 21 cell types. The one type with a significant change, microglia, went the other way in this exploratory single-cohort analysis, and the spread and mature-silent ectopic counts rose. Agreement of transcriptomic signatures within one tissue held in mouse, fly, and worm, but not in human. Agreement of transcriptomic signatures across different tissues of one species held only in fly. In mouse-human pairs, where cross-species analysis was possible, genes and functions went in opposite directions more often than chance allows. Single cell types showed age signal in mouse, human, fly, and worm, but the signal sat in a few types in each species except fly, where it was broad. Looking at cell type fractions across 577 fractions in mouse, human, fly, and worm (114 mouse, 285 human, 162 fly, 16 worm), 39 passed statistical tests with correction. Three mammalian cell types passed the prespecified internal sensitivity checks: in human brain, L6b glutamatergic neurons, oligodendrocytes, and oligodendrocyte precursor cells. None of the three obtained corrected statistical significance in the three smaller independent follow-up cohorts. Twenty fly cell types and one worm cluster, age-related stressed cells, also passed every check that could be run. Lastly, looking at the transcriptomic drift in aging, Hellinger distance of samples’ transcriptomic vectors showed no significant change in aging. Taken together, data suggests that aging acts locally: a few cell types change in share, and in heart and blood cells concentrate expression on fewer genes instead of growing noisier. Neither pattern repeats across organs or species. Our findings constrain transcriptomic uniformity but they do not rule out shared upstream processes behind the varied responses.

\section*{Introduction}

Whether aging runs one uniform transcriptional program across cell types, organs, and species remains unresolved. A uniform program would produce the same broad change in every cell type: weakened identity, off-program transcription, and a shared move away from the mature state. The alternative is heterogeneity, in which time-associated processes carry different weights in different tissues and cell types, so some types change, others do not, and directions differ. Universal transcriptomic hallmarks of mammalian aging have been claimed: Tyshkovskiy and colleagues report shared signatures across more than 11,000 transcriptomes from over 25 tissues in four mammals, with senescence, inflammation, and apoptosis genes rising and wound-healing, differentiation, and extracellular-matrix synthesis genes falling \cite{ref1}.

This paper tests the question in the mature-to-old window: mice aged 18 to 30 months, humans aged 30 years and older, flies aged 30 days and older, and worms aged 6 days and older. Prior work has not tested it in this window with this strictness. In human brain, Jeffries and colleagues found 124 genes falling across multiple cell types \cite{ref2}, but their donors span infancy to old age, so that shared fall cannot test the mature-to-old window. Single-tissue studies test one tissue at a time \cite{ref3,ref4}: they show whether aging differs by cell type within that tissue, but not whether the same response appears in other organs. Cross-species comparisons show divergence: in aging skeletal muscle, under 5 percent of enriched pathways are shared between mouse and human \cite{ref5}. No prior study tested the question under a strict operational definition of what would count as uniform.

The hallmarks framework lists twelve shared mechanisms of aging \cite{ref6}. It predicts shared upstream processes, but it does not predict a uniform transcriptomic readout: the hallmarks are interconnected, their relative contributions differ by cell type, and different genes can drive the same hallmark in different types. Antagonistic pleiotropy holds that genes favored for early-life benefit cause harm late in life \cite{ref7}. Disposable soma theory emphasizes allocation between reproduction and somatic maintenance \cite{ref8}. Neither makes a direct transcriptomic prediction, and both are compatible with heterogeneous associations. Hyperfunction theory emphasizes persistent or inappropriate biological activity after development, including mechanistic target of rapamycin (mTOR)-related activity \cite{ref9,ref10}. Continued growth signaling could produce a shared program, but the theory does not require a uniform transcriptomic readout, and it does not require expression to rise steadily with age.

Expression changes with age. A whole-blood meta-analysis of 14,983 people found 1,497 genes changing with age and built a transcriptomic age predictor whose gap from chronological age tracked blood pressure, cholesterol, glucose, and body mass \cite{ref11}. Whether that signal carries across species is a separate question. A mouse DNA methylation clock at 90 CpG sites detects calorie restriction and growth hormone effects in mice, but the sites that carry the signal differ between mouse and human \cite{ref12}. In RNA, a direct mouse-versus-human comparison of aging skeletal muscle found 2,760 age-associated genes in mouse but only 613 in human, with under 5 percent of enriched pathways shared \cite{ref5}. A multi-species analysis distinguishes universal, single-species, and tissue-specific transcriptomic biomarkers of aging, and warns that longevity signatures and aging signatures are not the same thing: signatures of long-lived species correlate positively with age-related change rather than reversing it \cite{ref13}.

Single-cell studies have reported cell-type-specific aging in worm \cite{ref14} and increased transcriptional variability in immune cells \cite{ref15}. Human aging signatures differ by cell type in pancreas \cite{ref3}. In mouse brain, aging follows a distinct transcriptional course in each cell population; some signatures are coordinated across types and others are cell-type-specific, at times in opposite directions \cite{ref16}. A re-analysis of the mouse atlas found 330 genes changing with age in over half of all tissue-cell types, forming a shared core that changes congruently alongside tissue- and cell-type-specific genes \cite{ref17}. In human brain, no neuron subtype is lost in non-pathological aging, yet 124 genes fall across multiple cell types, with 10 falling in all 13 types; most are housekeeping genes for translation and metabolism, while neuron-specific genes stay stable \cite{ref2}. That comparison used 7 elderly donors aged 70 and older versus 10 adult donors aged 15 to 49. In human lung, aging is concentrated in a few cell types: capillary and alveolar type II cells show the largest transcriptional change, and transcriptional entropy as defined by De Man and colleagues rises with age \cite{ref4}. Within a single human cell lineage, endothelial cells age differently by tissue and vascular bed, yet share a conserved pan-endothelial program of rising inflammation, declining angiogenesis, extracellular-matrix remodeling, and a p21-linked senescence program \cite{ref18}. Together, these studies show both a shared core and pervasive cell-type specificity.

One competing account holds that aging makes expression noisier rather than more concentrated. Enge and colleagues found transcriptional noise rising with age in human pancreas, with older islet endocrine cells showing increased noise and potential fate drift \cite{ref3}. But Ibanez-Sole and colleagues, testing seven aging datasets with several noise measures, found no consistent increase and concluded that increased transcriptional noise is not a universal hallmark of aging \cite{ref19}. The two results leave open whether per-cell expression grows noisier with age, concentrates on fewer genes, or does neither in a given tissue, which is what the first question below tests.

We test the hypothesis that, from maturity to old age, aging is local and plural. Local means only a few cell types change. Plural means different types change in different ways and directions. Four questions follow from it: whether per-cell expression concentrates on fewer genes rather than growing noisier and in which tissues, whether gene-level age changes agree across cell types, tissues, and species or agreement breaks as the comparison widens, whether cell-type fractions shift in only a few specific types or broadly, and whether the whole expression profile drifts away from a mature reference. Under the hypothesis, fractions shift in a few types, expression concentrates on fewer genes, and no uniform transcriptional response appears across cell types, organs, and species.

Four tests answer these questions. Within-cell concentration measures the narrowing of per-cell expression onto fewer genes. Agreement of gene changes is tested across cell types, tissues, and species, level by level in a four-level hierarchy. Cell-type fractions measure the share of each cell type within an organ. Whole-profile drift measures the distance of a whole expression profile from a mature reference. Bulk data cannot answer the questions, because a bulk change can reflect a shift in which cells are present rather than a change inside any cell. Single-cell and single-nucleus atlases allow composition and within-cell expression to be measured separately. Sampling depth, detection differences between studies, and reference choice must be handled as part of the inference, not assumed away. The large number of cell-type tests must be handled the same way.

A uniform transcriptional response, as tested here, would have to satisfy four criteria. First, the same direction of change in every cell type tested, not only in a subset. Second, overlapping gene sets driving the change, not only correlated directions. Third, comparable magnitude after descriptive scaling by species lifespan. Fourth, presence in each species tested, not only in one. A result that fails any one criterion rules out a uniform response at the transcriptomic level under these criteria, and nothing more: a shared upstream process whose consequences differ by cell type would fail these criteria, and it is not excluded by this paper. The sections that follow test each criterion in turn: whether expression concentrates on fewer genes or grows noisier, whether agreement holds as the comparison widens, whether fractions shift broadly or in a few types, and whether whole profiles drift from a mature reference.

\section*{Materials and Methods}

All definitions were fixed before analysis, and the inferential unit throughout was the donor, the animal, or the pool, never the single cell. The window throughout was maturity to old age: 18 months to 30 months in mice and 30 years and older in humans, with old defined as 60 years and older.

Donor-level rules governed all tests. In the analysis sequence, fraction shifts and per-cell concentration were tested first. The formal concordance test addressed a narrower and answerable version of the universality question: whether gene-level age effects shared direction across cell types within a tissue or cohort more often than permuted age labels allowed. The same donor-level rules covered further human cohorts spanning heart, blood, retina, skin, pancreas, bone marrow, and bulk tissue. They also covered direct tests of between-subject divergence and per-cell randomness at full sequencing depth. Exploratory analyses in fruit fly and worm are reported in Results. Donor-level tests of capture depth, between-donor distance variance, and survivor bias used the same donor-level rules.

\subsection*{Datasets and inferential units}

The mouse atlas was Tabula Muris Senis (TMS) droplet data distributed through CZ CELLxGENE \cite{ref20}. Public human brain, kidney, and lung data came from CZ CELLxGENE Census release 2025-11-08 \cite{ref21}. MSSM denotes Mount Sinai School of Medicine, HBCC the Human Brain Collection Core, RADC the Rush Alzheimer's Disease Center, SEA-AD the Seattle Alzheimer's Disease Brain Cell Atlas, DLPFC dorsolateral prefrontal cortex, and BAL bronchoalveolar lavage.

The human lifespan cortex arm was the PsychAD DLPFC atlas (Synapse syn52396927 and pseudobulk resource syn62064518) \cite{ref22}. Exploratory arms were the Aging Fly Cell Atlas (AFCA; GEO GSE218661) \cite{ref23} and the Gao et al. worm atlas (Nature Aging 2024; GEO GSE229022) \cite{ref24}. Follow-up arms added human heart (Gao et al. (heart, Genome Biology 2026); GEO GSE290367) \cite{ref25}, blood (Yazar et al., GEO GSE196830, and Perez et al., GEO GSE174188) \cite{ref26,ref27}, retina (the Human Retina Cell Atlas (HRCA) \cite{ref28} and GEO GSE148077), skin (GEO GSE130973 \cite{ref29} and GEO GSE307377), pancreas (GEO GSE81547), bone marrow (GEO GSE104406 and GEO GSE302126), retinal pigment epithelium (GEO GSE159435), Tabula Sapiens 2.0, the Human Cell Aging Transcriptome Atlas \cite{ref30}, and Genotype-Tissue Expression (GTEx) version 8 bulk data \cite{ref31}. HRCA used the all-cells single-cell RNA-seq dataset and the all-cells single-nucleus RNA-seq dataset from the Single cell atlas of the human retina collection \cite{ref28}. Tabula Sapiens 2.0 used GEO GSE306755 \cite{ref32}.

A catalogue of 43 candidate human datasets was verified against primary sources before analysis. Datasets that failed access, age-label, or donor-count checks were not analyzed; Appendix C lists them. Table 1 summarizes the analysis cohorts, and Table 2 lists the public human cohorts used for signature scoring. Only primary cells annotated as normal (non-diseased) in the Census disease field were included. All 20 SEA-AD donors in the mature scan were controls without dementia. Primary vector and composition analyses used human donors aged at least 30 years and mice aged at least 18 months. Depth was the number of RNA molecules captured per cell, counted by unique molecular identifiers (UMIs).

Table 1 gives cell counts specific to each listed analysis; those counts are not total atlas sizes.

{\scriptsize\setlength{\tabcolsep}{3pt}\begin{longtable}{p{0.14\textwidth}p{0.09\textwidth}p{0.10\textwidth}p{0.07\textwidth}p{0.10\textwidth}p{0.14\textwidth}p{0.10\textwidth}p{0.18\textwidth}}
\caption{Analysis cohorts. Cell counts are specific to the listed analysis and are not total atlas sizes.}\label{tab:cohorts}\\
Cohort & Units & Ages & Sexes & Tissues & Platform & Cells in analysis & Exclusions and contributing studies \\ \hline
\endfirsthead
Cohort & Units & Ages & Sexes & Tissues & Platform & Cells in analysis & Exclusions and contributing studies \\ \hline
\endhead
Mouse, Tabula Muris Senis & 23 mouse identifiers & 1, 3, 18, 21, 24, and 30 months & 17 male, 6 female & 16 tissues & 10x droplet single-cell RNA-seq & 238,186 cleaned & TMS; gene, UMI, and doublet QC; pooled identifiers evaluated in sensitivity analyses \\ \hline
Human public cohorts & 621 signature-scoring donors; 479 vector donors & 2 to 89 years; adult subsets used for vectors and composition & Male and female & Brain, kidney, lung & 10x, Drop-seq, and Seq-Well & 3,722,704 signature-scored & Eleven Census datasets; primary normal cells; analysis-specific donor and cell floors \\ \hline
Human PsychAD & 284 control donors & 0.2 to 97 years & Male and female & Dorsolateral prefrontal cortex & Single-nucleus RNA-seq & 1,307,674 nuclei & MSSM and HBCC banks; noncontrol donors excluded; 27 cell types \\ \hline
Fruit fly, AFCA & 72 pools: 36 head and 36 body & 30, 50, and 70 days & Male and female & Head and body & Single-nucleus RNA-seq & 295,543 annotated & AFCA; day-5 cells and unannotated cells excluded \\ \hline
Worm, Gao et al. atlas & 12 pools & 1, 6, 12, and 14 days & Not used as a covariate & Whole animal & Single-cell RNA-seq; NovaSeq 6000 and NextSeq 2000 & 81,196 annotated & Wild-type N2 fed OP50; singlets; singleton annotation excluded \\ \hline
Human heart, Gao et al. integration & 117 donors & 20 to 91 years & 69 male, 48 female & Left ventricle & Single-nucleus RNA-seq & 901,946 nuclei & Seven exact-age component studies; disease, fetal, pediatric, bracket-age, and duplicate donors excluded \\ \hline
Human blood, OneK1K & 981 donors & 19 to 97 years & 416 male, 565 female & Peripheral blood & Single-cell RNA-seq, multiplexed pools & Donor-level analysis; see text & 75 pools; pool fixed effects in primary models \\ \hline
Human blood, Perez et al. controls & 99 donors & 21 to 75 years & 2 male, 97 female & Peripheral blood & Single-cell RNA-seq & Donor-level analysis; see text & Processing-cohort adjustment in sensitivity models \\ \hline
Human retina atlas & 86 macular and 50 peripheral donors & Adult & Male and female & Retina & Single-nucleus and single-cell RNA-seq & Donor-level analysis; see text & Nine analysis suites; pediatric donors excluded from primary suites \\ \hline
GTEx bulk & 17,382 samples across 47 tissues & Decade bins, 20 to 79 years & Male and female & 47 tissues & Bulk RNA-seq & 17,382 samples & Open-portal files only; gene tests and signature scores only \\ \hline
\end{longtable}}

Table 2 gives donor, age, sex, and cell counts for the public human cohorts used for signature scoring, describing the scored control set. Later analyses used their prespecified eligible subsets. The 11 Census datasets were: MSSM DLPFC, HBCC DLPFC, RADC DLPFC, SEA-AD DLPFC, Kidney Normal Adult, Kidney Living Donor, Kidney SN, Kidney SCR, Lung CellRef, Lung Integrated, and Immune Aging BAL.

{\scriptsize\setlength{\tabcolsep}{3pt}\begin{longtable}{p{0.20\textwidth}p{0.08\textwidth}p{0.14\textwidth}p{0.10\textwidth}p{0.14\textwidth}p{0.26\textwidth}}
\caption{Public human cohorts used for signature scoring.}\label{tab:human-cohorts}\\
Cohort & Donors & Ages, years & Sex, M/F & Cells & Assays \\ \hline
\endfirsthead
Cohort & Donors & Ages, years & Sex, M/F & Cells & Assays \\ \hline
\endhead
MSSM DLPFC & 213 & 19 to 89 & 131/82 & 842,777 & 10x 3' v3 \\ \hline
HBCC DLPFC & 134 & 2 to 85 & 85/49 & 688,828 & 10x 3' v3 \\ \hline
RADC DLPFC & 18 & 64 to 89 & 7/11 & 82,782 & 10x 3' v3 \\ \hline
SEA-AD DLPFC & 21 & 29 to 89 & 10/11 & 397,577 & 10x 3' v3; 10x multiome \\ \hline
Kidney Normal Adult & 18 & 43 to 74 & 13/5 & 48,783 & 10x 3' v3 \\ \hline
Kidney Living Donor & 19 & 33 to 65 & 9/10 & 27,568 & 10x 3' v3 \\ \hline
Kidney SN & 10 & 14 to 76 & 4/6 & 62,655 & 10x 3' v3 \\ \hline
Kidney SCR & 18 & 30 to 66 & 7/11 & 25,317 & 10x 3' v3 \\ \hline
Lung CellRef & 21 & 12 to 76 & 10/11 & 122,445 & 10x 3' v2 and v3 \\ \hline
Lung Integrated & 137 & 2 to 81 & 83/54 & 597,855 & 10x 3' and 5'; Drop-seq; Seq-Well \\ \hline
Immune Aging BAL & 12 & 20 to 75 & 6/6 & 826,117 & 10x 5' v2 and 3' v3 \\ \hline
\end{longtable}}

\subsection*{Off-program expression, Shannon entropy, and depth sensitivity}

The mature-silent ectopic count is the count of genes a cell expresses that its own cell type keeps silent in mature cells: genes detected in under 1 percent of mature cells of the target type at matched depth. The mature-silent ectopic count is distinct from Shannon entropy, which is reported under its own name where it is computed.

In the mouse-lung depth sweep, within-cell Shannon entropy was minus the sum over g of p\_g log(p\_g), after the gene exclusions stated in the whole-profile drift subsection below. Cross-lineage marker leakage in this sweep was the count of genes uncommon in mature target cells but characteristic of another lung cell type: detection in at most 5 percent of mature target cells and at least 20 percent of another cell type, expression of at least 20 counts per 10,000, and at least fivefold enrichment over the target. Mature references excluded the evaluated mature animal. Animal means were regressed on age and sex with Benjamini-Hochberg correction across cell types. Analyses evaluated 500, 1,500, and 3,000 UMIs and full depth. The full-depth arm used no downsampling. All arms retained the 1,500-UMI inclusion threshold, fixed mature-reference marker definitions across depths, and computed cross-lineage marker leakage fractions against actual total UMIs. The library-size arm added each animal's mean log actual pre-downsampling depth. Global models used cell-type intercepts and animal-clustered t-based inference. These cross-lineage marker leakage criteria applied only to the depth sweep; the mature-silent ectopic count is defined in the preceding paragraph.

\subsection*{Between-subject and full-depth cell-level tests}

Between-subject tests tested whether old donors differed more from each other than mature donors aged 30 to 39 did, using per-donor distances to a leave-one-out mature reference, donor-level variance ratios and age-group variance shares, and within-donor cell scatter. Full-depth cell-level tests tested whether each old cell drifted from the mature center, scattered from its own donor center, spread expression across more genes, or transcribed its own distinct set of mature-silent ectopic genes. Primary analyses used full-depth raw counts converted to within-cell proportions, with no downsampling; cells under 1,500 total counts were excluded as an eligibility rule only. Depth was handled with log total counts as a covariate and a split-half technical null that split each cell's molecules into two random halves. Per-type scatter claims were subject to the same cell-count-adjusted checks as the profile-cloud dispersion analysis: a primary pass that failed the log-total-cells arm was inconclusive. The mature-silent ectopic gene set was the set defined in the preceding subsection. Decision criteria were pre-specified per analysis and dataset and were never collapsed across analyses.

\begin{figure}[p]\centering
\includegraphics[width=0.92\textwidth]{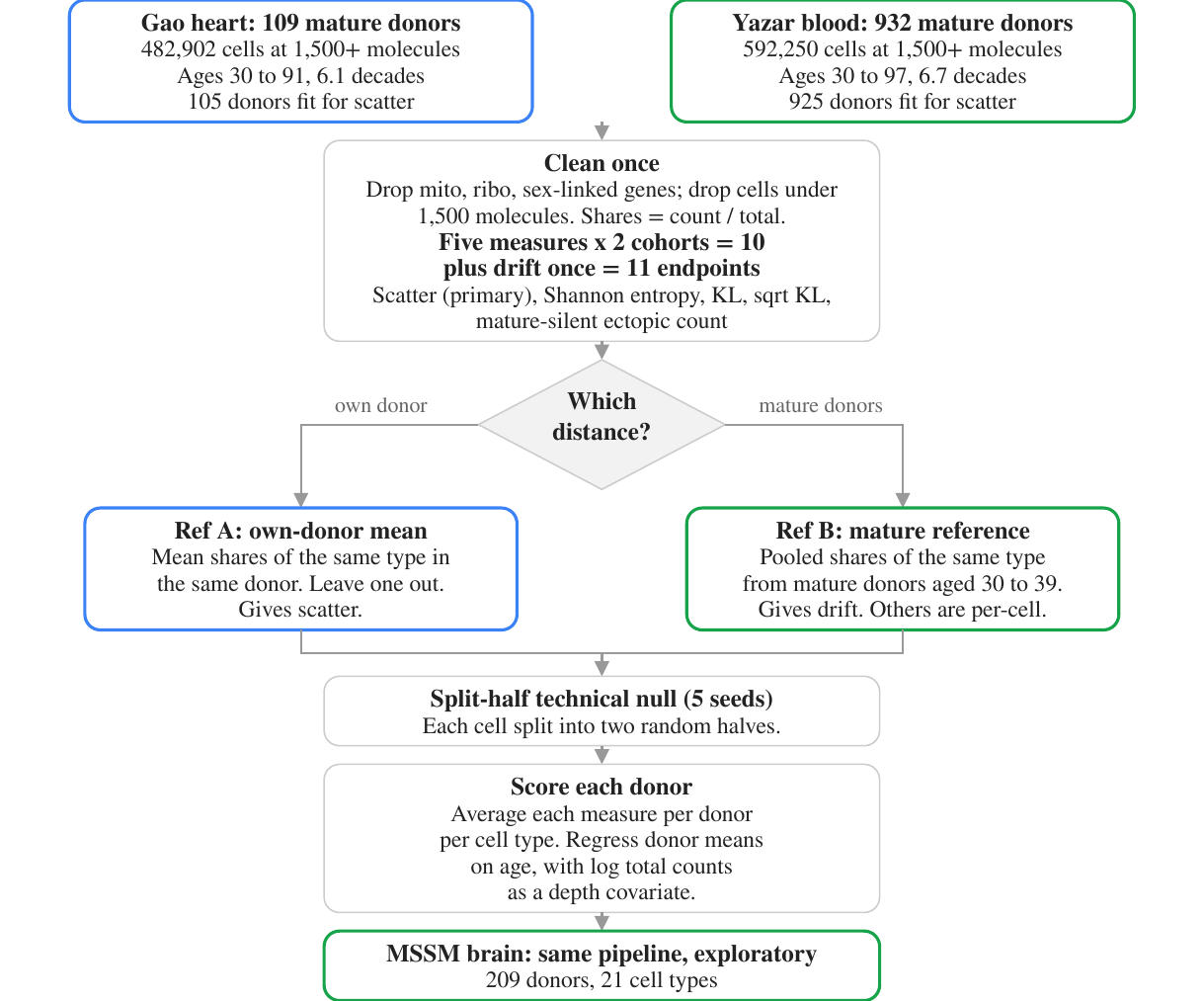}
\caption{Pipeline for the concentration analysis. Raw single-cell counts from Gao et al. heart (109 mature donors aged 30 years and older) and Yazar et al. blood (932 mature donors) are cleaned once, converted to within-cell proportions, and scored on five measures in two cohorts: scatter, Shannon entropy, Kullback-Leibler divergence, square-root Kullback-Leibler divergence, and the mature-silent ectopic count. That gives ten stratified-global endpoints (each computed separately within each cell type and then combined across all cell types in the cohort), five measures in two cohorts, plus drift counted once as the headline endpoint, eleven endpoints in total. Scatter compares each cell with the leave-one-out mean of its own donor. Drift compares each cell with the mature reference, the pooled profile of the same cell type in donors aged 30 to 39. Donor means are regressed on age, with log total counts as a depth covariate and a split-half technical null as a guard. The same pipeline runs in brain (Mount Sinai School of Medicine, MSSM, 209 donors) as an exploratory arm. See Methods, Between-subject and full-depth cell-level tests, and Off-program expression, Shannon entropy, and depth sensitivity.}\label{fig:flow-concentration}
\end{figure}

\subsection*{Donor-level depth tests}

Depth was tested as an outcome in the heart and blood donor tables, using one pooled row per donor. Mean log UMI among cells with at least 1,500 molecules was regressed on age per decade by ordinary least squares, unadjusted and adjusted for sex and batch (study indicators in heart, pool indicators in blood). A sensitivity outcome used mean log UMI among all cells, and a secondary outcome used log total cells captured per donor. Per-cell-type extensions used the same adjusted donor model in 13 Gao et al. heart types and 18 candidate Yazar et al. blood types. Four prespecified MSSM neuronal units were tested separately with age and sex, followed by age-only and mature-donor sensitivities. The broad GABAergic unit contains the three interneuron subtypes, so these were nested measurements rather than four independent confirmations. The MSSM input contained no postmortem interval, brain-bank, RNA-quality, processing-batch, or technical-principal-component fields; those adjustments therefore could not be added. These models estimated age-associated captured library depth, adjusted for sex and batch but not for biological transcriptional output.

\subsection*{Residual dispersion}

Residual dispersion tested whether single genes varied more between cells after removing the average trend. Residual dispersion was measured within each donor and cell type after removing the donor's median gene-level mean-variance trend. Donor summaries were regressed on age, sex, and study or pool indicators, with within-state and composition-reweighted checks. Real-cell subsampling calibrated finite-cell bias, and adding log eligible cell count tested whether the lone Yazar et al. signal persisted. A nominal positive result without support from these calibration and cell-count-adjusted checks was inconclusive.

\subsection*{Mouse processing and differential expression}

Mouse cells were filtered with the prespecified atlas quality control rules: 500 to 5,000 detected genes, at least 1,000 UMIs, and doublet removal. Mitochondrial filtering was not applicable because the released droplet object lacked mitochondrial transcripts. Counts were normalized to 10,000 per cell and transformed with log1p, using SCANPY \cite{ref33}. For differential expression, donor-by-cell-type pseudobulk counts were aggregated and log transformed after counts per million scaling. Age effects were estimated within each cell type with sex included when identifiable. P values used t-based regression inference and Benjamini-Hochberg false discovery rate (FDR) correction \cite{ref34}. Per-gene calls were checked for method sensitivity: the primary calls used DESeq2, and moderated weighted least squares was run as a sensitivity analysis. The two methods gave very different call counts.

\subsection*{Signature derivation}

The cleaned mature-to-old signature contained 1,914 mouse genes, 1,119 up-regulated and 795 down-regulated with age between 18 months and 30 months. Differential expression used donor-by-cell-type pseudobulk counts, the design sex plus age group, false discovery rate below 0.05, and absolute log2 fold change of at least 0.25. Correction was uniform Benjamini-Hochberg, with the same clean-gene filtering as the earlier signature: predicted labels, pseudogenes, non protein coding biotypes, ribosomal and mitochondrial genes, and specified ambient RNA cases removed. The score was mean expression of up-regulated genes minus mean expression of down-regulated genes, with missing genes omitted rather than imputed. A unit is one cell type in one tissue or cohort, one separate test. Only 36 of 151 mouse tissue-by-cell-type units were eligible for derivation, 11 kidney, 12 lung, and 13 bone marrow (marrow) units, because the rest lacked at least three mice and 50 cells on both sides of the contrast. Animals aged 21 and 24 months were excluded from derivation. The signature was marrow-dominated, not a whole-mouse signature. Of its 1,914 genes, 1,803 were supported only by marrow, 88 had any kidney support, and 26 had any lung support. The best kidney unit contributed 28 genes and the best lung unit contributed 7. One-to-one mouse-to-human orthologs came from the Ensembl derived mapping giving 1,724 mapped genes, 1,013 up and 711 down. The cleaned signature contained about fourteen times as many genes as the earlier 139-gene signature under the same significance rules but a different contrast; the cause of the size difference was not established. Three PyDESeq2 dispersion warnings occurred during derivation, with the affected units not recorded, and the affected fits used a mean-based dispersion trend. The derivation carried an age-sex confound that limited interpretation. All four 30-month mice were male, while the 18-month group had two female and two male mice. Sex was included in all 36 unit fits and no fit dropped it, so the additive sex coefficient is estimable: all 36 fits are full-rank sex-plus-age-group fits, and the 18-month group has two female and two male mice. What the design cannot estimate is the sex-by-age interaction and the female old-age effect, because there are no old females, and an age-versus-batch separation cannot be checked from this data, because the 30-month mice form a separate sequencing batch from the 18- to 24-month mice, so the signature is not an unconfounded age contrast. Held-out validation is described in the companion paper.

\subsection*{Gene effect concordance across cell types}

Donor pseudobulk counts were aggregated per cell type, normalized to counts per 10,000, and log1p transformed. Each cell type yielded a vector of gene-level age effects from models including age, sex when variable, mean log UMI, and platform for the Gao et al. worm atlas. Pairwise Pearson correlations were computed between cell-type effect vectors within a tissue or cohort. Genes entered the primary analysis when detected in at least half of donor pseudobulks in at least half of the stratum's units. Species summaries weighted strata by their number of cell-type pairs. The joint donor-level null assigned one permuted age to each donor and shared it across all of that donor's cell types, preserving cohort, sex, and platform strata. The primary concordance family was the two-test family (mouse within-tissue and human within-cohort) on the primary detection-filtered gene set; the mouse cross-tissue test was reported separately, and the six-row family was a sensitivity. Per-tissue strata were corrected across the seven mouse tissues. Human, mouse, fly, and worm used 1,000 permutations. Mouse data used Scrublet doublet removal.

The matched-gene test compared age effects in 28 matched mouse-human cell-type pairs. Pairs were matched by tissue and exact cell-type name, with no synonyms introduced; marrow matched only to blood. For each pair, the genes tested were the cleaned-signature genes significant in that mouse unit. Human significance played no role in picking them; a gene entered the test when its human ortholog was present and its human slope was finite. A human unit entered the floored arm only with at least 3 donors aged 30 years or older and at least 50 cells in total from those donors. Sixteen of the 36 mouse derivation units had at least one human match. For each pair, the mouse effect was the per-unit 30-month versus 18-month log2 fold change for genes in the cleaned mature-to-old signature, and the human effect was the continuous-age slope from donor pseudobulk log1p counts per 10,000 for donors aged 30 years and older, with sex included where variable and identifiable. Sign agreement, Spearman correlation, and Pearson correlation were compared against gene-label shuffles (2,000) and donor-age permutations (1,000, one permuted age per donor shared across that donor's cell types). Function-level direction agreement used the same 28 matched mouse-human pairs. A function was a Gene Ontology (GO) Biological Process term. Mouse genes were mapped with the GOALL field of org.Mm.eg.db; GOALL includes both direct annotations and annotations inherited from broader terms. Mouse effects were per-unit 30-month versus 18-month log2 fold changes. Human effects were continuous-age slopes on donor-cell-type log1p counts-per-10,000 pseudobulks for donors aged 30 years and older, with sex included where variable and identifiable. A function-pair row was testable only with at least 5 genes on each side. For each side and gene count, the noise floor was the smallest effect the test could see, set by shuffling gene labels: the 95th percentile of absolute permuted means among side-testable rows with that count. If either absolute observed mean fell below its floor, the row was UNCLEAR, meaning direction could not be resolved. Otherwise, equal mean signs gave AGREE and opposite signs gave DISAGREE. A row could be AGREE or DISAGREE only if both sides were coherent, meaning at least 80 percent of the genes that moved on each side pointed the same way, with genes showing no change left out of the count, and the same rule was applied to the null classifications; a row that failed coherence was UNCLEAR, not UNTESTABLE. Counting genes with no change in the denominator instead gave 1,104 mouse-coherent, 168 human-coherent, and 139 both-coherent rows, with the verdicts unchanged. The null used 2,000 deterministic shuffles of gene labels with seed 20261126. Each shuffle preserved every gene's number of GO memberships, every term's size, and the linkage between each gene's mouse and human measurements, and the same shuffle was applied across all 28 pairs.

For the four-level hierarchy, per-cell-type age signal was tested by refitting each unit's per-gene age model on the same pseudobulks with the same covariates and mature windows (mouse 18-plus months, human 30-plus years, fly 30-plus days, worm 6-plus days), using ordinary least squares and Benjamini-Hochberg correction within each unit; units with no identifiable age slope were reported without p values. Within-tissue agreement was the concordance test within tissue in mouse and within cohort in human, as described in the preceding subsection. Whole-species agreement compared slope vectors across tissues within mouse, across cohorts within human, and across head and body in fly. The human null permuted ages independently within each cohort, one shuffled age per donor shared across its cell types, with 1,000 permutations. The fly null permuted one age per head/body pool pair, shared across both organs and all cell types, with 1,000 permutations. Cross-species agreement was tested by the matched-gene test and the function-level test across species, as described in this subsection. Fly and worm rows were exploratory and were not part of the primary two-test mammalian family.

\subsection*{Genome-wide human interneuron replication}

MSSM and HBCC donor pseudobulk counts were summed within each annotated interneuron subtype. Primary cells were normal cells with at least 1,500 UMIs, donor ages 30 years and older, and at least 20 cells per donor and cell type. Genes were retained when they had at least 10 total pseudobulk counts, detection in at least 10 percent of donors, and mean expression of at least one count per 10,000; technical genes were excluded. Log1p counts per 10,000 were fit with age, sex, and mean log UMI using precision-weighted least squares. Gene-specific variance was smoothed against mean expression, and donor weights reflected cell numbers. Benjamini-Hochberg correction was applied within each cohort and cell type. A sensitivity analysis moderated residual variances by empirical-Bayes shrinkage. The same models were applied across 39 cohort-by-cell-type combinations to assess specificity. Replication analyses used genes tested in both cohorts. Primary statistics were genome-wide effect correlations and same-direction overlaps passing FDR in both cohorts. One thousand permutations shuffled HBCC labels within 30 coexpression blocks defined by dominant principal-component loadings, preserving coarse gene covariance. A broad GABAergic neuron analysis served as a comparator. The primary replication analysis used donors aged 30 years and older in both MSSM and HBCC. The moderated mature check did not pass: re-estimated empirical-Bayes priors did not recover the frozen prior values, so moderated mature intersections were reported as unverified sensitivity results and only the unmoderated intersection was claimed.

\subsection*{Published-signature benchmarking}

New per-gene age hits collapse under batch adjustment, so the open question is whether that collapse reaches curated programs too. Published aging signatures are the field's published curated age programs, built from earlier gene lists rather than from new discovery scans. Curated means selected from published work. The answer limits how broad the batch-artifact claim can be.

We tested four frozen signatures: Peters et al. \cite{ref11}, Harries et al. \cite{ref35}, de Magalhaes et al. \cite{ref36}, and Sood et al. \cite{ref37}. Frozen means each gene list and its up and down directions were taken verbatim from the original paper. The score for one donor pseudobulk is the mean log2CPM of the age-up genes minus the mean log2CPM of the age-down genes. Pseudobulk means counts combined across cells for one donor in one cell type. log2CPM is gene level on a log scale of counts per million. Each score was fit by ordinary least squares on age per decade with sex and log library size. Ordinary least squares fits a straight line to the scores across ages. Log library size is the logarithm of the total reads counted for a sample. Each signature was scored the same way in every donor, in the Gao et al. heart cohort \cite{ref25} and the Yazar et al. blood cohort \cite{ref26}. A unit is one cell type in one cohort, plus the pooled all-cells row, which combines all cells. Each unit passed only when it passed both tests. The first test used the age slope of that score. The second test compared that score against 2,000 expression-matched random gene sets. Expression-matched means each random set matches the signature on expression level and on up-set and down-set size. Batch adjustment was the comparison: each unit was scored with and without adjustment for its processing batch. The unadjusted and adjusted versions are the two arms.

Benjamini-Hochberg correction for multiple testing ran within each signature, cohort, arm, and test type. Benjamini-Hochberg correction limits false positives when many tests run at once. Multiple testing means many tests run at once, so each result needs correction for false positives. A signature survived when at least one unit passed both corrected tests after batch adjustment in either testable primary cohort. This conclusion applies only to these four signatures and their tested units.

\begin{figure}[p]\centering
\includegraphics[width=0.92\textwidth]{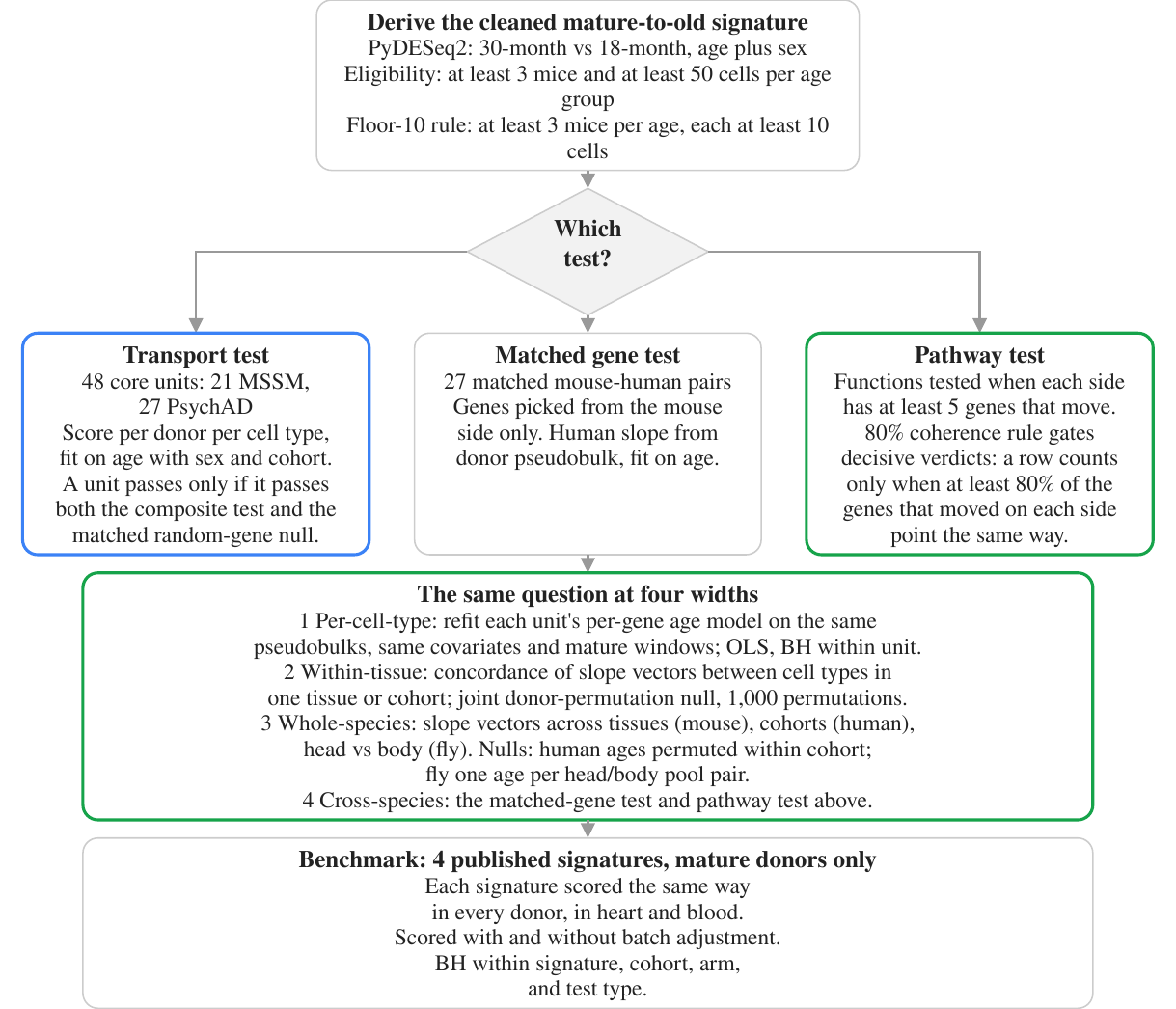}
\caption{Pipeline for the signature analysis. The cleaned mature-to-old signature is derived from Tabula Muris Senis, the mouse atlas, comparing 30-month old mice with 18-month mature mice. Three tests follow. Transport: across 48 core units (21 MSSM, 27 PsychAD), the signature score for each donor pseudobulk is fit on age, and a unit passes only when it passes both the composite test and the matched random-gene null. Matched gene test: mouse signature genes are checked for the same age direction in matched human units, with genes picked from the mouse side only. Pathway test: function-level agreement is judged under the 80 percent coherence rule, where a row counts as agree or disagree only if at least 80 percent of the genes that moved on each side point the same way. The same question is asked at four widening levels: per-cell-type, within-tissue, whole-species, and cross-species, with the matched-gene and pathway tests as the cross-species level. Four published signatures are benchmarked in mature donors only, each scored with and without batch adjustment. See Methods, Signature derivation, Gene effect concordance across cell types, and Published-signature benchmarking.}\label{fig:flow-signature}
\end{figure}

\subsection*{Cell type composition}

A cell fraction is the share of one specific cell type among recovered cells in one organ, not an absolute cell count and not a tally across different denominators. Its change with age was modeled as a centered log ratio slope. A change in a fraction alone does not show fibrosis or organ damage.

A centered log ratio slope was the change per month in mice, per year in humans, and per day in fruit flies and worms in one cell type's share relative to the average share of all types in that organ, with a pseudocount of 0.5. For donor i and cell type j, counts were transformed with pseudocount a and the centered log ratio: CLR\_ij = log((count\_ij + a) / sum\_j(count\_ij + a)) minus the mean over j of log((count\_ij + a) / sum\_j(count\_ij + a)). The primary pseudocount was 0.5. Primary regressions included age and sex when identifiable. Sensitivity models added log total recovered cells and evaluated pseudocounts 0.1, 0.5, and 1.0. Propeller provided a donor-level count model check: proportions were transformed as logit((count + 0.5) / rowSum(count + 0.5)), followed by limma empirical Bayes regression with age, log total cells, sex when variable, and platform for the Gao et al. worm atlas \cite{ref38,ref39}. The mature refit ran this check with R 4.3.3, speckle 1.2.0, and limma 3.58.1, on all 577 rows (mouse, human, fly, and worm). Study-aware models for human lung added study fixed effects, per-study slopes, and fixed and random effects meta-combination across studies.

The primary composition analysis used mature-to-old windows across all eligible species: mice aged 18 months and older (18, 21, 24, and 30 months where present), human donors aged 30 years and older, fruit flies aged 30 days and older (30, 50, and 70 days), and C. elegans worms aged 6 days and older (6, 12, and 14 days). Mouse 18 months was the paper's mature reference and corresponded to middle age in human terms, not to human age 30; human 30 years was the age by which brain development was complete.

\subsection*{Primary composition family}

The primary composition family was the pooled mature 577-test family under one joint Benjamini-Hochberg correction for false discovery rate control (q below 0.05) across all four included species: mouse (114 tests across 9 eligible tissues; 18 months and older), human (285 tests across 11 cohorts; 30 years and older), fruit fly (162 tests across 36 head and 36 body pools in the Aging Fly Cell Atlas, 90 head and 72 body cell types; 30 days and older, with day-5 cells excluded because study and age were inseparable), and C. elegans worm (16 tests across 9 pools in the Gao et al. worm atlas; 6 days and older, excluding day-1 pools and retaining the balanced day-6 reference across both sequencing platforms). A cell type was eligible only if it had a count above 0 in at least 6 mature inferential units (donor, animal, or pool) and a full-rank age design with positive residual degrees of freedom. Untestable rows and zero-test strata (including seven mouse tissues with fewer than six eligible mature animals or no full-rank age model: bladder, large intestine, mammary gland, skin, thymus, tongue, and trachea) never entered the correction family. Two species were excluded from the primary pooled mature family. Zebrafish testis (GSE275361) was excluded because the source atlas \cite{ref40} identifies 12 months as closest to peak fertility (with 5-month testes still approaching peak spermatogenesis), leaving only 4 fish at 12, 20, and 22 months with comparable fine labels, below the 6-fish eligibility floor; the separate broad-label reconciliation arm was not substituted. Naked mole rat skin (GSE152886) was excluded because no defensible mature-to-old window exists after the exclusion of sample 2V, a technical outlier dropped in the source paper (Savina et al. 2022 \cite{ref41}, GSE152886), leaving only 3 animals at 1.1 years and 2 animals at 11.3 years with no intermediate ages and neither group meeting the 6-animal floor. The pooled mature 577-test family defined primary passes. All 577 rows were checked with a propeller regression (a logit-proportion regression adjusting for total cells and sex) under one Benjamini-Hochberg correction across all 577 propeller p-values; per-row propeller tables are provided in the repository. Fruit fly and worm rows were additionally checked with leave-one-pool-out refits, using the pool as the unit instead of the animal; per-row leave-one-pool-out tables are provided in the repository.

\begin{figure}[p]\centering
\includegraphics[width=0.92\textwidth]{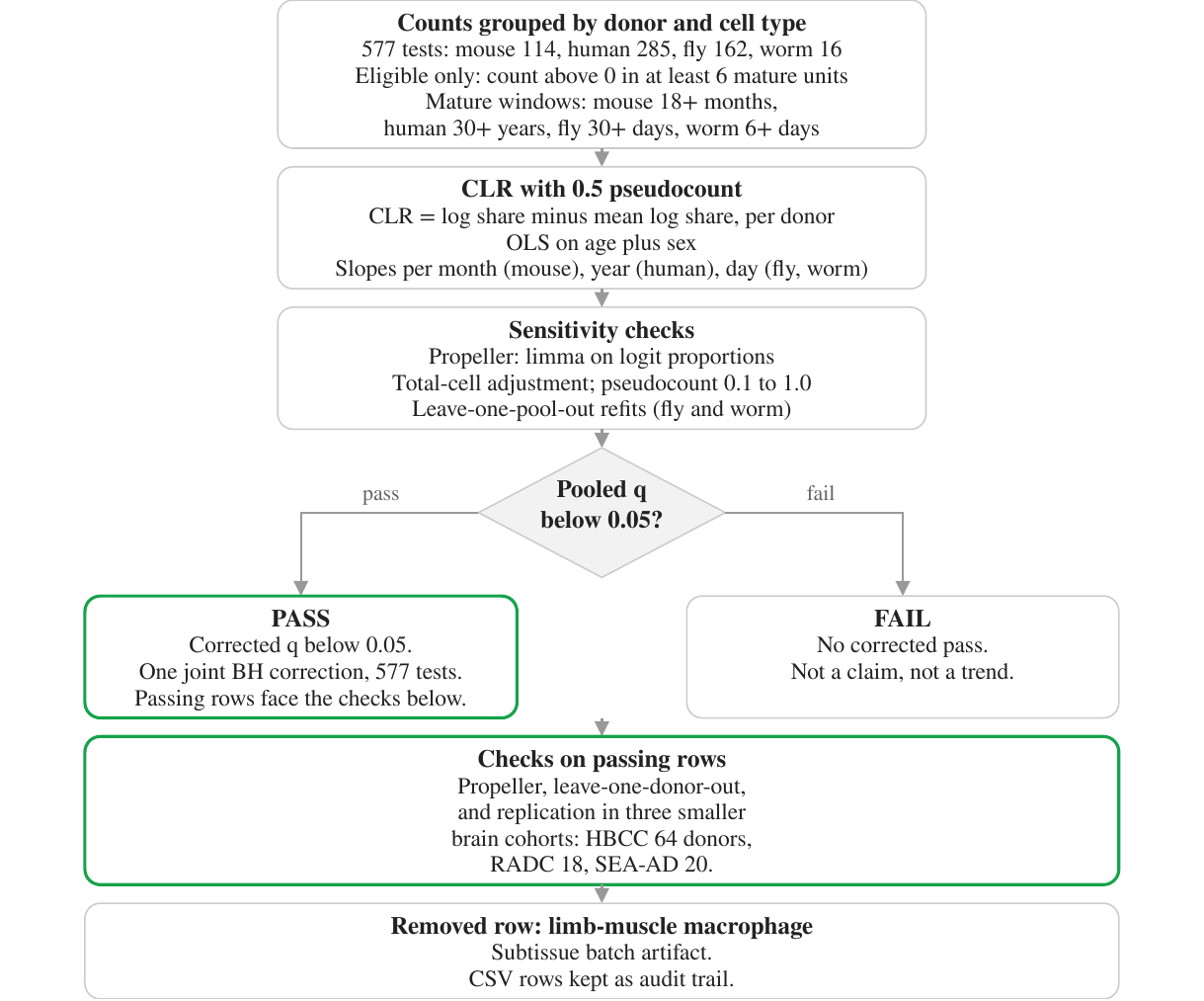}
\caption{Pipeline for the cell-type fraction analysis. Counts are grouped by donor and cell type, converted to centered log ratios (CLR, log share minus mean log share, with a 0.5 pseudocount), and fit by ordinary least squares on age plus sex. One joint Benjamini-Hochberg (BH) correction covers 577 tests. Rows passing the pooled correction face sensitivity checks (propeller, leave-one-donor-out, and replication in smaller brain cohorts). The mouse limb-muscle macrophage row was removed as a processing-batch artifact. See Methods, Cell type composition and Primary composition family.}\label{fig:flow-fraction}
\end{figure}

\subsection*{Survivor-bias tests}

The survivor-bias test correlated share loss with depth-adjusted Hellinger drift slopes across cell-type units, separately in mouse and human, using Pearson and Spearman correlations with permutation p values from 10,000 label shuffles. Share loss is minus the fraction slope, so a positive share loss means a unit lost share. Two drift variables were tested: the signed drift slope and its absolute value. Survivor bias predicts units losing share drift less, that is, a negative correlation between share loss and the signed drift slope. A positive correlation between share loss and absolute drift would run opposite that prediction, because it would mean units losing share show larger drift magnitude. The test was an ecological correlation across units that share donors, not a within-type test of selective cell loss.

\subsection*{Stress tests}

The stress test tested whether removing the most stressed cells erased the age signal. Stress-score stratification used a fixed 271-gene score from curated public gene lists (Hallmark sets) for apoptosis and the unfolded-protein response \cite{ref42}. Hallmark-score-defined high-stress cells were those at or above the 90th percentile within each cell type. The fraction of such cells was modeled by donor age, sex, and batch. For cell types passing correction, gene-level age models were refit on common donors before and after removing those cells as a sensitivity analysis. A predicted change was a result that passed before removal and failed after removal, with a smaller absolute slope. No matched random-cell removal, non-stress-score removal, alternative-percentile sweep, or formal slope-change test was performed, so this analysis was suggestive rather than mechanistic: it did not establish survivor bias, and no independent apoptotic marker identified the removed cells as dying. Cross-type localization separately regressed within-cell spread slopes on fraction slopes.

\subsection*{Exploratory arms}

Exploratory arms in fruit fly and worm used the same donor-level rules as the primary analyses. Whole-profile drift and concordance in these arms used the methods stated in the drift and concordance subsections, and their follow-up rules were stated in the follow-up cohort rules subsection.

\subsection*{Whole-profile drift}

No UMI downsampling was used for the direct vector analysis. Mitochondrial, ribosomal, and sex linked marker genes were excluded using species appropriate symbols. Each cell's raw count vector was converted to within-cell proportions p, and a mature reference probability vector q was constructed from pooled counts of the same annotated cell type, with mature donors or animals excluded from their own reference. Hellinger distance was H(p,q) = sqrt(1 minus sum over g of sqrt(p\_g q\_g)). Each evaluated donor by cell type unit required at least 20 cells and at least 50 remaining mature reference cells. Mouse mature references used animals aged 18 months only, cross-fitted by donor, and human references used donors aged 30 to 39 years. Scored mice were aged 18 months and older and scored human donors were aged 30 years and older. Continuous age models included sex and, in specified arms, mean log UMI. Species summaries used unit-fixed intercepts and donor-clustered standard errors. Effects were scaled to 10 percent of species maximum lifespan using AnAge with 4 years for mouse and 122.5 years for human \cite{ref43}, as a descriptive normalization only. The sampled age windows and covered life-history stages were those listed for each cohort in Table 1 and in the Exploratory arms and follow-up cohorts subsection. The mouse leave-one-cell-type-out analysis removed each cell type across all tissues and refit the global model. Depth sensitivity arms fixed sequencing depth at 500, 1,500, and 3,000 UMIs per cell and at full depth, and a pseudobulk Hellinger arm aggregated cells before measuring distance. Young-reference comparisons, including young-versus-young controls and the full-range drift estimate, were reported in Appendix A, not in the main text.

Drift was the whole-profile distance from a mature reference, averaged per donor; scatter was the distance between cells of the same type from the same donor; profile-cloud dispersion was the distance between donors.

\begin{figure}[p]\centering
\includegraphics[width=0.92\textwidth]{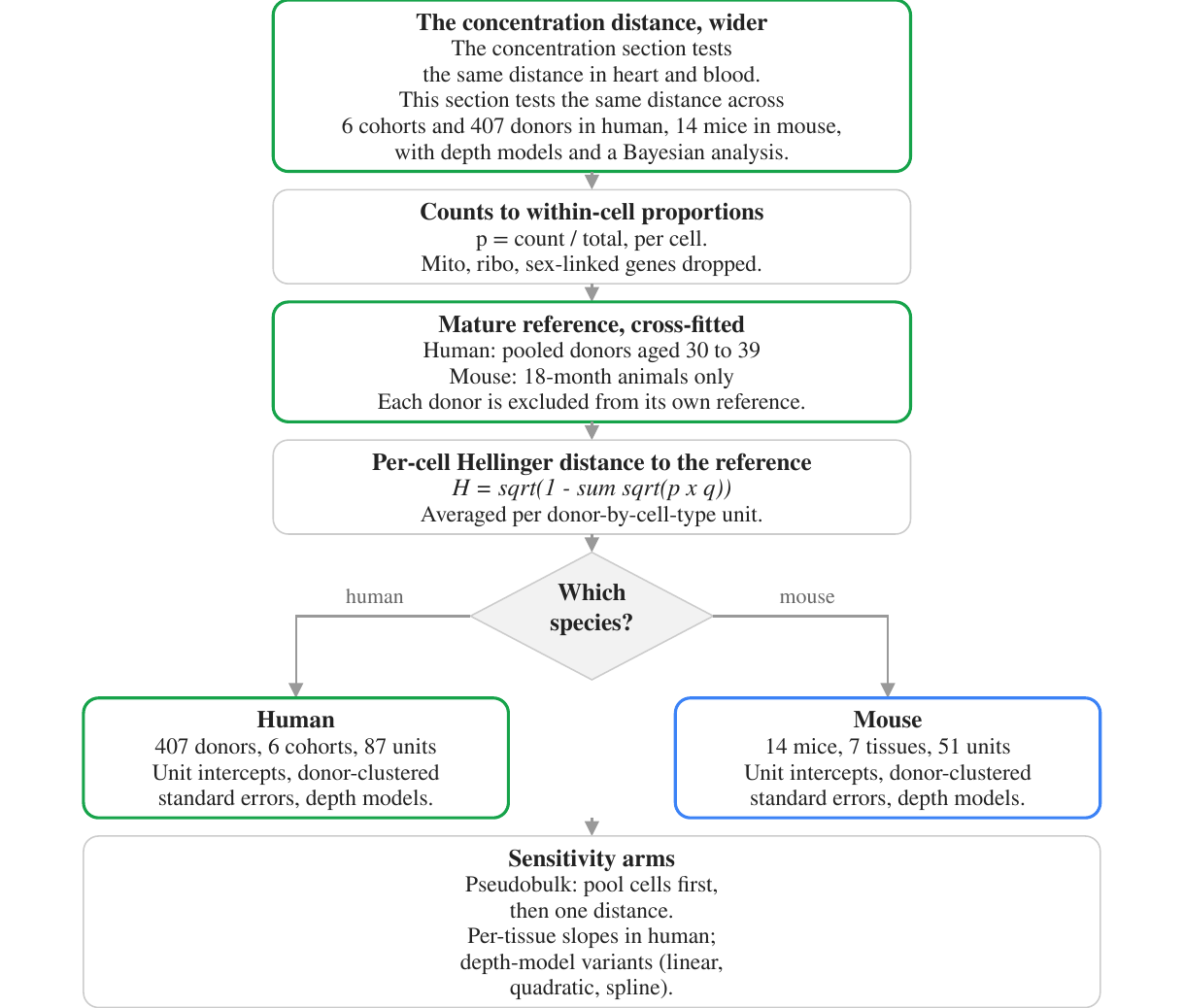}
\caption{Pipeline for the whole-profile drift analysis. Per-cell Hellinger distances to the mature reference are averaged per donor-by-cell-type unit. Hellinger distance is 0 when two profiles share the same gene shares and 1 when they share no genes. The reference is pooled per cell type from mature donors aged 30 to 39 in human and from 18-month animals in mouse, with each donor excluded from its own reference. Drift is the eleventh endpoint of the concentration battery, counted once as its headline endpoint. The same distance is tested in heart and blood inside the battery, and across 6 cohorts and 407 human donors and 14 mice in this section. Slopes are fit with unit intercepts, donor-clustered standard errors, and depth models, with a Bayesian analysis. See Methods, Whole-profile drift, and Between-subject and full-depth cell-level tests.}\label{fig:flow-drift}
\end{figure}

\subsection*{Between-donor distance-variance tests}

Between-donor variance of Hellinger distance to the mature reference was compared between old donors (60 years and older) and mature donors (30 to 39 years) with median-centered Levene tests and bootstrap variance-ratio intervals (2,000 resamples). Blood distances were also residualized on pool means before comparison. This distance-variance test compared spreads of distances to one reference and was distinct from the pairwise profile-cloud analysis, which compares donors with each other rather than with a single reference.

\subsection*{Gene coordination}

Gene coordination tested whether genes still rose and fell together. Gene coordination was the mean pairwise Spearman correlation across cells within a donor and cell type, using a fixed gene-pair set. Primary age models included sex and batch; old-versus-young permutation tests, depth adjustment, rarefaction, and a split-half noise floor were separate checks. A coordination claim required corrected significance, a slope above the noise floor, and directional agreement.

\subsection*{Profile-cloud dispersion}

Profile-cloud dispersion was the mean pairwise Hellinger distance among donors within each age bin, computed from each donor's mean expression profile (the arithmetic mean across that donor's cells). The primary old-minus-young contrast used batch-residualized centroids, 2,000 donor-label permutations, Benjamini-Hochberg correction within dataset and arm, and a split-half noise floor. This measure differed from the variance of one distance to a mature reference per donor. Positive and negative contrasts were reported separately; an at-least-one-positive rule was not used as a dataset-level biological summary.

\subsection*{Categorical signature tests}

The categorical test compared whether change happened early or late. Categorical signature models compared mature (30 to 39 years), middle-aged (40 to 59), and old (at least 60) donors with sex and batch adjustment. Separate correction families covered mature-to-middle, middle-to-old, and ordinal-trend tests. An early-transition pattern under the categorical BH rule required a corrected mature-to-middle step without a corrected middle-to-old step, an operational label that did not denote developmental maturation or establish that the later step was zero. All three contrasts were reported together, and a trajectory claim required a direct contrast between step coefficients or a change-point model with an interval for their difference. No such direct step contrast was performed.

\subsection*{Bayesian refits}

Bayesian hierarchical refits of the whole-profile drift endpoint assumed a Student-t shape for the data, gave each donor its own baseline, used unit residual scales, and started from a Normal(0, 0.5) prior with sensitivity priors of 0.25 and 1.00. Mouse models included tissue and cell-type age deviations. The human global model centered age within each cell-type unit and estimated a common within-unit slope. Effects were reported as posterior means with 94 percent highest-density intervals and the posterior probability of a positive effect. The primary Bayesian refit was the mature mouse analysis on animals aged 18 months and older, with the same 18-month cross-fitted reference. Conjugate refits covered the primary fraction shifts, the concentration endpoints, the naive CD4 dispersion slopes, the transport slopes, and the concordance difference. The transport-slope refits were reported in the companion paper. They used a Normal(0, 0.5) prior on the standardized age slope. Sensitivity priors were 0.25 and 1.00, and residual variance carried a Jeffreys prior. Effects were reported as posterior medians with 95 percent credible intervals and the posterior probability of the claimed direction. A region of practical equivalence was set before fitting, with half-width 0.05 outcome standard deviations over the reporting span for that endpoint: one decade for the concentration endpoints, the primary fraction shifts, and the naive CD4 dispersion slopes; 0.4 years for mouse drift and 12.25 years for human drift; and 0.05 correlation points for the concordance difference. The null counted as accepted only when the full 95 percent interval fell inside that region; no interval met that condition for any primary endpoint with a null result. The mature human Bayesian drift model did not converge, so no mature human Bayesian drift numbers were reported; Appendix A reported the full-range human fit only. Frequentist results remained the reference analysis. Human global models carried small convergence warnings and influential-observation warnings.

\subsection*{Follow-up cohort rules and batch adjustment}

Batch adjustment exists because processing batches track age, so an unadjusted age signal can be a batch signal instead. That question matters for the published signature benchmark in the preceding subsection. The four frozen signatures (Peters et al. \cite{ref11}, Harries et al. \cite{ref35}, de Magalhaes et al. \cite{ref36}, Sood et al. \cite{ref37}) were scored with and without this adjustment. ANOVA (analysis of variance) tests whether mean age differs across groups, and R2 is the share of variation in age that group membership explains. In the Yazar et al. blood cohort \cite{ref26}, pool assignment explains 23.4 percent of the variation in donor age (ANOVA R2 = 0.2343, p = 3.814e-21). In the Perez et al. blood cohort \cite{ref27}, processing cohort explains 20.8 percent of the variation in donor age (R2 = 0.2080, p = 0.000254). The Perez et al. value comes from the 75 of 99 donors assigned to only one processing cohort; the other 24 belong to more than one cohort. The age slope is the change in a score or gene level per decade of age. A fixed effect gives each batch its own baseline level. The age slope then comes only from age differences among donors who shared one batch. A multiplexing pool is a group of donors whose samples were sequenced together in one batch. The Yazar et al. blood models included fixed effects for the 75 multiplexing pools. The Perez et al. blood models adjusted for processing cohort, and that adjustment ran as a sensitivity analysis. A sensitivity analysis repeats the test under a different assumption to check whether the result holds. The Gao et al. heart models \cite{ref25} used study fixed effects, one baseline for each of the 7 contributing studies.

Each follow-up cohort was verified at its primary source for accession, donor count, ages, sex, and assay before download. Accession is the public ID for a dataset. Every multiple-testing family was stated before correction. A multiple-testing family is a set of tests corrected together for false positives. A fraction test measures the share of each cell type. A gene test measures the level of one gene. A signature test measures the score of one gene list. Single-cell cohorts received fraction, gene, and signature tests. Composition is the mix of cell types in a sample. Bulk and sorted-cell cohorts received gene and signature tests only, because bulk mixtures could not separate composition from within-cell change. PsychAD is the human lifespan cortex atlas \cite{ref22}. Controlled-access means the raw data stay behind an approval gate, so only summary outputs leave. Genotype-Tissue Expression (GTEx) is a public resource of gene expression across human tissues. A decade bin groups ages into 10-year bands. GTEx ages were decade bins in the public files, so its slopes were per decade bin.

\subsection*{Follow-up analysis rules}

The smallest effect each test could detect at 80 percent power bounded what a non-detection could claim. Technical floors also constrained non-detection, and neither established equivalence. Table 3 lists the operational rules. Because this study is observational, meeting a rule shows that a statistical criterion was met, not that causation was shown.

Table 3 uses four terms. BH-significant means the result passed after correction for testing many types at once; smallest detectable effect is the smallest true effect the test had an 80 percent chance to catch, in standard deviation units; split-half floor is the smallest slope that could not be explained by splitting each cell's molecules at random; unresolved means the test could neither pass nor rule out an effect. At unit level, a type does not prove when it is powered but null, is inconclusive when power or floors cannot settle it, and is untestable when it cannot be evaluated; a dataset shows a powered non-detection when it meets the broad non-detection rule in Table 3.

Unit-level and dataset-level decision rules for the eight follow-up analyses are the operational rules listed in Table 3.

{\scriptsize\setlength{\tabcolsep}{2pt}\begin{longtable}{p{0.06\textwidth}p{0.29\textwidth}p{0.27\textwidth}p{0.32\textwidth}}
\caption{Unit-level and dataset-level decision rules for the eight follow-up analyses.}\label{tab:verdicts}\\
Analysis & Unit criterion & Dataset rule & Power, floors, and unresolved rows \\ \hline
\endfirsthead
Analysis & Unit criterion & Dataset rule & Power, floors, and unresolved rows \\ \hline
\endhead
Residual dispersion & Positive BH primary with agreement in evaluable composition arms, finite-cell calibration, and cell-count adjustment. & At least 25 percent of testable types and more positive than negative types for a positive summary; broad non-detection requires no positives and at least 75 percent powered non-detections. & Powered non-detection requires the smallest detectable effect at most 0.50 SD. Untestable rows, failed calibration, and conflicting arms are unresolved. \\ \hline
Gene coordination & BH-significant primary, absolute slope above split-half floor, and same-sign group contrast. & A positive dataset summary requires a qualifying type without a significant unresolved type; broad non-detection requires every evaluated type to qualify. & The smallest detectable effect for a null result must be at most the technical floor. Sign conflicts, floor failures, and untestable units are unresolved. \\ \hline
Donor clouds & Spreading requires positive BH-significant residualized contrast above the split-half floor; contraction is reported separately. & Bidirectional results are reported as such; no single direction is required. & The smallest detectable effect at most the floor supports non-detection. Raw-versus-residualized sign conflicts and untestable bins are unresolved. \\ \hline
Library depth & Negative BH-significant adjusted donor slope. & At least one qualifying type supports an association; broad non-detection requires all candidates fitted and null or nonnegative. & Powered non-detection requires the smallest detectable effect at most 0.50 SD. Untestable candidates remain unresolved. No split-half floor; MSSM units are nested. \\ \hline
Stress and localization & The stress-score stratification step is suggestive stratification only. The cross-type localization step requires positive significant cross-type association without significant opposition. & No mechanism conclusion is assigned for the stress-score stratification step. Non-detection for the cross-type localization step requires null or opposite associations in both datasets. & The stress-score stratification null smallest-detectable-effect threshold is 0.50 SD; the cross-type localization step reports the smallest detectable effect without a fixed cutoff. Missing removal controls and unevaluable arms are unresolved. \\ \hline
Categorical signature & Early-transition label requires corrected early but not late step; steady trend requires corrected ordinal trend and same-sign steps. & Any early label supports only an operational early-pattern summary, not developmental concentration. & No-pass non-detection requires the smallest detectable effect at most 0.50 SD. No split-half floor. Untestable units and direct-step differences remain unresolved. \\ \hline
Mature interneurons & Cross-cohort correlation and overlap of genes passing false discovery rate in both cohorts must meet the replication criteria stated in the mature-interneuron Results subsection. & Any subtype untestable in either cohort makes the mature replication analysis unresolved. & The smallest detectable effect is not estimable without both cohorts. No technical-floor substitution or one-cohort replication is allowed. \\ \hline
Published signatures & A signature survives with at least one adjusted both-test pass in either testable primary cohort. & The benchmark asks whether the batch collapse seen in new per-gene age hits reaches published gene lists. Majority loss or survival determines the corresponding benchmark summary; other splits are inconclusive. & The smallest detectable effect is reported without a fixed cutoff. Coverage is the share of signature genes found in a cohort. Below 50 percent coverage, a signature is untestable in that cohort, and untestable is not a loss. Coverage failures are not losses, and four signatures cannot represent all publications. \\ \hline
\end{longtable}}

\subsection*{Human nonlinear age models and annotation stability}

Nonlinear age effects used a cubic B spline with three degrees of freedom fixed before examining results. F tests compared nonlinear and linear models on the same donor by cell type units, with Benjamini-Hochberg correction within cohort separately for linear and nonlinear comparisons. For annotation stability, excluded and unassigned cells were tabulated by age and tissue or cohort, and Spearman tests assessed age associations of excluded and unassigned fractions. A fixed canonical marker panel was evaluated by donor-by-cell-type log counts per 10,000 expression with age, sex, and depth covariates, requiring at least six donors and 20 cells per donor-by-cell-type unit, with Benjamini-Hochberg correction across targeted marker tests. A change in a marker was not equated with identity loss. The main gene-level differential-expression models used linear age slopes. Signature transport additionally received categorical age-group models as described in the categorical signature tests subsection.

\subsection*{Statistical families and multiplicity}

Each analysis family was defined before correction. A correction family is the set of tests corrected together. Benjamini-Hochberg correction \cite{ref34} was applied within the stated family. Mouse differential expression was corrected within each tissue-by-cell-type unit. Random-signature empirical p values were corrected separately across the 21 MSSM cell types and the 27 PsychAD cell types. The PBMC matched null used 200 draws; all other transport matched nulls used 2,000 draws. The primary composition family is defined in the primary composition family subsection above. Follow-up families were corrected within each dataset, analysis, depth, and model slice, with pooled groups as a separate family. Genotype-Tissue Expression families were corrected within each track. Whole-expression vectors were corrected within each species and cohort. Concordance families are defined in the concordance subsection above. Cross-lineage marker leakage and the separately measured Shannon entropy were corrected within the mouse lung depth sweep. Interneuron differential expression was corrected within each subtype and cohort, and coexpression-block permutation supplied one test per subtype. Nonlinear age models were corrected within cohort separately for linear and nonlinear comparisons. The annotation-stability marker panel formed one family of 187 tests; non-significance was not treated as equivalence. The donor-level depth tests, the between-donor distance-variance tests, and the survivor-bias tests reported p values without a multiple-testing family spanning the three tests.

Controlled PsychAD donor-level values and identifiers were not exported. Primary, secondary, and exploratory families are labeled as such in the text.

\section*{Results}

\subsection*{Per-cell expression concentrates on fewer genes from maturity to old age}

In human heart and blood, within-cell scatter and the mature-silent ectopic count declined with age. Shannon entropy declined significantly in blood but not in heart.

The mature-silent ectopic count is the count of genes a cell expresses that its own cell type keeps silent in mature cells: genes detected in under 1 percent of mature cells of the target type at matched depth.

Full-depth cell-level tests give no general rise in per-cell randomness. None of the eleven endpoints showed a rise in per-cell randomness: the ten stratified-global concentration endpoints showed no rise in the Gao et al. heart cohort (Genome Biology 2026) and the Yazar et al. blood cohort, and drift, the headline endpoint, is null in both cohorts. The eleven endpoints are the ten stratified-global endpoints, five measures in two cohorts, plus drift, counted once as the headline endpoint. The five measures are, per cohort: scatter, Shannon entropy, Kullback-Leibler divergence, square-root Kullback-Leibler divergence, and the mature-silent ectopic count. Of the five measures, only scatter is the primary endpoint; the other four are supporting measures of the same pattern (see the table below).

\begin{center}
\captionof*{table}{The eleven endpoints. Ten are stratified-global concentration endpoints: five measures in two cohorts. The eleventh is drift, the headline endpoint, counted once (see the drift section). Each stratified-global endpoint is computed separately within each cell type and then combined across all cell types in the cohort: the entirety of the blood cells in the Yazar et al. blood cohort and the entirety of the heart cells in the Gao et al. heart cohort. Of the five measures, only scatter is the primary endpoint; the other four are supporting measures of the same pattern.}
\small
\begin{tabular}{lll}
\toprule
Endpoint & Primary or supporting & Coverage \\
\midrule
scatter & Primary & All cell types, pooled \\
drift, headline endpoint (see the drift section) & Headline & Six cohorts, counted once \\
Shannon entropy & Supporting & All cell types, pooled \\
Kullback-Leibler divergence & Supporting & All cell types, pooled \\
square-root Kullback-Leibler divergence & Supporting & All cell types, pooled \\
mature-silent ectopic count & Supporting & All cell types, pooled \\
\bottomrule
\end{tabular}
\end{center}

Scatter is the primary endpoint. Shannon entropy, Kullback-Leibler divergence, and the mature-silent ectopic count measure the same concentration pattern in different ways, so the concentration claim rests on a single pattern, measured four ways in two cohorts. A change counts as a positive finding only when the slope is significant in the claimed direction with adequate power; rows pooled across cell types within each cohort carry no Benjamini-Hochberg q because the rule applies per endpoint, not to a family of endpoints. No correction family covers the headline corroborating endpoints jointly, so the concentration claim as a whole is reported without a joint q: the four measures are four views of one pattern, not four independent tests.

Per-type BH-significant falls include Yazar et al. natural killer cell scatter (q = 1.33e-07), CD14-positive monocyte scatter (q = 0.00360), effector memory CD8 drift (q = 0.00215), and natural killer drift (q = 0.00215). Drift is null in both cohorts (Gao et al. heart minus 0.0130 per decade, p = 0.594; the Yazar et al. blood cohort minus 0.0044, p = 0.266). The null holds only in the primary specification: in the Yazar et al. blood cohort, the spline-residual arm falls (minus 0.0261 per decade, p = 0.022) and the 1,500-molecule rarefied arm falls (minus 0.0221, p = 0.0021). Within-donor scatter falls with age in both cohorts (Gao et al. heart minus 0.0723, p = 0.041; the Yazar et al. blood cohort minus 0.0197, p = 6.69e-05), opposite the randomness prediction. No 3,000-molecule scatter arm was run. Raw mean scatter is flat in the Gao et al. heart cohort (young 0.6029, old 0.6048), so the Gao et al. heart fall is a covariate-adjusted association. Across the mature spans the falls are about 0.44 standard deviations in the Gao et al. heart cohort (6.1 decades, ages 30 to 91) and about 0.13 in the Yazar et al. blood cohort (6.7 decades, ages 30 to 97). Three donors from one 2021 study (GSM4742854\_Adult1, age 35; GSM4742855\_Adult2, age 42; GSM4742856\_Adult3, age 42) are the three lowest mean-scatter donors and form the low cluster near minus 3 to minus 4.5. A refit without those three donors keeps the Gao et al. heart slope at minus 0.0935 per decade (p = 0.0300), so those three donors do not drive the adjusted slope.

Shannon entropy falls in blood (minus 0.0298, p = 0.0036; about 0.20 standard deviations across 6.7 decades) and is not statistically significant in heart (minus 0.100, p = 0.054; about 0.61 across 6.1 decades). The Gao et al. heart value spans p 0.034 to 0.073 across defensible specifications (primary minus 0.1001, p = 0.0539; depth-by-cell-type minus 0.1013, p = 0.0344; rarefied at 1,500 molecules p = 0.0648; rarefied at 3,000 p = 0.0727), so it is not used as corroboration. Shannon entropy in the Yazar et al. blood cohort is null at 3,000-molecule rarefaction (p = 0.281), on 496 donors only; the same 496 donors are also null at 1,500 molecules (p = 0.404), so the 3,000 null is subset-driven, not depth-driven. Under rarefaction, the sign stays the same in 89 of 96 donor-by-cell-type rows at 1,500 molecules and 61 of 63 at 3,000 molecules.

The mature-silent ectopic count falls in both cohorts (Gao et al. heart minus 0.127, p = 0.031, about 0.77 standard deviations across 6.1 decades; the Yazar et al. blood cohort minus 0.033, p = 0.0031, about 0.22 across 6.7 decades), opposite the prediction. A related singleton-fraction metric, the fraction of genes detected in exactly one cell, rises in the Gao et al. heart cohort (slope 0.151, p = 0.0116), but the conclusion rests on the mature-silent ectopic count; the singleton fraction is a secondary ratio metric, not the endpoint. The pooled center distance, all cell types together, in the Yazar et al. blood cohort is positive (p = 2.99e-05) while the within-cell-type result is null (p = 0.266), which reads as a composition effect, not drift.

The same concentration tests applied to post-mortem dorsolateral prefrontal cortex (DLPFC) brain-bank tissue from 209 MSSM control donors aged 30 years and older, comprising 823,904 cells after the 1,500-molecule gate, did not replicate the concentration fall in this exploratory single-cohort analysis. All pooled and stratified-global rows were null: pooled Hellinger scatter changed by plus 0.000414 per decade (p = 0.528) and its stratified-global effect was minus 0.000851 standard deviations (p = 0.946), pooled Shannon entropy changed by minus 0.00248 per decade (p = 0.464) and its stratified-global effect was minus 0.00952 standard deviations (p = 0.662). For the mature-silent ectopic count depth strata (the strata are the 1,500-to-2,500, 2,500-to-4,500, 4,500-to-9,000, and 9,000-to-18,000 molecule-per-cell bands), pooled slopes for the four bands were plus 0.020 (p = 0.961), plus 0.375 (p = 0.364), plus 0.378 (p = 0.423), and minus 0.379 detected genes per decade (p = 0.478), while the stratified-global summaries for the 1,500-to-2,500 and 2,500-to-4,500 bands also did not pass (p = 0.107 and p = 0.072). The only three rows passing BH correction were microglial and all were positive, opposite to concentration: scatter rose by 0.001707 per decade (p = 6.39e-05, q = 0.0012; 196 donors, 36,721 cells), the mature-silent ectopic count in the 1,500-to-2,500 band rose by 1.2637 detected genes per decade (p = 0.0106, q = 0.021; 117 donors), and the mature-silent ectopic count in the 2,500-to-4,500 band rose by 1.181 detected genes per decade (p = 0.0102, q = 0.041; 171 donors). These exploratory microglial associations require cautious interpretation because the mature-silent ectopic marker sets contained only 1 to 9 markers, the 30-to-39-year reference contained only 8 donors, and no batch, post-mortem interval, RNA integrity number (RIN), or processing-cohort metadata were available, leaving residual technical confounding possible.

Within-cell scatter falls with age in the Gao et al. heart cohort and in the Yazar et al. blood cohort (Figure 5). Scatter is the mean Hellinger distance between one cell's expression profile and the leave-one-out mean profile of the same cell type from the same donor. Hellinger distance is 0 when two profiles have identical gene shares and 1 when they share no genes. Values are standardized within cell type: the cell-type mean is subtracted and the result is divided by the cell-type standard deviation. The Gao et al. heart slope is minus 0.0723 standard deviations per decade (p 0.041). The Yazar et al. blood slope is minus 0.0197 (p 6.69e-05). Pooled center distance rises with age in the Yazar et al. blood cohort. Pooled center distance is the mean Hellinger distance from the 30-to-39-year baseline reference. The slope is plus 0.0400 standard deviations per decade (p 2.99e-05). The stratified drift slope is minus 0.0044 (p 0.266), so the pooled rise reads as a composition effect. Shannon entropy falls with age in the Gao et al. heart cohort and in the Yazar et al. blood cohort. Shannon entropy is a per-cell measure of how spread out a cell's expression is across genes. Values are standardized within cell type. The Gao et al. heart slope is minus 0.1001 standard deviations per decade (p 0.054). The Yazar et al. blood slope is minus 0.0298 (p 0.0036). Slopes are fit per donor by cell type, except pooled center distance, which is fit per donor. Values are partial residuals after removing sex, batch, and depth, so the adjusted slope is not visible in the raw values alone. The raw values run the other way in two cases: raw Gao et al. heart scatter rises with age (plus 0.0637, unclustered p 0.030) while the adjusted slope falls, and the raw Yazar et al. pooled center distance falls (minus 0.0855, unclustered p 0.00023) while the adjusted slope rises.

Between-donor distance does not rise from maturity to old age. Donor distances to the mature reference shrink with age in blood (slope minus 0.0261 standard deviations per decade, p = 3.55e-06, n = 925 donors; epsilon 1e-08) and are null in heart (minus 0.0075, p = 0.767, n = 104), and within-donor cell scatter falls in blood (minus 0.0776, p = 1.97e-13) and is null in heart (minus 0.0619, p = 0.085). The blood distance slope keeps the same sign at all fixed depths: minus 0.1192 at 500 molecules (p = 2.5e-12), minus 0.0819 at 1,500 (p = 2.1e-10), and minus 0.0600 at 3,000 (p = 0.0176). The pooled variance ratio of old to mature donors is null in heart (ratio 1.048, Levene p = 0.623, interval 0.388 to 6.457) and raw-positive but not robust to pool residualization in blood (ratio 1.543, Levene p = 3.46e-05, interval 1.075 to 2.624; after pool residualization ratio 1.578, Levene p = 0.137, interval 1.062 to 2.582). The Levene test and the bootstrap interval disagree in the residualized arm, so that arm is not claimed as a widening signal. The heart interval is wide because the mature reference has only 12 donors.

Two per-cell-type gene-level widening signals survive in the Yazar et al. blood cohort only, as exceptions to the global concentration pattern. Naive CD4 T cells show a mean log variance ratio of plus 0.278, one-sided q = 0.0280 in the batch arm; plus 0.318, one-sided q = 0.0080 depth-only. Naive CD8 T cells show plus 0.456, one-sided q = 0.0080 batch; plus 0.622, one-sided q = 0.0080 depth-only. These ratios use epsilon 1e-08; at epsilon 0.001 they are plus 0.213 for naive CD4 and plus 0.430 for naive CD8, with q values unchanged. The pooled across-type result goes the other way (minus 0.103 in the batch-adjusted model), so this is a per-cell-type signal. The global pattern stays one of concentration, and these two per-type signals are exceptions to it.

In mouse lung, with marker sets built from 18-month mice and 10 mature mice scored, no per-cell-type or global cross-lineage marker leakage result reaches q below 0.05 at any depth from 500 molecules to full depth. The full-depth global effect is minus 0.15 standard deviations per 15 months (95 percent interval minus 1.11 to plus 0.81, p = 0.73), with a minimum detectable effect of 1.34 standard deviations: underpowered, not equivalent to zero, in this mature 18-month-marker refit, distinct from the young-reference sweep in Appendix A. Shannon entropy in the same mice is inconclusive at every depth, with effects of plus 0.17, plus 0.14, plus 0.14, and minus 0.17 standard deviations at 500, 1,500, and 3,000 molecules and full depth (all p above 0.71) and minimum detectable effects of 1.42 to 2.62 standard deviations.

A replication attempt in human lung used control lungs from an idiopathic pulmonary fibrosis cohort, donors aged 30 and older (12 to 20 donors per cell type), and found no significant entropy association in any of 12 method-by-cell-type combinations, covering the De Man et al. published Kullback-Leibler measure and Shannon entropy; no q is below 0.05. The 32 Baylor lungs from the published lung aging atlas could not be tested because no public barcode-level cell labels exist for them, so the published human lung entropy finding was not tested in its own cohort by this study.

\begin{figure}[htbp]\centering\includegraphics[width=0.92\textwidth]{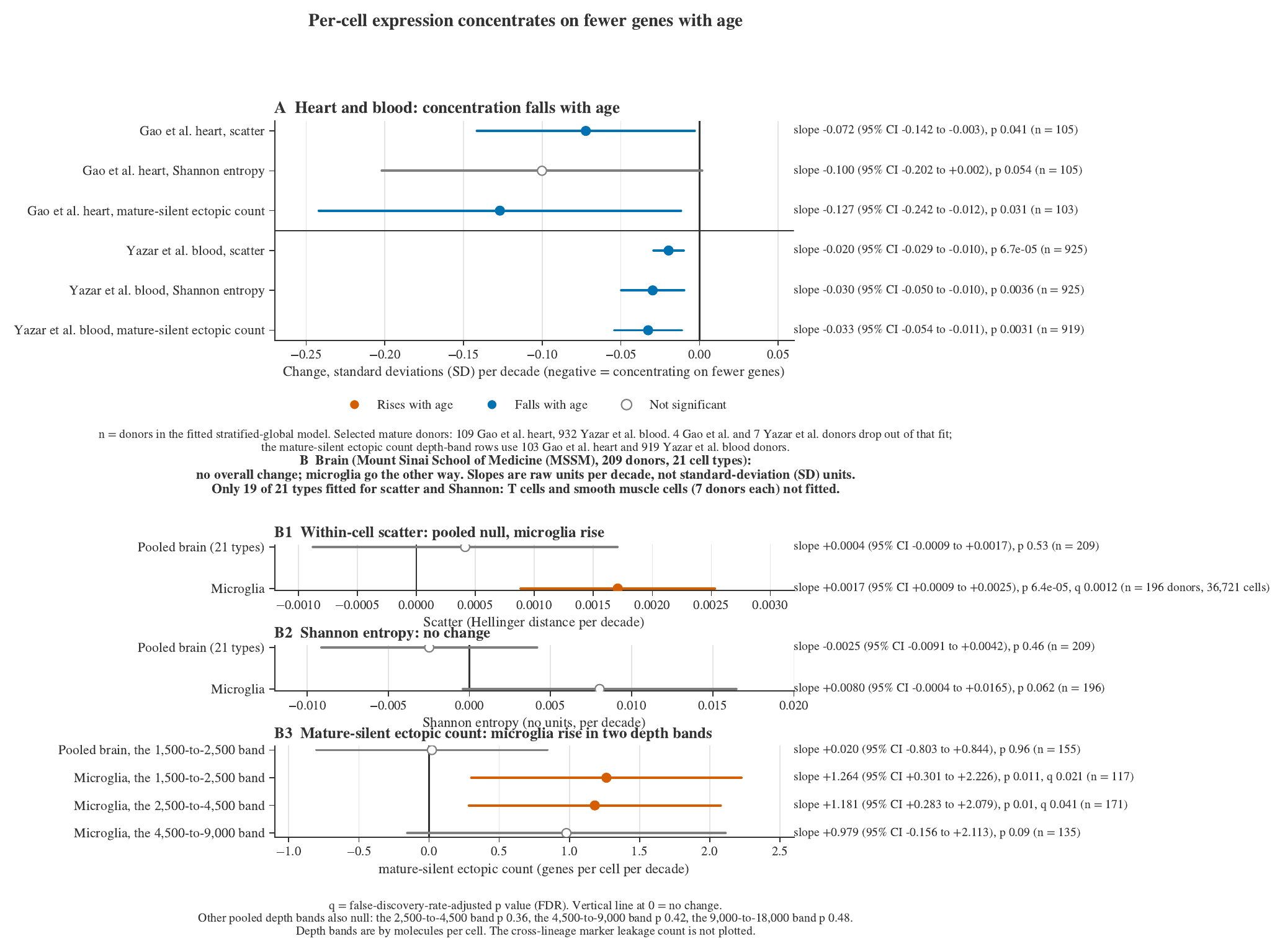}\caption{Within single cells, expression concentrates on fewer genes with age in human heart and blood, but not in brain. (A) Change per decade in standard deviations (SD) for three measures in the Gao et al. heart cohort (Genome Biology 2026) and the Yazar et al. blood cohort, in donors aged 30 years and older. Scatter is the spread of single-cell expression profiles within a cell type, measured as Hellinger distance, a distance between two expression profiles that is 0 when the profiles share the same gene shares and 1 when they share no genes. Shannon entropy is a per-cell measure of how spread out a cell's expression is across genes. Mature-silent ectopic count is the count of genes a cell expresses that are silent in mature cells of its own type (the mature-silent ectopic count; the cross-lineage marker leakage count is not plotted here). Method: slopes are fit per donor by cell type on partial residuals after removing sex, batch, and depth, and values are standardized within cell type. All three measures fall in heart and blood: Gao et al. heart scatter minus 0.072 SD per decade (p 0.041, 105 donors), Yazar et al. blood scatter minus 0.020 (p 6.7e-05, 925 donors), Yazar et al. blood Shannon entropy minus 0.030 (p 0.0036, 925 donors), Gao et al. heart mature-silent ectopic count minus 0.127 (p 0.031, 103 donors), and Yazar et al. blood mature-silent ectopic count minus 0.033 (p 0.0031, 919 donors). Gao et al. heart Shannon entropy is borderline at minus 0.100 (p 0.054, 105 donors) and is shown open. Selected mature donors are 109 in heart and 932 in blood; fitted donor counts are lower (105 and 925 for scatter and Shannon entropy, 103 and 919 for the mature-silent ectopic count) because some selected donors lack eligible cells. The full-range Yazar et al. total is 981 donors. Panel A rows carry no false-discovery-rate-adjusted p value (q), because the correction rule applies per endpoint, not to a family of endpoints. (B) Brain: Mount Sinai School of Medicine (MSSM) brain samples, 209 donors aged 30 years and older, 21 cell types. Pooled brain rows show no overall change: pooled scatter p 0.53, pooled Shannon entropy p 0.46, and pooled mature-silent ectopic count in the 1,500-to-2,500 band p 0.961 (grey, open). Microglia go the other way: within-cell scatter rises by 0.001707 raw units per decade (p 6.4e-05, q 0.0012, 196 donors, 36,721 cells) and the mature-silent ectopic count rises in two depth bands, the 1,500-to-2,500 band by 1.264 genes per decade (p 0.011, q 0.021, 117 donors) and the 2,500-to-4,500 band by 1.181 genes per decade (p 0.010, q 0.041, 171 donors). Slopes here are raw units per decade, not SD units, so panels A and B are on different scales. Depth bands are by molecules per cell: 1,500 to 2,500; 2,500 to 4,500; 4,500 to 9,000; 9,000 to 18,000. The pooled mature-silent ectopic count is null in the three unplotted bands only (p 0.36 to 0.48); the plotted pooled band, 1,500 to 2,500 molecules per cell, has p 0.961 and is not in that range. Conclusion: within-cell expression concentrates in heart and blood, shows no overall change in brain, and microglia alone move the other way in this exploratory single-cohort brain analysis.}\end{figure}

\subsection*{One surviving candidate, one technical observation, and one inconclusive signal}

This section tests whether the concentration fall in heart and blood could be an artifact. Two artifact explanations stand out: gene-level noise could rise with age, and captured depth could fall with age. The first two findings test those explanations, and the third tests a per-type scatter rise. Each finding below is judged against the pooled concentration fall. None of the three overturns that fall.

Three findings follow: one biological candidate with an unresolved mechanism, one technical observation, and one inconclusive signal.

First, residual dispersion in naive CD4 T cells is a biological candidate with an unresolved mechanism. In the Yazar et al. blood cohort, the primary slope is plus 0.00071 residual dispersion units per decade (p = 5.174e-08, q = 8.279e-07, 777 donors), the only cell type to pass in either follow-up cohort. Finite-cell calibration removes 56 percent of that slope in the mature window: the debiased slope is plus 0.000313 (p = 0.000638), and 0.000295 after depth adjustment (p = 0.00106). The unadjusted arm (p = 0.814) and the rarefied arm (p = 0.797) are null, and the slope falls with log cell fraction (regression coefficient minus 0.00111, p = 4.48e-07). The signal passes the prespecified decision rule, but its mechanism is unresolved, so it is presented as a candidate. In the Gao et al. heart cohort, zero of 13 evaluated types pass; in the Yazar et al. blood cohort, one of 16 evaluated types passes. The pooled Yazar et al. all-cells row does not pass. This is a single-type exception. Naive CD4 residual dispersion is gene-level noise in one cell type, not cell-level scatter, so it does not bear on the pooled concentration pattern.

Second, captured library depth falls with age in four MSSM neuron types: broad GABAergic neurons minus 0.1039, VIP minus 0.0877, parvalbumin minus 0.0839, and somatostatin minus 0.0524 log molecules per decade (q = 2.76e-05, 6.74e-05, 3.65e-04, and 0.0064; N = 153, 193, 185, and 174). Postmortem interval, brain bank, RNA quality, processing batch, and technical principal components were unavailable in the input, so postmortem and selection explanations remain unresolved. This is an age-associated captured-library-depth decline, a technical observation rather than evidence of altered biological transcriptional output. Sloan and colleagues, in the same tissue, report somatostatin-positive neuron density falling with age \cite{ref44}; that composition change offers an alternative explanation for the somatostatin depth result that was not tested. The depth result therefore remains an age-associated captured-depth decline with unresolved explanations, including this composition alternative. The depth fall is in MSSM neurons, and depth per cell does not fall in heart or blood, so it cannot explain the scatter fall.

Third, within-cell scatter (not fraction) in naive CD8 T cells in blood rises with age in the Yazar et al. blood cohort on the primary model (standard deviation slope 0.0498 per decade, p = 5.92e-05, q = 4.74e-04, 344 donors, 17,878 cells), the one per-type exception among the 16 Yazar et al. per-type scatter rows. That signal does not survive the paper's own robustness checks: adding log total cells removes it (slope 0.0080, p = 0.526, q = 0.727), removing pool fixed effects reverses its sign (minus 0.0312, p = 0.131), and 20-cell subsampling removes it (minus 0.0016, p = 0.887). It survives rarefaction at 1,500 molecules (0.0885, p = 5.5e-06) and spline residuals (0.0925, p = 6.9e-05), but the cell-count-adjusted check is binding on robustness, so the scatter signal is inconclusive. Batch explains 82 percent of the outcome variance (batch partial R2 0.817) and the jackknife bias is 28 percent of the slope. The naive CD8 cell population as defined in old donors is also increasingly contaminated by memory-like, clonally expanded cells, a composition shift rather than per-cell randomness \cite{ref45,ref46}. The naive CD8 scatter signal is inconclusive, so it does not bear on the concentration pattern.

In heart and blood, depth per cell does not decline with age after batch adjustment. In heart (109 donors at 30-plus), the adjusted slope of mean log molecules on age is plus 0.00563 per decade (p = 0.604). In blood (932 donors), it is plus 0.000433 (p = 0.742). Captured cell counts fall in blood: log total cells per donor decline 0.02919 per decade after pool adjustment (p = 2.08e-06), about 2.9 percent fewer captured cells per decade. That is a count of captured cells, not depth per cell.

\subsection*{A mature-to-old signature exists, and it differs from the young-to-old signature}

Marrow dominates the mature-to-old signature from 18-month versus 30-month mice, and that signature barely overlaps the young-to-old signature.

The cleaned mature-to-old signature (1,914 genes) was built from differential expression between 18-month mature animals and 30-month old animals, with animals aged 21 and 24 months excluded. It holds 1,119 up-regulated and 795 down-regulated genes with age, of which 1,724 map one-to-one to human genes. The cleaned mature-to-old signature barely overlaps the 139-gene young-to-old signature (Appendix A): 52 genes are shared, 27 of those 52 reverse direction, 87 are lost, and 1,862 are gained. It is about fourteen times the size of that signature under the same significance rules but a different contrast, and the cause of the size difference is not established. Classic aging-gene positive controls (Cdkn2a, Spp1, Apoe, Igfbp3, Lgals3) were not significant in the top derivation unit, marrow granulocytopoietic cells; Igfbp3 was untestable (absent after count filtering).

Only 36 of 151 mouse tissue-by-cell-type units were eligible for derivation, 11 kidney, 12 lung, and 13 marrow units; the rest lacked at least three mice and 50 cells on both sides of the contrast. Five tissues had no 30-month mice at all: bladder, tongue, mammary gland, skin, and thymus. Of its 1,914 genes, 1,803 are supported only by marrow, 88 have any kidney support, and 26 have any lung support. Donor-held-out checks re-derived the signature after holding out one mouse per side, and the split that kept marrow eligible matched the predicted direction in 32 of 32 checks, using a freshly derived 687-gene signature (609 genes shared with the cleaned signature). The signature is the probe for the transport tests, and the transport results are reported in the companion paper.

\subsection*{Within-tissue concordance passes in mouse only}

Gene-level age effects share direction across mouse cell types more than permuted age labels allow, but not human, and limb muscle alone carries the signal.

The concordance test compares gene-level age-effect vectors between cell types within a tissue or cohort, against a joint donor-permutation null, as defined in Methods. Mouse within-tissue concordance passes the primary two-test family (mouse within-tissue and human within-cohort): observed mean Pearson 0.2105 against a null mean of 0.1465 (p = 0.0220, q = 0.0440; q is a permutation p value, not a probability of a positive effect), across 59 concordance units and 14 mice. The female null is coarse: only 4 of the 14 mice are female, giving 6 distinct joint age assignments. The excess over the null (0.064) is smaller than the smallest effect this test could detect at 80 percent power (0.068), and the joint null mean is 70 percent of the observed correlation, so most of the correlation is donor sharing across cell types, not age concordance. The test asks whether gene-level age effects point the same way in different cell types from the same donor. The null shuffles each donor's age label once and reuses it for all that donor's cell types, so cell types from the same donor still share a donor; most of the observed correlation comes from that sharing, not from age. The six-row family also passes (q = 0.0460) but is a sensitivity, not the primary, because its three gene sets test the same hypothesis with overlapping genes. The signal is carried by limb muscle alone (observed 0.428 against a null mean of 0.190, p = 0.001, q = 0.007 across seven tissues); marrow (0.292 against 0.189, p = 0.019) fails correction across tissues (q = 0.066) and is not a carrier. Mouse cross-tissue concordance is null (0.0604, p = 0.1029). Human concordance is null (0.1793 against a null mean of 0.2126, p = 0.8152) across 127 units and 416 donors in seven cohorts. Shared cell-type names across species are not proven evolutionary matches; the paper reports no conserved direction. Fly and worm concordance are exploratory mature refits, not part of the primary mammalian family (see the four-level hierarchy subsection below).

\subsection*{How agreement changes as the comparison widens: a four-level hierarchy}

Age-effect agreement falls across four widening levels, from single cell types to whole species (Figure 6). The concordance test above asks one question at one width: do gene-level age effects agree within a tissue? The same question can be asked at four widths, from a single cell type up to whole species. A slope vector is the list of per-gene age slopes for one unit. Concordance is the mean pairwise Pearson correlation of slope vectors between units. Per-cell-type age signal asks whether single cell types show age signal at all. Within-tissue agreement asks whether cell types agree within one tissue or cohort. Whole-species agreement asks whether they agree across tissues or cohorts of one species. Cross-species agreement asks whether they agree across species. The per-cell-type age-signal step is part of this hierarchy, as are the human cross-cohort and fly head-versus-body whole-species rows. The fly and worm within-tissue rows are mature refits from the concordance analysis.

Per-cell-type age signal exists in mouse, human, fly, and worm, but it is concentrated, not broad, except in fly. Of 311 units, mouse has 59 units, 13 with at least one gene at q below 0.05, median 0, total 2,884 significant genes; 2,769 of those, 96.0 percent, sit in three limb-muscle units (mesenchymal stem cells 1,916 of 10,633 genes, endothelial cells 642, macrophages 211). Human has 127 units, 35 with at least one gene, median 0, total 8,771; the three largest are all Mount Sinai School of Medicine (MSSM) brain units (L2/3 intratelencephalic projecting glutamatergic neurons 1,676 of 22,286 genes, L2/3-6 intratelencephalic projecting glutamatergic neurons 1,551, microglial cells 1,131), together 4,358 genes, 49.7 percent of the human total. Fly has 99 units, 87 with at least one gene, median 141.5, total 30,418, with 7 units having no identifiable age slope. Worm has 10 units, 5 with at least one gene, median 2, total 2,868, of which 2,821, 98.4 percent, sit in embryonic cells (2,358 genes) and germline cells (463). Zebrafish (14 units) and naked mole rat (2 units) have zero significant genes, but with 6 fish and 5 animals those nulls are unpowered.

Within-tissue agreement holds in mouse, fly, and worm, and not in human. The mouse and human rows are the primary two-test family reported above: mouse 0.2105 against a null mean of 0.1465 (p = 0.0220, q = 0.0440), human 0.1793 against 0.2126 (p = 0.8152). Fly within-tissue agreement passes (0.2191 against a null mean of 0.0381, p = 0.0010, 99 units, 72 pools), as does worm (0.3621 against 0.1601, p = 0.0120, 10 units, 9 pools). The fly and worm rows are exploratory: they are not part of the primary mammalian family, and they use their own mature windows, 30-plus days for fly and 6-plus days for worm.

Whole-species agreement holds only in fly. Mouse cross-tissue concordance is null (0.0604 against a null mean of 0.0297, p = 0.1029, 1,451 pairs). Human cross-cohort concordance is null on the pair-weighted primary (0.0139 against a null mean of 0.0001, p = 0.0729, 6,675 pairs), but the result depends on weighting: equal cohort-pair weighting passes (0.0161, p = 0.0260). The strongest human slice is the same cell type in different cohorts (0.2986, p = 0.0010, 28 pairs). Fly head-versus-body agreement passes (0.0867 against a null mean of 0.0122, p = 0.0020, 92 units, 2,016 pairs). Worm, zebrafish, and naked mole rat each have a single stratum, so their within-tissue result is their whole-species result and no separate whole-species test exists.

Cross-species agreement holds nowhere it could be tested. The matched gene test and the pathway test are the cross-species rows. Pairs were matched by tissue and exact cell-type name; for each pair, the mouse signature genes for that unit were checked for the same age direction in the matched human unit. In the matched gene test, pooled sign agreement is 0.391 with the eligibility floor applied, over 294 pair-gene rows in 27 matched mouse-human pairs, and 0.388 without it, over 299 rows in 28 pairs, below the 0.5 expected by chance, with rank and linear correlations near zero (Spearman 0.043 and 0.027, Pearson 0.058 and 0.050). Permutation p values for the floored sign agreement are 0.026 under gene-label shuffles and 0.055 under donor-age permutations, so the below-chance sign result is null-sensitive: it passes under the gene-label null and sits just above 0.05 under the donor-age null. In the pathway test, at the level of biological functions, 0 rows agree, 0 disagree, and 1,423 of 1,423 are unclear, while counting directions without a significance threshold gives 280 agreements of 1,423 rows, 19.7 percent, against 38.6 percent expected if mouse and human directions were independent. A row could be AGREE or DISAGREE only if both sides were coherent, meaning at least 80 percent of the genes that moved on each side pointed the same way; 1,104 of 1,423 rows were coherent on the mouse side, 195 on the human side, and 163 on both sides, and counting directions the same way among those 163 rows gives 43 agreements, 26.4 percent. The one row that changed was leukocyte activation (GO:0045321) in the marrow hematopoietic precursor pair, where the mouse side was 40 up and 1 down but the human side was 8 positive, 27 negative, and 2 unchanged, below the 80 percent bar. The null p value for the pathway verdicts is 1.0. No p value is reported for this direction-only comparison. No matched cell-type pair exists for fly, worm, zebrafish, or naked mole rat under the exact-name rule, so cross-species agreement is not testable for them.

The hierarchy shows the age signal is local: it exists in single cell types, agrees within a tissue in mouse, fly, and worm, agrees across tissues only in fly, and agrees across species nowhere. Three limits qualify this reading. First, the mouse per-cell-type signal is 96.0 percent limb muscle, and the 30-month mice are a separate sequencing batch from the 18- to 24-month mice with no chemistry or batch field in the cleaned files, so a batch confound at 30 months cannot be checked from this data. Second, the human cross-cohort result depends on pair weighting, and the cohort-pair slices are uncorrected parts of one null test, not independent findings. Third, per-cell-type correction is within each unit only, with no correction across the 311 units, so the per-species pass results are descriptive, not family-wise claims.

\begin{figure}[htbp]\centering\includegraphics[width=0.92\textwidth,height=0.75\textheight,keepaspectratio]{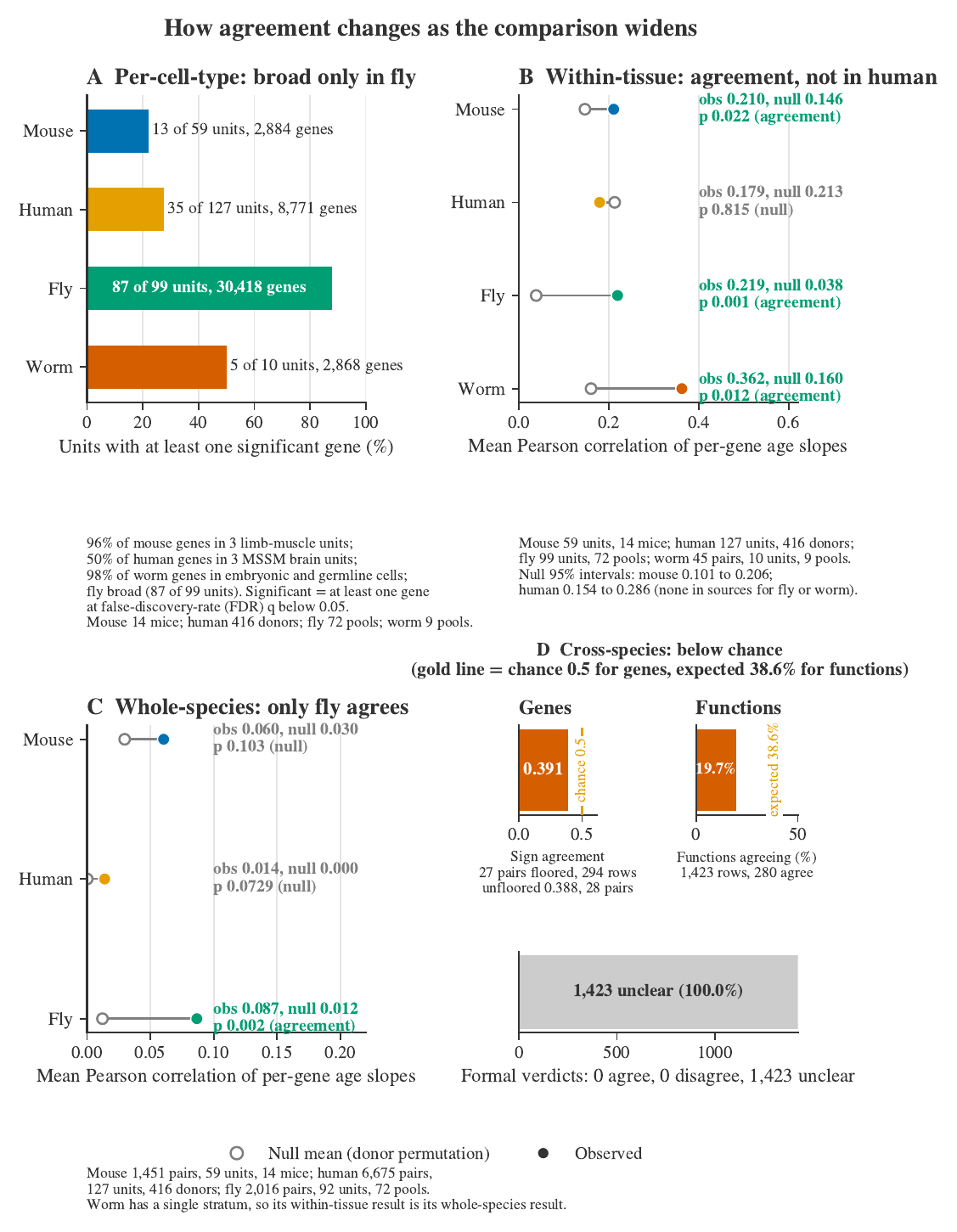}\caption{How agreement changes as the comparison widens: a four-level hierarchy. A unit is one cell type in one tissue or cohort, one separate test. Method: per-gene age slopes are compared between cell types, tissues, cohorts, or species, and each observed mean correlation is tested against a donor-permutation null, which assigns one permuted age to each donor and shares it across all of that donor's cell types, so it permutes ages, not genes. (A) Single cell types. Share of units with at least one gene changing with age at a false-discovery-rate-adjusted p value (q) below 0.05 from the Benjamini-Hochberg (BH) correction. Mouse: 13 of 59 units pass, 2,884 significant genes, and 2,769 of those, 96.0 percent, sit in three limb-muscle units (mesenchymal stem cells 1,916 genes, endothelial cells 642, macrophages 211). Human: 35 of 127 units pass, 8,771 genes, and 4,358 of those, 49.7 percent, sit in three Mount Sinai School of Medicine (MSSM) brain units (L2/3 intratelencephalic projecting glutamatergic neurons 1,676 genes, L2/3-6 intratelencephalic projecting glutamatergic neurons 1,551, microglial cells 1,131). Fly: 87 of 99 units pass, 30,418 genes, median 141.5 genes per unit, so the signal is broad only in fly. Worm (Caenorhabditis elegans, C. elegans): 5 of 10 units pass, 2,868 genes, and 2,821 of those, 98.4 percent, sit in embryonic cells (2,358 genes) and germline cells (463). Zebrafish (14 units) and naked mole rat (2 units) have zero significant genes, but with 6 fish and 5 animals those nulls are unpowered. (B) Within one tissue or cohort. Observed mean correlation of per-gene age slopes between cell types (filled dot) against the donor-permutation null mean (open circle). Agreement holds in mouse (observed 0.2105 against null 0.1465, p 0.022, q 0.0440), fly (0.2191 against 0.0381, p 0.0010), and worm (0.3621 against 0.1601, p 0.0120), but not in human (0.1793 against 0.2126, p 0.815). (C) Across tissues or cohorts of one species. Agreement holds only in fly, head versus body (observed 0.0867 against null 0.0122, p 0.0020, 92 units, 2,016 pairs). Mouse cross-tissue is null (0.0604 against 0.0297, p 0.103, 1,451 pairs). Human cross-cohort is null on the pair-weighted primary (0.0139 against 0.0001, p 0.0729, 6,675 pairs), but the verdict depends on weighting: equal cohort-pair weighting passes (0.0161, p 0.0260). Worm has a single stratum, so its within-tissue result is its whole-species result. (D) Across species. The matched-gene test compares age effects for genes in the cleaned mature-to-old signature (1,914 genes) in matched mouse-human cell-type pairs, matched by tissue and exact cell-type name. With the eligibility floor applied, pooled sign agreement is 0.391 over 294 pair-gene rows in 27 matched mouse-human pairs, against 0.5 expected by chance; without the floor it is 0.388 over 299 rows in 28 pairs. Rank and linear correlations are near zero (floored Spearman 0.043, Pearson 0.058). The below-chance sign result is null-sensitive: permutation p 0.026 under gene-label shuffles and 0.055 under donor-age permutations. Biological functions go the same way: 280 of 1,423 rows agree in direction, 19.7 percent, against 38.6 percent expected if mouse and human directions were independent, with formal results 0 agree, 0 disagree, and 1,423 unclear; no p value is reported for this direction-only comparison. Conclusion: the age signal is local. It exists in single cell types, agrees within a tissue in mouse, fly, and worm, agrees across tissues only in fly, and agrees across species nowhere it could be tested.}\end{figure}

\subsection*{Interneuron correlations replicate across two cohorts}

Human interneuron age effects correlate between MSSM and HBCC, but they form no shared gene program.

Genome-wide age-effect correlations between MSSM and HBCC at 30-plus are strong for VIP (Pearson r = 0.7523 across 1,862 genes), parvalbumin (r = 0.6299 across 1,797 genes), and somatostatin interneurons (r = 0.6996 across 1,826 genes). Same-direction associations passing false discovery rate in both cohorts number 4 VIP, 8 parvalbumin, and 41 somatostatin genes, against hypergeometric expectations of 0.60, 1.00, and 11.66, with coexpression-block permutation p = 0.001 for each subtype, the smallest value 1,000 permutations allow. The broad GABAergic comparator has a weaker correlation (r = 0.4085), no same-direction genes passing false discovery rate in both cohorts, and block-permutation p = 1.0 (Figure 7). The finding is a replication of correlation. The three-subtype shared-gene intersection on the unmoderated test contains only TRMT11. TRMT11 is a replicated statistical association of unknown significance: a tRNA methyltransferase with age slopes of 0.00205 to 0.00406 log counts per 10,000 per year, about 2 to 4 percent per decade, expressed at about 4 counts per 10,000, with no established aging biology. Under depth-adjusted ordinary least squares, no gene passes false discovery rate correction in all three subtypes in both cohorts, so TRMT11 rests on the precision-weighted least squares fit alone. A test in SEA-AD middle temporal gyrus (MTG), 15 donors without dementia, did not replicate the gene program, so generalizability is limited to the MSSM and HBCC cohorts.

\begin{figure}[htbp]\centering\includegraphics[width=0.92\textwidth]{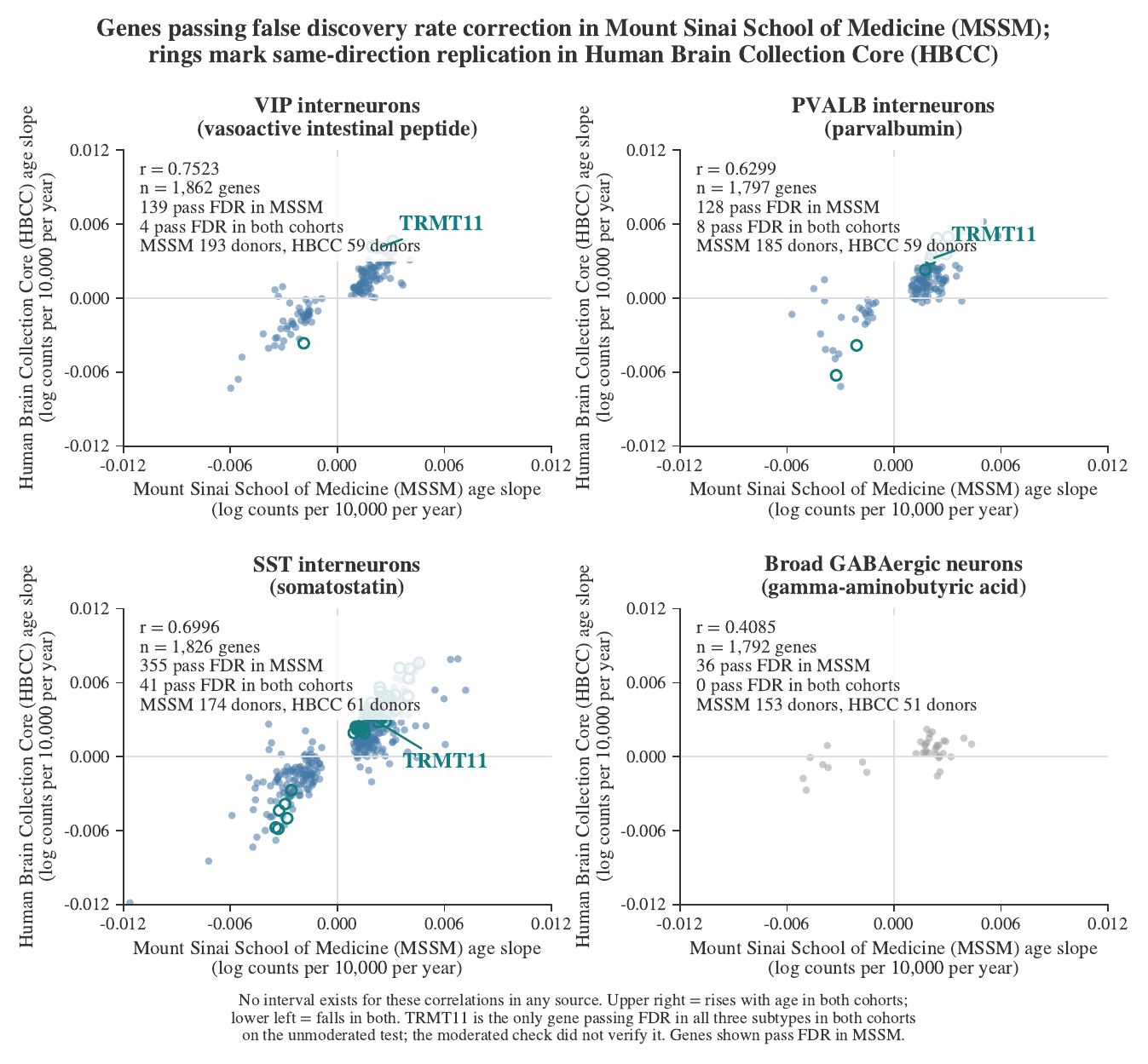}\caption{Age slopes replicate across two brain cohorts: Mount Sinai School of Medicine (MSSM) brain samples and the Human Brain Collection Core (HBCC). Method: each point is one gene, plotted by its age slope in MSSM against its age slope in HBCC, where an age slope is the continuous-age slope from donor pseudobulk log counts per 10,000 for donors aged 30 years and older. Genes shown pass false discovery rate (FDR) correction in MSSM on the unmoderated test, a precision-weighted least squares fit. Rings mark same-direction genes also passing FDR correction in HBCC. Four interneuron subtypes are shown: vasoactive intestinal peptide interneurons (VIP), parvalbumin interneurons (PVALB), somatostatin interneurons (SST), and the broad gamma-aminobutyric acid (GABA) comparator, shown in grey. Genome-wide Pearson correlations of age slopes are VIP r 0.7523 across 1,862 genes tested in both cohorts, parvalbumin r 0.6299 across 1,797, somatostatin r 0.6996 across 1,826, and GABA r 0.4085 across 1,792. MSSM FDR gene counts are VIP 139, parvalbumin 128, somatostatin 355, and GABA 36. Same-direction genes passing FDR correction in both cohorts are VIP 4, parvalbumin 8, somatostatin 41, and GABA 0, against hypergeometric expectations of 0.60, 1.00, and 11.66 for the three subtypes, with block-permutation p 0.001 for each subtype and p 1.0 for GABA. Donors per subtype are MSSM 193 VIP, 185 parvalbumin, and 174 somatostatin, and HBCC 59 VIP, 59 parvalbumin, and 61 somatostatin. TRMT11 is the only gene passing FDR correction in all three subtypes in both cohorts at age 30 and older on the unmoderated test. Its age slopes, in log counts per 10,000 per year, are MSSM VIP 0.00227, parvalbumin 0.00205, somatostatin 0.00229, and HBCC VIP 0.00407, parvalbumin 0.00316, somatostatin 0.00280. The moderated mature check, depth-adjusted ordinary least squares (OLS), did not verify the TRMT11 intersection: under that fit no gene passes FDR correction in all three subtypes in both cohorts, so TRMT11 rests on the precision-weighted least squares fit alone. TRMT11 is labeled in each subtype panel. Conclusion: the finding is a replication of correlation between the two cohorts, strongest in the three interneuron subtypes and absent in the broad GABA comparator. No interval is reported for the genome-wide correlations.}\end{figure}

\subsection*{Published signatures split under batch adjustment}

New per-gene age hits collapse under batch adjustment. Discovery hits are age signals found by scanning genes without a preset list. The open question is whether that collapse is specific to discovery hits or reaches curated published programs too. Four published signatures are the test for that question, because each one is a fixed gene list from an earlier paper. Two of four published human aging signatures survive batch adjustment in blood only. One is lost with batch adjustment, and one has no majority result, so the split is inconclusive.

The question is whether the collapse seen in new per-gene hits reaches these fixed lists. Passing both tests means passing the composite test and the empirical test. The composite test passes when the age slope of the signature score passes correction. The empirical test, also called the matched-random test, passes when the score beats 2,000 expression-matched random gene sets after correction. A q value is a p value corrected for multiple testing, and values below 0.05 pass. N is the number of donors. Harries et al. 6-gene \cite{ref35} survives. After batch adjustment in the Yazar et al. blood cohort \cite{ref26}, 5 of 17 units pass both tests. The pooled all-cells slope is plus 0.1985 per decade. Its composite q is 7.511e-47, its empirical q is 0.004248, and N is 932. Peters et al. 1,497-gene \cite{ref11} survives. In the Yazar et al. blood cohort after adjustment, 16 of 17 units pass both tests. The pooled all-cells slope is plus 0.09675 per decade. Its composite q is 2.599e-33, its empirical q is 0.0006535, and N is 932. Each total of 17 counts 16 cell types plus the pooled all-cells row. Harries et al. pass in the pooled row plus 4 cell types. Peters et al. pass in the pooled row plus 15 cell types; naive B cell is the one failure. Only 16 Yazar et al. blood cell types meet the eligibility floors for this benchmark; 3 types do not. Neither survivor passes in the Gao et al. heart cohort \cite{ref25}: 0 of 13 units pass for Harries et al. and 0 of 14 pass for Peters et al., in either arm. The totals differ because the Mast cell unit is eligible for Peters et al. but not for Harries et al. under the per-unit expression filter. The expression filter requires at least one detected age-up gene and one detected age-down gene in a unit. Sood et al. 150-probe \cite{ref37} is lost with batch adjustment at 30-plus. After adjustment, 0 of 14 units pass both tests in the Gao et al. heart cohort, and 0 of 17 pass in the Yazar et al. blood cohort. Before adjustment, 4 units passed both tests: 3 in the Gao et al. heart cohort and 1 in the Yazar et al. blood cohort. de Magalhaes et al. 73-gene \cite{ref36} is inconclusive: zero units pass both tests in every arm. The split is inconclusive: no side holds a majority. These counts cover donors aged 30-plus only. The four signatures were not rederived from mature donors; this is a sensitivity test at mature ages only. The broad statement that most aging signatures are batch or pooling artifacts is not supported by this benchmark. The narrower statement is supported: some published signatures are batch-sensitive. Four signatures cannot represent all publications. This verdict covers only these four signatures and their tested units.

The question is how much per-gene age signal survives when the technical batch is adjusted for. The per-gene loss is larger in percentage terms than the signature loss. Pool adjustment removes 82.8 percent of Yazar et al. hits, while 2 of 4 signatures survive. A per-gene hit is one gene in one cell type whose level changes with age and passes correction. In the Yazar et al. OneK1K blood cohort \cite{ref26}, 981 donors span the full age range, ages 19 to 97, across 19 cell types. The mature subset holds 932 donors, but the counts below use all 981 donors across the full age range. Benjamini-Hochberg correction limits false positives across many tests at once. Per-gene age models give 10,123 of 160,239 cell-type gene tests passing one joint Benjamini-Hochberg correction across all cell-type gene tests (q below 0.05) before adjustment. Adding one baseline for each of the 75 multiplexing pools leaves 1,741 of 134,036 tests passing, a drop of 82.8 percent. The adjusted run covers 16 cell types with enough within-pool information to estimate an age slope. Three rare cell types were not evaluable after adjustment. The smaller denominator reflects lost evaluable units, not lost hits. Concordance is the mean correlation of age effects between cell types. r is a correlation, from minus 1 to plus 1. Concordance falls by more than half, from mean r plus 0.2430 (171 pairs, 5,127 shared genes) to plus 0.1024 (120 pairs, 5,382 shared genes). In the Perez et al. blood cohort \cite{ref27}, 99 healthy control donors span ages 21 to 75 across 9 cell types. Cohort-multihot gives each processing cohort its own baseline and lets one donor belong to more than one cohort. Cohort-level gives each exact processing-cohort stratum its own baseline. A stratum is one exact cohort label. Adjusting for processing cohort cuts hits from 10,021 of 94,539 to 391 of 94,539 under the cohort-multihot model. The cohort-level model leaves 295 of 94,837 hits. Both drops exceed 96 percent. The cohort-level denominator differs because that model drops the one donor whose exact processing cohort stratum has only one donor, leaving 98. Concordance falls from plus 0.4519 (36 pairs, 7,549 shared genes) to plus 0.2011 under the cohort-multihot model and plus 0.1775 under the cohort-level model. Both use 36 pairs. The multihot value uses 7,549 shared genes, and the cohort-level value uses 7,607. Counts sum per-cell-type rows only; the pooled all-cells row is excluded from each total. These gene-level counts cover the full age range, not the mature window only. These drops show loss of statistical support after adjustment, not proof that each lost hit was an artifact. Per-row counts and the audit report (reports/mature-to-old-audit.md) are in the repository (Data Availability).

\subsection*{Cell-type fractions shift in specific cell types from maturity onward}

Cell-type fractions changed with age in few cell types. In the pooled family of 577 tests, 39 passed Benjamini-Hochberg correction (q $<$ 0.05), including 13 in mammals. Three of these, all in MSSM brain, passed every sensitivity analysis. Table 4 gives the status of the other ten, including the macrophage batch artifact.

It covers mice aged 18 months and older (114 tests, 2 passes), human donors aged 30 years and older (285 tests, 11 passes), fruit flies aged 30 days and older (162 tests across 90 head and 72 body cell types, 25 passes: 11 head and 14 body), and C. elegans worms aged 6 days and older (16 tests, 1 pass: the cell type labeled age-related stressed cells (ARSC), centered log ratio slope plus 0.227 per day, p = 0.00267, pooled q = 0.04168). Eligibility required a count above 0 in at least 6 mature inferential units and a full-rank age design. All three mammalian primary rows survive the pooled mature bar and pass every prespecified internal sensitivity check, all in MSSM brain: L6b glutamatergic neurons rise (plus 0.020 per year, p = 7.30e-05, pooled q = 0.00421), oligodendrocytes rise (plus 0.017 per year, p = 0.000109, pooled q = 0.00450), and oligodendrocyte precursor cells decline (minus 0.012 per year, p = 9.55e-05, pooled q = 0.00424). The oligodendrocyte precursor cell marker PDGFRA falls with age in MSSM (q 0.0012) and HBCC (q 0.014), so identity loss cannot be excluded as an explanation for the precursor fraction fall. Two previously reported integrated human lung rows also pass the pooled bar: lung club cells decline (centered log ratio slope minus 0.080 per year, p = 8.48e-05, pooled q = 0.00424) and multiciliated epithelial cells decline (minus 0.047 per year, p = 0.000452, pooled q = 0.01243) in integrated lung \cite{ref47}, but they fail the study-aware check and are not primary claims.

Across the 13 mammalian passes in the primary pooled mature family (2 mouse and 11 human), three pass every prespecified internal sensitivity check and stand as the three mammalian primary rows, all in MSSM brain; four stand with one disclosed check failure each (mouse limb muscle mesenchymal stem cells fail propeller; SEA-AD L5 neurons, GABAergic neurons, and sst GABAergic cortical interneurons fail the total-cell refit); one, mouse limb muscle macrophages, is set aside as a processing-batch artifact; four integrated lung rows and one kidney living-donor row fail sensitivity checks and are not primary claims. Of the four standing rows, the two MSSM brain rows (GABAergic neurons and sst GABAergic cortical interneurons) pass mature propeller and leave-one-donor-out but fail the total-cell refit (q 0.052 and 0.051) and are not retained as primary. Propeller, a second method for compositional data, was run on all 577 rows: it passes 68 rows (5 mouse, 14 human, 44 fly, and 5 worm), with sign agreement against the scan in 478 of 577. Of the 39 scan passes, 32 also pass propeller, and 7 drop: mouse limb muscle mesenchymal stem cells, human kidney cortex collecting duct epithelial cells, human lung multiciliated columnar cells, fly hemocyte cells, fly ejaculatory bulb cells, fly adult ventral nervous system cells, and fly male accessory gland main cells. Propeller also passes 36 rows the scan does not pass (4 mouse, 5 human, 23 fly, and 4 worm), because it tests the own-share logit slope while the scan tests the slope relative to the cross-type mean and because it adjusts for total cells, so it is a different test of the same question rather than a strict confirmation of the scan. All three mammalian primary rows pass the pooled propeller correction: MSSM L6b neurons (q = 0.0144), oligodendrocytes (q = 0.000282), and oligodendrocyte precursor cells (q = 4.17e-06). Leave-one-pool-out refits hold the sign for all 26 fly and worm scan passes, and every refit stays significant. Five fly rows are exceptions: Hemocyte cells show nothing under the independent method (p = 0.960). Ejaculatory bulb cells are null (p = 0.301). Adult ventral nervous system cells point the other way under the independent method and hold only in male pools. Posterior midgut cells pass the independent method but hold only in female pools. Male accessory gland main cells show an effect in the same direction under the independent method (p = 0.0093), but it does not survive the 577-wide correction (q = 0.0709). The worm row, ARSC, passes every check, including a refit adjusted for sequencing platform that leaves its slope unchanged at plus 0.2275 per day. ARSC is a cluster of cells marked by stress-response genes, and the authors of the Gao et al. worm atlas (Nature Aging 2024) flag that it may reflect sample-preparation damage rather than aging biology. No study-aware check is possible for fly or worm because each comes from a single study.

\begin{figure}[htbp]\centering\includegraphics[width=0.92\textwidth,height=0.75\textheight,keepaspectratio]{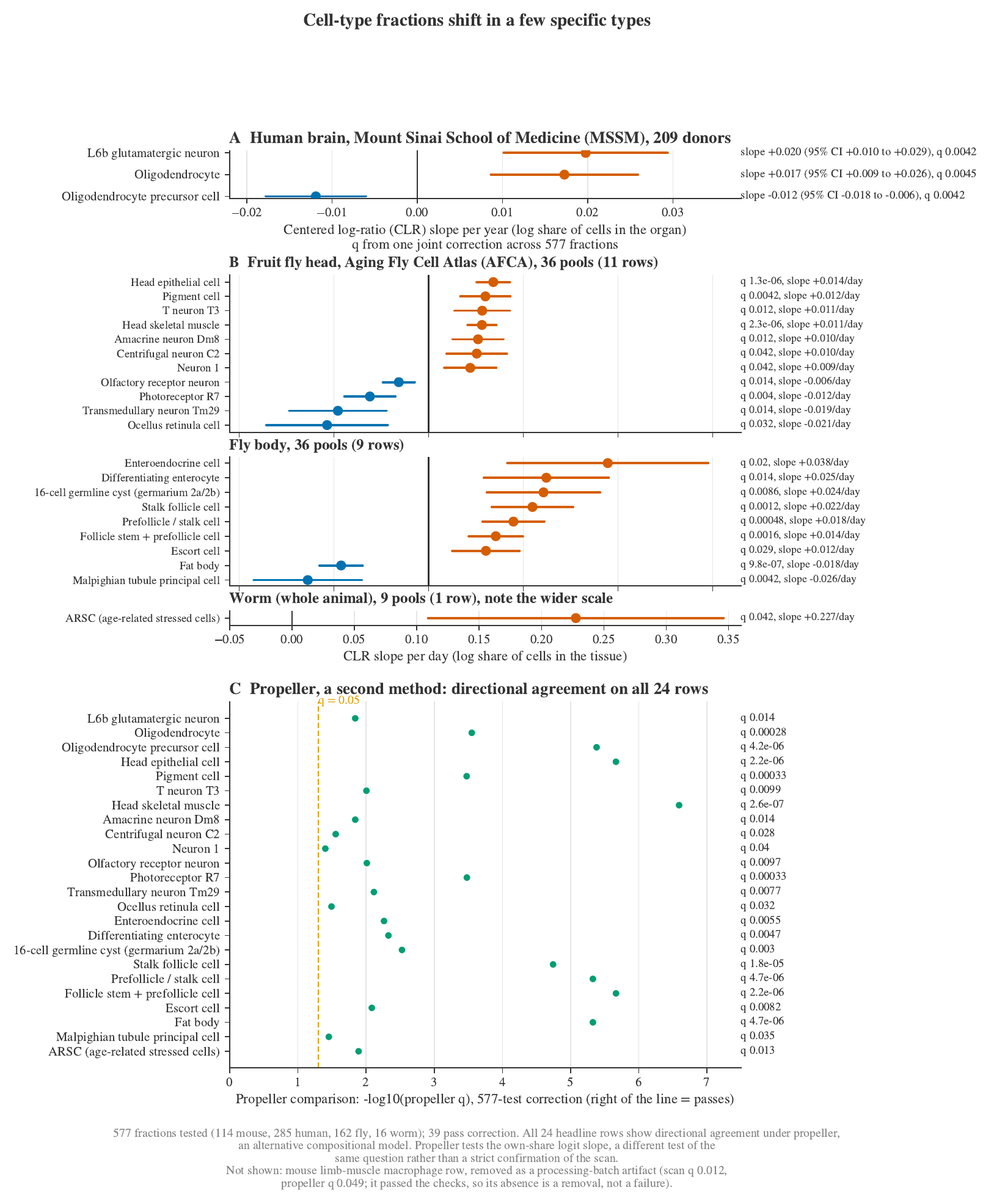}\caption{Cell-type fractions shift in a few specific types from maturity to old age. Method: each fraction is one cell type's share of all cells in the organ, tested as a centered log-ratio (CLR) slope per year (human and mouse) or per day (fly and worm), where the centered log-ratio is a log scale for a cell type's share. The scan tests the slope relative to the cross-type mean. The pass bar is a false-discovery-rate-adjusted p value (q) below 0.05 from the Benjamini-Hochberg (BH) correction across one joint family of 577 fractions. (A) Human brain, Mount Sinai School of Medicine (MSSM) brain samples, 209 mature donors aged 30 years and older, dorsolateral prefrontal cortex. Centered log-ratio (CLR) slope per year, with 95 percent intervals. L6b (layer 6b) glutamatergic neurons rise (plus 0.020 per year, interval 0.010 to 0.029, p 7.3e-05, q 0.0042); oligodendrocytes rise (plus 0.017, interval 0.0086 to 0.0259, p 0.00011, q 0.0045); oligodendrocyte precursor cells fall (minus 0.012, interval minus 0.0178 to minus 0.0060, p 9.6e-05, q 0.0042). These three pass every prespecified internal sensitivity check and stand as the mammalian primary rows. (B) Fruit fly, Aging Fly Cell Atlas (AFCA), 36 pools, and worm (Caenorhabditis elegans, C. elegans), Gao et al. worm atlas (Nature Aging 2024), 9 pools. Centered log-ratio slope per day. Twenty fly cell types and one worm cluster, age-related stressed cells (ARSC), pass every check that could be run. The worm cluster rises steeply (ARSC slope plus 0.227 per day, p 0.00267, q 0.0417), far larger than the largest fly slope (0.0378 per day, enteroendocrine cells), so the worm panel uses a wider scale. The 20 clean fly rows come from 25 scan passes minus 4 propeller failures (adult ventral nervous system cells, ejaculatory bulb cells, hemocyte cells, and male accessory gland main cells) minus posterior midgut cells, which hold only in female pools. (C) Propeller, a second statistical method for compositional data, shows directional agreement under an alternative compositional model for all 24 headline rows: each point is minus log10 of the propeller q value under the same 577-test correction, and the dashed line marks q = 0.05. Propeller tests the own-share logit slope with total-cell adjustment, a different test of the same question rather than a strict confirmation of the scan. The 24 headline rows are the scan passes that also passed propeller and the other runnable checks, excluding the mouse limb muscle macrophage row, which passed propeller (q 0.049), the total-cell refit (q 0.019), and leave-one-donor-out yet was set aside as a processing-batch artifact and is not shown (slope minus 0.143 per month, pooled q 0.012). The three brain rows pass propeller too (L6b q 0.014, oligodendrocytes q 0.00028, precursor cells q 4.2e-06). Across 577 fractions (114 mouse, 285 human, 162 fly, 16 worm), 39 pass correction (2 mouse, 11 human, 25 fly, 1 worm). A cross-study check was impossible, since each species comes from one study, and the three brain rows come from one cohort. Conclusion: only a few specific types shift in share, and the three brain rows did not replicate with corrected significance in three smaller independent cohorts: the Human Brain Collection Core (HBCC, 64 mature donors), the Religious Orders Study and Rush Memory and Aging Project (RADC, 18 donors), and the Seattle Alzheimer's Disease Brain Cell Atlas (SEA-AD, 20 donors), all dorsolateral prefrontal cortex.}\end{figure}

{\scriptsize\setlength{\tabcolsep}{3pt}\begin{longtable}{p{0.16\textwidth}p{0.11\textwidth}p{0.18\textwidth}p{0.07\textwidth}p{0.10\textwidth}p{0.19\textwidth}p{0.09\textwidth}}
\caption{The 13 mammalian passes in the pooled mature 577-test family.}\label{tab:mammalian-passes}\\
\toprule
Cell type & Cohort & Direction and effect (centered log ratio slope; mouse per month, human per year) & Pooled 577 q & Propeller status (577-wide q) & Total-cell and leave-one-donor-out status & Primary status \\
\midrule
\endfirsthead
\toprule
Cell type & Cohort & Direction and effect (centered log ratio slope; mouse per month, human per year) & Pooled 577 q & Propeller status (577-wide q) & Total-cell and leave-one-donor-out status & Primary status \\
\midrule
\endhead
\bottomrule
\endfoot
Macrophage & TMS limb muscle, mouse & decline, minus 0.143 per month & 0.0124 & pass (q 0.0486) & total-cell pass (q 0.019); leave-one-donor-out pass (12 fits, same sign) & removed as artifact \\
Mesenchymal stem cell & TMS limb muscle, mouse & decline, minus 0.100 per month & 0.00812 & fail (q 0.155) & total-cell pass (q 0.019); leave-one-donor-out pass (12 fits, range minus 0.112 to minus 0.084 per month) & standing, not primary \\
GABAergic neuron & MSSM brain, human & decline, minus 0.012 per year & 0.0294 & pass (q 0.0144) & total-cell fail (q 0.052); leave-one-donor-out pass (209 fits, same sign) & standing, not primary \\
L6b glutamatergic neuron & MSSM brain, human & rise, plus 0.020 per year & 0.00421 & pass (q 0.0144) & total-cell pass (q 0.0108); leave-one-donor-out pass (209 fits, same sign) & primary \\
Oligodendrocyte & MSSM brain, human & rise, plus 0.017 per year & 0.00450 & pass (q 0.000282) & total-cell pass (q 0.00990); leave-one-donor-out pass (209 fits, same sign) & primary \\
Oligodendrocyte precursor cell & MSSM brain, human & decline, minus 0.012 per year & 0.00424 & pass (q 4.17e-06) & total-cell pass (q 0.0108); leave-one-donor-out pass (209 fits, same sign) & primary \\
sst GABAergic cortical interneuron & MSSM brain, human & decline, minus 0.013 per year & 0.0468 & pass (q 0.0144) & total-cell fail (q 0.051); leave-one-donor-out pass (209 fits, same sign) & standing, not primary \\
L5 extratelencephalic projecting glutamatergic cortical neuron & SEA-AD brain, human & decline, minus 0.021 per year & 0.0249 & pass (q 0.0163) & total-cell fail (q 0.065); leave-one-donor-out pass (20 fits, same sign) & standing, not primary \\
Kidney cortex collecting duct epithelial cell & Kidney living donor, human & rise, plus 0.080 per year & 0.0408 & fail (q 0.254) & total-cell fail (q 0.423); leave-one-donor-out not reported & standing, not primary \\
Club cell & Lung integrated, human & decline, minus 0.080 per year & 0.00424 & pass (q 0.0029) & total-cell and leave-one-donor-out not reported; fails the study-aware check & standing, not primary \\
Conventional dendritic cell & Lung integrated, human & rise, plus 0.023 per year & 0.0145 & pass (q 0.0359) & total-cell fail (q 0.142); leave-one-donor-out pass (91 fits, same sign); fails the study-aware check & standing, not primary \\
Multiciliated columnar cell of tracheobronchial tree & Lung integrated, human & decline, minus 0.038 per year & 0.0249 & fail (q 0.179) & total-cell fail (q 0.205); leave-one-donor-out pass (91 fits, same sign); fails the study-aware check & standing, not primary \\
Multiciliated epithelial cell & Lung integrated, human & decline, minus 0.047 per year & 0.0124 & pass (q 0.0035) & total-cell and leave-one-donor-out not reported; fails the study-aware check & standing, not primary \\
\bottomrule
\end{longtable}}

The three MSSM rows were tested in three further dorsolateral prefrontal cortex cohorts (Table 5). Seven of the nine replication rows point the same way as MSSM, and none of the nine passes the pooled correction (q below 0.05). In HBCC (64 donors), all three rows point the same way as MSSM: L6b neurons rise, oligodendrocytes rise, and precursor cells fall, all non-significant. In RADC (18 donors), oligodendrocytes rise and precursor cells fall as in MSSM, but L6b neurons point the opposite way, all non-significant. In SEA-AD (20 donors), oligodendrocytes rise and precursor cells fall as in MSSM, both non-significant; the exact MSSM L6b label is absent in SEA-AD, and the closest label, L6b glutamatergic cortical neuron, falls with an uncorrected p of 0.023 but a pooled q of 0.177, so it does not pass correction. The replication rows therefore show the same directions as MSSM in most cases but no significant replication in any of the three cohorts.

{\scriptsize\setlength{\tabcolsep}{3pt}\begin{longtable}{p{0.22\textwidth}p{0.16\textwidth}p{0.20\textwidth}p{0.07\textwidth}p{0.08\textwidth}p{0.17\textwidth}}
\caption{Replication of the three MSSM primary fraction rows in three further dorsolateral prefrontal cortex cohorts. Slopes are centered log-ratio slopes per year with 95 percent intervals. q comes from one joint correction across 577 fractions. The SEA-AD L6b row uses the closest available label, L6b glutamatergic cortical neuron, which is not the MSSM label. The HBCC donor count of 64 is the mature 30-plus subset from the source data file; the paper text gives 134 total HBCC donors.}\label{tab:mssm-replication}\\
\toprule
Cell type & Cohort & CLR slope per year (95 percent interval) & p & Pooled 577 q & Same direction as MSSM \\
\midrule
\endfirsthead
\toprule
Cell type & Cohort & CLR slope per year (95 percent interval) & p & Pooled 577 q & Same direction as MSSM \\
\midrule
\endhead
\bottomrule
\endfoot
L6b glutamatergic neuron of the primary motor cortex & MSSM DLPFC, human (209 donors) & plus 0.01977 (0.01014 to 0.02939) & 7.30e-05 & 0.00421 & reference \\
Oligodendrocyte & MSSM DLPFC, human (209 donors) & plus 0.01727 (0.00864 to 0.02590) & 1.09e-04 & 0.00450 & reference \\
Oligodendrocyte precursor cell & MSSM DLPFC, human (209 donors) & minus 0.01190 (minus 0.01779 to minus 0.00600) & 9.55e-05 & 0.00424 & reference \\
L6b glutamatergic neuron of the primary motor cortex & HBCC DLPFC, human (64 donors) & plus 0.00811 (minus 0.02115 to plus 0.03738) & 0.581 & 0.843 & yes \\
Oligodendrocyte & HBCC DLPFC, human (64 donors) & plus 0.00952 (minus 0.01027 to plus 0.02931) & 0.340 & 0.679 & yes \\
Oligodendrocyte precursor cell & HBCC DLPFC, human (64 donors) & minus 0.00380 (minus 0.01864 to plus 0.01105) & 0.611 & 0.869 & yes \\
L6b glutamatergic neuron of the primary motor cortex & RADC DLPFC, human (18 donors) & minus 0.00467 (minus 0.14072 to plus 0.13139) & 0.943 & 0.985 & no, opposite \\
Oligodendrocyte & RADC DLPFC, human (18 donors) & plus 0.00694 (minus 0.07331 to plus 0.08720) & 0.856 & 0.948 & yes \\
Oligodendrocyte precursor cell & RADC DLPFC, human (18 donors) & minus 0.02318 (minus 0.07564 to plus 0.02927) & 0.361 & 0.708 & yes \\
L6b glutamatergic cortical neuron (closest label; not the MSSM label) & SEA-AD DLPFC, human (20 donors) & minus 0.02926 (minus 0.05399 to minus 0.00454) & 0.0231 & 0.177 & no, opposite \\
Oligodendrocyte & SEA-AD DLPFC, human (20 donors) & plus 0.02369 (minus 0.00644 to plus 0.05381) & 0.115 & 0.406 & yes \\
Oligodendrocyte precursor cell & SEA-AD DLPFC, human (20 donors) & minus 0.00152 (minus 0.01866 to plus 0.01562) & 0.854 & 0.948 & yes \\
\bottomrule
\end{longtable}}

The two previously identified integrated lung shifts do not survive study-aware combination. Study-aware models estimate the slope inside each study separately and then combine them, so a shift driven by one study's sampling does not pass. Those two lung rows do not hold within individual studies: study-aware fixed-effects models give a club-cell slope of minus 0.0426 (p = 0.0155) and a multiciliated epithelial slope of minus 0.0261 (p = 0.0518), while meta-combination gives a club-cell fixed effect of minus 0.0061 (p = 0.58) and a multiciliated epithelial fixed effect of plus 0.0098 (p = 0.39), with per-study club slopes all non-significant and of mixed sign. The two further lung rows are not primary claims because of their own check failures: conventional dendritic cells fail the mature total-cell refit and study fixed effects, and multiciliated columnar cells fail mature propeller, the total-cell refit, and study-aware combination. All four lung rows pass the pooled mature bar, but none is a primary claim.

Human kidney cortex collecting duct epithelial cells are in the pooled mature family (slope plus 0.080 per year, p = 0.00248, pooled mature q = 0.04085, from 45 cells with 11 present donors among 19 living donors aged 33 to 65), but their total-cell-adjusted q was 0.4231 and their mature propeller p was 0.0588 (q = 0.2544), so the row is not established, has no independent replication, and is not a primary claim.

In the Thomson et al. peripheral blood mononuclear cell (PBMC) cohort \cite{ref48}, a further fraction shift appears outside the primary rows: naive CD8 T cells show a fraction decline (centered log ratio minus 1.319, p = 0.000444, q = 0.00578; it survives every sensitivity except the batch model, q = 0.283).

\subsection*{No robust survivor-bias association detected}

The stress and cross-type tests did not detect a robust association predicted by the tested survivor-bias model. That non-detection neither establishes survivor bias as the explanation for the concentration pattern nor excludes it: the design cannot test the mechanism (see Methods).

In the within-type removal test, the Yazar et al. blood cohort gives three corrected hits (central memory CD4 slope plus 0.006713, q = 8.269e-05, N = 909; naive CD4 plus 0.008188, q = 8.269e-05, N = 777; naive CD8 plus 0.012181, q = 2.504e-03, N = 344). A pass-to-fail gene change is a gene that passed before high-stress-cell removal and failed after it. A predicted change meets a stricter definition: it passed before removal, failed after it, and had a smaller absolute slope after removal, so attenuation is part of the definition of predicted, not an independent finding. Of the genes that passed before and failed after removal, 96 met the full predicted definition (37 in central memory CD4, 56 in naive CD4, 3 in naive CD8) and 14 further genes passed before and failed after removal without attenuating (central memory CD4 4, naive CD4 9, naive CD8 1), while the Gao et al. heart cohort gives two hits with zero predicted genes each, both negative in direction (lymphoid minus 0.0292, q = 0.0318; pericyte minus 0.0242, q = 0.0378), opposite the survivor-bias prediction. In the cross-type test, the slope association is null in both datasets (Gao et al. heart slope minus 0.00537, p = 0.9241, N = 13 types; the Yazar et al. blood cohort minus 0.01384, p = 0.1241, N = 17 types), against a frozen prediction of a positive association.

A second cross-type test finds evidence against survivor bias. Share loss is minus the fraction slope, so a positive share loss means a unit lost share. In mice, the share loss versus signed drift slope correlation in the mature window is null (Pearson r = minus 0.057, p = 0.689, N = 51). In humans, the share loss versus absolute drift slope correlation is positive: units losing share show larger absolute drift, not smaller drift, which runs opposite the survivor-bias prediction (Pearson plus 0.287, p = 0.0069, permutation p = 0.008; Spearman rho plus 0.1429, p = 0.1866, permutation p = 0.1956; N = 87). The signed human test runs in the predicted direction but is not significant (Pearson minus 0.196, p = 0.069, permutation p = 0.075; Spearman rho minus 0.1006, p = 0.3539, permutation p = 0.3539; N = 87). The human absolute-drift Pearson result does not survive removal of three lung units (club cell, respiratory basal cell, and multiciliated epithelial cell): Pearson r falls to plus 0.129 (p = 0.242, N = 84) and Spearman rho to plus 0.055 (p = 0.622). This is an ecological correlation across units sharing donors, not a within-type test of selective cell loss.

\subsection*{Exploratory arms and follow-up cohorts}

No follow-up cohort or exploratory arm produced a new primary finding in the pooled mature family, and none supports a claim of stability, protection, or species difference.

The whole-profile drift, concordance, and gene-level analyses in the exploratory arms were exploratory and not mature-restricted. In fruit fly, the 38 depth-adjusted vector-hit cell types, meaning cell types with a significant whole-vector effect, shared gene-level changes: 537 of the 703 pairs of those cell types shared at least one FDR-significant gene, with a median Jaccard index of 0.0130. Gene Ontology enrichment \cite{ref49} was concentrated in specific cell types rather than one common pathway. Fly whole-vector effects were not detected in head (minus 0.142, p = 0.60) or body (plus 0.047, p = 0.86) at full depth.

In worm, the vector result was reference-sensitive. A day-1 reference gave depth-adjusted effects of plus 1.59 to plus 1.68 standard deviations, whereas the balanced day-6 reference gave plus 0.5319 (parametric p = 0.0189; permutation p = 0.0535). Day 6 included both sequencing platforms, so platform is not confounded with age in that reference.

Follow-up cohorts in skin, pancreas, bone marrow, retina, and Tabula Sapiens 2.0 remainder tissues were tested under the same donor-level rules at 30-plus: skin \cite{ref29} (five male donors) passed one fraction test, in pericytes, and no gene hits; pancreas (eight donors, ages 1 to 54, no donors over 60) showed no gene hits, and an adult-only sensitivity found an alpha-cell fraction rise on five donors, which is not claimed as a finding; bone marrow showed 72 gene hits in a 19-donor sorted-cell cohort, but sex was strongly confounded with age, and a pooled multi-study signature signal was driven by composition rather than within-cell change; retina (six donors) showed no gene hits, and its one fraction shift varied with dissection method. The cohort-by-cohort results are in Table 7 (Appendix B).

\subsection*{No uniform transcriptional drift from mature to old}

Neither species showed significant whole-profile drift (Figure 9). The concentration section found no drift in heart or blood. This section tests the same distance as the headline endpoint, across 6 cohorts and 407 human donors and 14 mice, with depth models and a Bayesian analysis. In mice, the interval was wide and the Bayesian analysis did not meet the equivalence criterion, so drift cannot be ruled out. In humans, the interval was narrower but still included the mouse frequentist estimate of minus 0.0137 standard deviations per tenth of lifespan, so it excludes large drift without establishing absence.

In mice, the depth-adjusted slope is minus 0.0137 standard deviations per 0.4 years, where 0.4 years is one tenth of the mouse lifespan (95 percent interval minus 0.139 to plus 0.111, p = 0.816) across 14 mice aged 18 to 30 months, 7 tissues, and 51 units. The unadjusted slope is plus 0.110 (p = 0.319). A Bayesian hierarchical refit gives a depth-adjusted posterior mean of plus 0.0389 per 0.4 years (94 percent interval minus 0.0998 to plus 0.1773, probability of a positive effect 0.71), with a probability of 0.449 of falling inside the region of practical equivalence. The interval includes a meaningful drift in either direction and does not establish absence, so the mouse result is undecided. Fixed-depth arms at 500, 1,500, and 3,000 molecules per cell are all null, and per-organ decompositions disagree in sign: lung minus 0.194 (p = 0.021), limb muscle plus 0.286 (p = 0.043), kidney minus 0.231 (p = 0.057), spleen plus 0.453 (p = 0.057; p = 0.0076 at 1,500 molecules and p = 0.0054 at 3,000 molecules). The drift family is the 28 tissue-by-depth tests; none survives that pooled family. Per-depth 7-tissue families give spleen q 0.0532 at 1,500 molecules and q 0.0375 at 3,000 molecules, so spleen survives the per-depth family at 3,000 molecules only. The spleen result at 3,000 molecules is reported here and not interpreted further, because it survives only the per-depth family.

In humans, the depth-adjusted slope is minus 0.0071 standard deviations per 12.25 years (95 percent interval minus 0.034 to plus 0.020, p = 0.611) across 407 donors, 6 cohorts, and 87 units. The unadjusted slope is plus 0.0626 (p = 0.082). The interval is narrower than the mouse interval, but it still includes the mouse frequentist estimate of minus 0.0137 standard deviations per tenth of lifespan (the Bayesian mouse mean of plus 0.0389 and the young-reference mouse estimate of plus 0.1028 fall outside it), so it excludes large drift without establishing absence; see Limitations. Depth-model disagreement is explicit: the inverse-square-root depth model is nominally positive (plus 0.030, p = 0.049), while linear, quadratic, and spline models are slightly negative and imprecise, and the combined linear plus inverse-square-root model is plus 0.010 (p = 0.565). No depth-adjusted positive drift is claimed. The human-minus-mouse interaction is null under linear depth adjustment (plus 0.0066, p = 0.905) and unadjusted (minus 0.047, p = 0.650). No cross-species equivalence or difference is claimed.

Per-tissue human drift is null in each organ separately. Under linear depth adjustment, the slopes are brain minus 0.00265 standard deviations per 12.25 years (p = 0.799, 272 donors, 38 units), lung minus 0.01367 (p = 0.893, 98 donors, 34 units), and kidney plus 0.11393 (p = 0.312, 37 donors, 15 units), where 12.25 years is 10 percent of the human lifespan. Brain and lung slopes are near zero. The kidney slope is positive but not significant, on 37 donors only, with a wide interval (95 percent interval minus 0.111 to plus 0.339), so it does not establish faster drift in kidney. No organ shows significant drift, so no organ is established to drift faster than the others. Per-tissue counts are in the repository (Data Availability).

Across species, drift shows no significant effect in either mouse or human. The mouse result is undecided under the region rule rather than established as absent, and the human result is a non-significant slope whose interval excludes large drift but not a small effect. No cross-species difference is claimed.

\begin{figure}[htbp]\centering\includegraphics[width=0.92\textwidth]{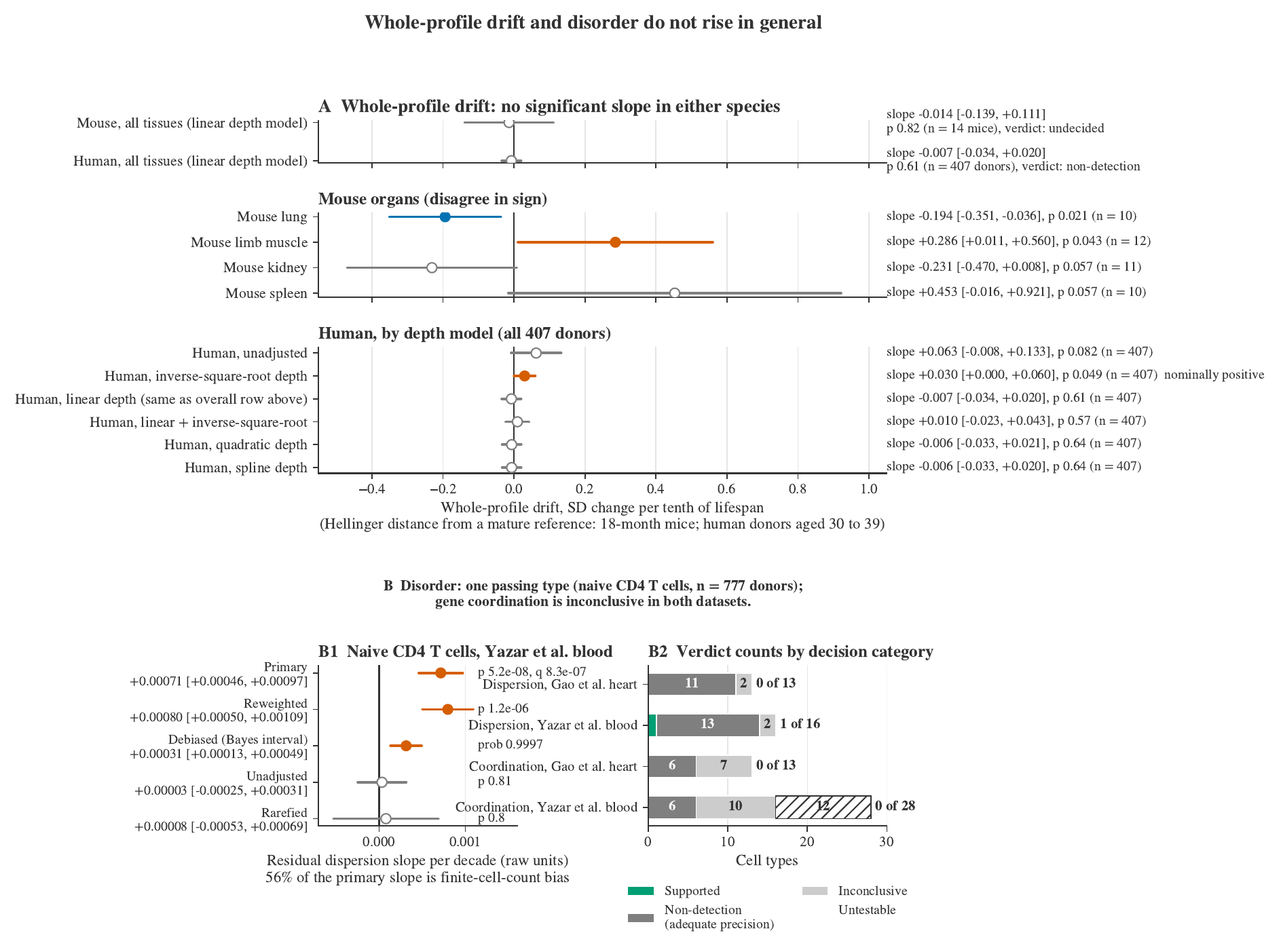}\caption{Whole-profile drift and disorder do not rise in general. (A) Whole-profile drift, measured as Hellinger distance from a mature reference (18-month mice; human donors aged 30 to 39), where Hellinger distance is a distance between two expression profiles. Slopes are standard deviations (SD) per tenth of lifespan, with 95 percent intervals. Mouse (14 mice aged 18 to 30 months) shows no significant slope (minus 0.014 SD per tenth of lifespan, interval minus 0.139 to plus 0.111, p 0.82) and a wide interval, so absence is undecided; human (407 donors) shows no significant slope (minus 0.007, interval minus 0.034 to plus 0.020, p 0.61), and the interval excludes large drift but not a small effect. A Bayesian refit of mouse drift agrees: posterior mean plus 0.039 per 0.4 years, 94 percent interval minus 0.100 to plus 0.177, probability of a positive effect 0.71, and probability 0.449 inside the region of practical equivalence. Mouse organs disagree in sign: lung falls (minus 0.194, p 0.021, 10 mice) and kidney falls (minus 0.231, p 0.057, 11 mice), while limb muscle rises (plus 0.286, p 0.043, 12 mice) and spleen rises (plus 0.453, p 0.057, 10 mice). Human drift also depends on the depth model: the inverse-square-root model is nominally positive (plus 0.030, interval 0.0002 to 0.060, p 0.049) while the linear (minus 0.0071, p 0.61), quadratic (minus 0.0064, p 0.64), and spline (minus 0.0065, p 0.64) models are slightly negative; the unadjusted model is plus 0.063 (p 0.082) and the combined linear plus inverse-square-root model is plus 0.010 (p 0.57). (B) Disorder. Left: residual dispersion, how much single genes vary between cells after removing the average trend, in the Yazar et al. blood cohort, naive thymus-derived CD4-positive alpha-beta T cells (naive CD4 T cells), the one passing type. The primary slope is plus 0.00071 per decade (interval 0.00046 to 0.00097, p 5.2e-08, false-discovery-rate-adjusted p value (q) 8.3e-07, 777 donors); the reweighted slope is plus 0.00080 (p 1.2e-06); after removing finite-cell-count bias it is plus 0.00031 per decade (Bayesian 95 percent equal-tailed interval 0.00013 to 0.00049, direction probability 0.9997); the unadjusted slope is plus 0.000034 (p 0.81) and the rarefied slope is plus 0.000080 (p 0.80). About 56 percent of the raw signal is bias in the mature window. Right: result counts. Residual dispersion passes in 0 of 13 heart types (11 do-not-prove, 2 inconclusive) and 1 of 16 blood cell types (13 do-not-prove, 2 inconclusive, 1 proves); the 16 blood types are evaluable types only, and 12 further Yazar et al. blood types are untestable for dispersion. Gene coordination passes in 0 of 13 heart types (6 do-not-prove, 7 inconclusive) and 0 of 28 blood cell types (6 do-not-prove, 10 inconclusive, 12 untestable). Conclusion: whole-profile drift shows no general rise, and disorder rises in only one blood cell type, with gene coordination inconclusive in both datasets.}\end{figure}
\subsection*{No general rise in disorder; gene coordination is inconclusive}

Gene-by-gene noise does not rise in general, and gene coordination is inconclusive in both datasets. The stress and cross-type tests did not detect a robust association predicted by the tested survivor-bias model, so they neither establish survivor bias as the explanation for the concentration pattern nor exclude it. Three explanations were tested: cells growing noisier gene by gene, genes losing coordination, and old samples looking narrower because fragile cells died. None of the three is supported in general, and the one surviving candidate is naive CD4 dispersion, reported above.

Residual dispersion gives no dataset-level positive: Gao et al. heart shows a powered non-detection and the Yazar et al. blood cohort is inconclusive, with the one passing type, naive CD4 T cells, reported with the limited signals above. Two gene-share signals pass correction and are reported here: in the Gao et al. heart cohort, myeloid cells show 0.6658 of genes higher in old donors (q = 0.0270), plausibly ambient-RNA artifact; in the Yazar et al. blood cohort, the pooled all-cells row shows 0.5487 (p = 0.0030, uncorrected: the row is a family of one, so q equals p). Neither changes the dispersion result.

Long and colleagues \cite{ref50} pooled OneK1K blood into seven coarse immune lineages and reported transcriptional noise rising with age. A per-donor re-analysis of the same OneK1K resource and of the Gao et al. heart cohort, removing each donor's mean-variance trend and matching composition, does not reproduce that rise. The re-analysis covers the full adult age range (Gao et al. heart 20 to 91 years; Yazar et al. blood 19 to 97 years), not the mature window only. In the Gao et al. heart cohort, 0 of 13 cell types pass correction (minimum q = 0.8885) and 12 of 13 are powered nulls. In the Yazar et al. blood cohort, 14 of 16 testable types are powered nulls, and the one passing type, naive CD4 T cells, loses its signal after finite-N calibration and depth adjustment (p = 0.0818) or after adding log cell count (p = 0.1802).

The coarse-lineage rise is pool-sensitive. Pooling CD14 and CD16 monocytes mixes two substates with different mean dispersion (0.0298 and 0.0307; pooled 0.0346), creating an unmatched rise (0.0004 per decade, p = 0.0196) that collapses under within-lineage matching (0.0001, p = 0.4045). The coarse CD4 T rise (0.0003, p = 1.16e-04) likewise collapses under within-lineage matching with cell-count and depth adjustment (p = 0.1604) and without naive CD4 T cells (p = 0.3937); B, CD8 T, and natural killer lineages show no rise unmatched (p = 0.0527 to 0.6850). This illustration uses the full adult age range; in the mature window (30-plus) it does not reproduce: the monocyte unmatched rise is null (0.00036 per decade, p = 0.078), and the CD4 T rise no longer collapses under within-lineage matching with cell-count and depth adjustment (0.00017, p = 0.0199). Dropping naive CD4 T cells alone still collapses the within-state rise, so the composition story survives at 30-plus by a different route. The between-subject variance result is reconciled the same way: its eight significant negative shifts (log variance ratio minus 0.163 to minus 0.335) disappear once the per-donor mean-variance trend is removed, leaving high-power nulls (minimum detectable effect 0.059 to 0.146 standard deviations per decade), and its two positive shifts, in naive CD4 (plus 0.318) and naive CD8 (plus 0.622) T cells, track steep age-related cell-count decline, which inflates finite-cell sampling variance in old donors. Full-depth per-donor residual dispersion therefore gives no replicated evidence of an intrinsic age-related transcriptional noise rise in either human heart or blood once composition, ambient-RNA, and cell-count effects are accounted for. Per-lineage counts and the audit report (reports/mature-to-old-audit.md) are in the repository (Data Availability).

Gene coordination is inconclusive in both datasets. In the Gao et al. heart cohort, zero types support gene coordination, six do not support it, and seven are inconclusive; in the Yazar et al. blood cohort, zero support gene coordination, six do not support it, ten are inconclusive, and twelve are untestable. The nearest miss, Yazar et al. natural killer cells, has a primary slope of minus 0.0003086 per decade (q = 0.04182; old-minus-mature group contrast minus 0.002035, group q = 0.01199) but stays inconclusive because the slope is below the split-half noise floor of 0.004052.

Categorical signature patterns are inconclusive. The only passing type is Yazar et al. effector memory CD4 T cells with a steady trend (trend q = 0.0004, mature n = 6 donors). None of the earlier transition labels survived. The Gao et al. heart cohort is underpowered rather than null, with minimum detectable effects of 0.77 to 1.14 standard deviations.

Naive CD8 T cells show donor-cloud spreading in the Yazar et al. blood cohort (difference 0.012476, q = 0.001199). Memory B cells show a similar donor-cloud increase in the Yazar et al. blood cohort (difference 0.014282, q = 0.02499). The profile-cloud analysis also reports four donor-cloud contractions, which concern between-donor profile geometry, not within-cell scatter. The scatter and cloud results both come from Yazar et al. donors, so they are one cohort's evidence, while the Thomson et al. PBMC fraction result comes from a separate cohort.

\subsection*{Bayesian refits agree on direction and qualify the nulls}

The fraction point estimates point the same way under Bayesian refits, but their magnitudes and the nulls need qualification.

Bayesian refits matched the frequentist direction of the estimates on every fraction row refit here. That agreement is on direction, not on results. Lung club cells fell with posterior median minus 0.0770 per year, 95 percent interval minus 0.1144 to minus 0.0396, direction probability 1.0000. Multiciliated cells fell with median minus 0.0450, interval minus 0.0697 to minus 0.0203, probability 0.9998. L6b neurons rose with median plus 0.0193, interval plus 0.0099 to plus 0.0288, probability 1.0000. Oligodendrocytes rose with median plus 0.0169, interval plus 0.0084 to plus 0.0254, probability 0.9999. Oligodendrocyte precursor cells fell with median minus 0.0117, interval minus 0.0174 to minus 0.0059, probability 1.0000. Every one of the five intervals excludes zero.

The concentration finding also agreed in direction. Gao et al. heart scatter fell with median minus 0.0719 per decade, interval minus 0.1053 to minus 0.0383, probability 1.0000. Yazar et al. blood scatter fell with median minus 0.0196, interval minus 0.0268 to minus 0.0125, probability 1.0000. Gao et al. heart Shannon entropy fell with median minus 0.0988, interval minus 0.1998 to plus 0.0012, probability 0.9736. That interval crosses zero, so the Gao et al. heart Shannon entropy evidence stays weak. Yazar et al. blood Shannon entropy fell with median minus 0.0297, interval minus 0.0499 to minus 0.0097, probability 0.9982. The Gao et al. heart scatter interval is narrower than the clustered frequentist interval because the conjugate fit does not cluster by donor, so the Gao et al. heart direction probability of 1.0000 is optimistic; the clustered frequentist interval is about twice as wide.

Naive CD4 dispersion rose with median 0.000713 per decade, interval 0.000457 to 0.000967, probability 1.0000. The debiased slope was 0.000313, interval 0.000132 to 0.000492, probability 0.9997 (probability 0.377 of falling inside the region of practical equivalence: the debiased slope sits on the region edge, so the data cannot separate a real but small effect from a practically null one).

Concordance leaned positive but did not establish the difference. The observed-minus-null correlation was plus 0.0632, interval minus 0.0682 to plus 0.1804, probability 0.8319, region probability 0.374. That interval includes zero, against a frequentist q of 0.0440. The Bayesian answer is more conservative because it propagates the sampling error of the observed correlation. Yazar et al. blood scatter and Yazar et al. blood Shannon entropy sit inside the pre-stated region of practical equivalence, with region probabilities 1.000 and 0.976. Their directions are clear. The region label applies per decade, not to the cumulative move: over 50 years the cumulative moves are about 0.10 standard deviations for scatter and 0.15 for Shannon entropy, 2 times and 3 times the 0.05 half-width, so they are not negligible on the cumulative scale. The robust Bayesian statement is the direction probability, not the region-of-practical-equivalence (ROPE) label. The region half-width is 0.05 outcome standard deviations. That is about 3.6 times the smallest effect Yazar et al. blood scatter was powered to detect at 80 percent power, 0.0138 standard deviations per decade.

\section*{Discussion}

From maturity to old age, the pattern we measured is local and plural: local because only a few cell types change share within an organ, and plural because the changes differ by cell type, organ, and species. Per-cell expression concentrates on fewer genes rather than growing noisier. No shared signature was found at gene level under the four criteria set out in the Introduction. The pattern does not rule out shared upstream causes whose effects differ by cell type.

The concentration result runs against the randomness prediction: within-cell scatter, Shannon entropy in blood, and mature-silent ectopic counts all fall with age in heart and blood. Shannon entropy in heart is not used as corroboration, because the result is not stable across defensible specifications. The one biological candidate is naive CD4 T-cell dispersion, whose mechanism is unresolved. Naive CD8 T-cell scatter is inconclusive after cell-count adjustment, against a background of no change in most cell-type tests. Captured-library-depth decline in nested MSSM neuron units is an age-associated technical observation, not evidence of a biological change in transcriptional output, and we report it only as a caution about the brain data. Restricting fraction analysis to mature animals, donors, and pools trades power for a cleaner window. The three primary MSSM shifts remain in the mature window, so the mature window does not create them. Mouse limb-muscle mesenchymal stem cells pass only in the mature window, so age-window choice changes which associations appear; that alone does not establish a trajectory shape without a dedicated nonlinear analysis. Removing the most stressed cells and refitting the Yazar et al. blood gene models is a sensitivity check, not a test of mechanism; neither it nor the cross-type analysis establishes survivor bias. Whole-profile drift from mature references showed no significant slope in mouse or human, with equivalence not established and a Bayesian mouse estimate that includes a meaningful drift in either direction. Direct tests give no general rise in per-cell randomness, and between-donor distance spread did not rise. The donor-cloud findings concern between-donor profile geometry, not within-cell scatter.

Antagonistic pleiotropy and disposable soma are compatible with heterogeneous transcriptomic associations, and neither theory makes a direct transcriptomic prediction \cite{ref7,ref8}. The hallmarks framework is also compatible, because its shared upstream mechanisms need not have uniform transcriptomic readouts \cite{ref6}. Developmental continuation has empirical support: Lui and colleagues showed that some age-associated expression changes originate during juvenile growth, and de Magalhaes and Church proposed aging as a consequence of developmental programs \cite{ref51,ref52}. This study measures change from maturity onward and does not test developmental change. Concordance cannot show that fly or worm age effects continue a single developmental program into old age, and the mature mouse and human results cannot establish a regime transition. Hyperfunction is likewise not directly challenged: an unchanged function inappropriate for the post-developmental state need not produce a monotonic transcriptomic readout \cite{ref9,ref10}. Hyperfunction leans toward uniformity and increased growth-program expression, so a direct test would require a prespecified hyperfunction-associated developmental or mTOR program after maturity. The present observational data cannot discriminate these theoretical accounts or identify a controlling mechanism. Upstream causal evidence remains compatible with heterogeneous readouts: late-life rapamycin extends mouse lifespan \cite{ref53}, and clearing p16-positive senescent cells delays age-related disorders \cite{ref54}. Neither result implies a uniform transcriptome. The conclusion is therefore narrow: the data constrain transcriptomic uniformity only, and leave upstream mechanisms open.

A recent human lung atlas reports that transcriptional entropy rises with age and independently predicts age \cite{ref4}. That finding does not contradict our mature-silent ectopic fall, because the two measurements differ: entropy tests whether expression becomes noisier, and the mature-silent ectopic count tests whether cells lose identity by transcribing genes the type normally keeps silent. The entropy comparison itself is less direct. De Man and colleagues define entropy as the Kullback-Leibler divergence of a cell's raw count distribution from a uniform distribution, so rising entropy means falling divergence from uniform. Our per-cell Shannon entropy is minus the sum over genes of p log p, where p is the gene's share of the cell's counts. On a fixed gene set these are the same quantity up to a constant: Kullback-Leibler divergence from uniform equals $\log G$ minus Shannon entropy, where $G$ is the number of genes, so the choice of measure cannot explain opposite directions. The analyses differ in other ways. De Man and colleagues compare young against old donors (aged 60 or older) across ages 11 to 80, including developmental ages, in their own 60-donor lung atlas, with raw counts downsampled to equal total UMIs per cell, and their significant rise is in human lung. This paper fits covariate-adjusted per-decade slopes in donors aged 30 and older, and its significant Shannon fall is in human heart and blood, not lung. The lung comparison in this paper used control lungs from an idiopathic pulmonary fibrosis cohort with only 12 to 20 donors per cell type, and the De Man et al. cohort could not be tested here because no public barcode-level cell labels exist for it. The measure cannot explain the discrepancy in any case: this paper's own replication tested the De Man et al. exact Kullback-Leibler measure in those control lungs and found nothing, so the same measure gives different results in different cohorts. Our null in mouse lung is about Shannon entropy, with wide intervals, and it does not exclude an entropy increase in human lung. Direct tests in the accessible cohorts did not find an entropy increase: control lungs from an idiopathic pulmonary fibrosis cohort showed no significant entropy association at 30-plus, and full-depth heart and blood tests found spread decreasing with age. Our mouse lung null therefore leaves the human-lung entropy rise open.

Levy and colleagues reported age-related loss of gene-to-gene coordination across organisms and cell types \cite{ref55}. In the same 981-donor OneK1K resource, Long and colleagues reported elevated individual-level noise with age \cite{ref50}. The two measurements differ: Long et al. measure gene-level noise (coefficient of variation squared, aggregated across genes within each donor), while this paper measures cell-level scatter (Hellinger distance between cells of the same type from the same donor). The two results are compatible, because gene-level noise can rise while cells become more alike. Across seven datasets, Ibanez-Sole and colleagues found no consistent increase and emphasized method and composition dependence \cite{ref19}. Donor-cloud spreading, within-cell scatter, residual dispersion, and gene coordination are distinct estimands with different normalization and technical-floor requirements. Per-cell expression can therefore concentrate on fewer genes even if gene-level noise rises, because the two measurements describe different levels.

Long and colleagues reported elevated individual-level noise with age in pooled coarse OneK1K lineages \cite{ref50}. That pattern does not survive per-donor re-testing: the coarse-lineage rise collapses under within-lineage matching, and the one passing cell type loses its signal after finite-N calibration and depth adjustment in the full-range analysis (Appendix A). The apparent rise is therefore pool- and cell-count-sensitive, not evidence of noisier transcription with age.

The concentration finding runs against the dominant literature. Cell-to-cell variation rises with age in mouse heart (Bahar and colleagues \cite{ref56}), transcriptional noise rises with age in mouse lung (Angelidis and colleagues \cite{ref57}), and rising noise and fate drift occur in aging human pancreas (Enge and colleagues \cite{ref3}). The fall reported here has thin, tissue-specific precedent. In over 25,000 bulk RNA samples, Shannon entropy falls with age in blood, brain, and stomach, rises in skin, fat, muscle, and salivary gland, and is flat in lung and most other organs (Dos Santos and colleagues \cite{ref58}); the blood fall matches the Yazar et al. Shannon entropy fall reported here. In a C. elegans single-cell atlas, cell-to-cell variance falls with age in about 15 percent of cell types and rises in the rest (Roux and colleagues \cite{ref14}). In human blood single cells, transcriptional noise falls in 10 of 33 cell types and rises in 13 (Zakar-Polyak and colleagues \cite{ref59}). Warren and colleagues found no increase in transcriptional heterogeneity with age in mouse blood stem cells and lymphocytes \cite{ref60}. Liu and colleagues found noise falling during aging in single yeast cells for two promoters, GAL1 and HHF2, in one genetic background, though with noise rising again in the final four generations \cite{ref61}.

Sivakumar and colleagues found transcription-factor-to-target communication declining with age in mouse skeletal muscle, which they attributed to escalating biological noise \cite{ref62}. The identity-loss literature points the other way for off-program expression: old fibroblasts gain adipogenic traits foreign to fibroblasts \cite{ref63}, and human blood immune cells lose identity through rising within-type heterogeneity \cite{ref64}. We are not aware of prior work using this exact endpoint: no prior study measured the mature-silent ectopic count as defined here. The broader fall in noise and entropy with age does have precedent, cited above, so the novelty is the exact endpoint and its direction against the identity-loss literature, not a fall in noise itself. It runs in the opposite direction from that prior identity-loss work, so it is a novel, directionally unexpected result rather than a confirmation of it.

Age-effect correlations replicate in VIP, parvalbumin, and somatostatin subtypes in MSSM and HBCC at 30-plus, but the gene program does not replicate. TRMT11 is the only gene passing false discovery rate in all three subtypes in both cohorts on the unmoderated test, and it is a replicated statistical association, not a mechanistic lead. The moderated mature check did not verify, so no moderated intersection is claimed. In healthy human brain, 124 genes fall across multiple cell types, with 10 falling in all 13 types; most are housekeeping genes for translation and metabolism, while neuron-specific genes stay stable and no neuron subtype is lost \cite{ref2}. That study compared seven donors aged 70 and older against ten donors aged 15 to 49. The replicated interneuron associations therefore share a background of cross-type change without establishing onset, order, or cell loss. Disease studies motivate attention to these subtypes \cite{ref65}, but cross-sectional age slopes in two brain banks cannot establish a preclinical Alzheimer's disease sequence. A disease connection would need a longitudinal study to test. The Seattle Alzheimer's Disease Brain Cell Atlas (SEA-AD) did not replicate the program, and the mature result rests on the two cohorts named.

In the same tissue, Sloan and colleagues report somatostatin-positive neuron density falling with age and a shared decline in oxidative phosphorylation and cytoplasmic translation genes across cell types \cite{ref44}; the shared pathway decline is a pathway-level signal of the kind this paper did not test, and the somatostatin density loss offers a composition alternative for the MSSM somatostatin depth result, which was also not tested. In the same PsychAD dorsolateral prefrontal cortex atlas, Yang and colleagues report three major phases of molecular change across the lifespan \cite{ref22}; those phases include development, where age explains the most variance, so they are compatible with finding no mature-to-old change here. The mature-to-old window discards the developmental variance component where Yang finds the largest age effect. The two studies together show that the mature window covers a narrow slice of a longer trajectory.

The cleaned signature fails to transport across species (companion paper). The probe itself stays limited by its construction. It is fourteen times the size of the young-to-old signature under the same significance rules but a different contrast, for a cause that is not established. It is a marrow-dominated signature, not a whole-mouse signature. Of its 1,914 genes, 1,803 are supported only by marrow, 88 have any kidney support, and 26 have any lung support. Of the two genes the universal-hallmark work of Tyshkovskiy and colleagues \cite{ref1} names as shared features, CDKN1A is absent from the cleaned signature and LGALS3 reverses direction in it. Dobner and colleagues report a conserved pan-endothelial program with a p21-linked senescence program \cite{ref18}; the Dobner et al. gene set was not tested for transport here, and neither were the Tyshkovskiy et al. chronological or mortality clocks or the Buckley et al. per-cell-type clocks. Clock features that differ between species and divergent mouse-human muscle expression provide relevant context \cite{ref5,ref12}, and cell-type-specific clocks trained in mouse brain can generalize across species \cite{ref66}, but age prediction is a different task from transporting this fixed gene set. Held-out-mouse validation was run across organs, but the Tyshkovskiy et al. and Buckley et al. clocks were not benchmarked. Poor derivation quality cannot be ruled out; that is a separate limitation from the transport failure above.

Within-tissue concordance in mouse passes the primary two-test family (q = 0.0440) but is carried by limb muscle alone, while human concordance is null. That pattern is a within-species statistical signal. It is not evidence of evolutionary conservation, universal whole-profile deterioration, cross-tissue coordination, or shared genes across species. Shared annotation names across species do not show that the cell types are evolutionary matches. A conserved AP-1 immune aging signature has been reported previously \cite{ref67}, but concordance here does not establish a universal response. The age windows and life-history stages listed in Table 1 and the Results remain distinct after descriptive lifespan scaling.

Different organ schedules could hide a shared mechanism behind different apparent rates, but three points from this paper limit how far that explanation goes here. First, the lung-versus-brain comparison does not support different drift rates: human drift is null overall and null in each organ separately, with per-tissue slopes of brain minus 0.00265 (p = 0.799, 272 donors), lung minus 0.01367 (p = 0.893, 98 donors), and kidney plus 0.11393 (p = 0.312, 37 donors) standard deviations per 12.25 years, and the mouse per-organ drift slopes disagree in sign, so no organ shows the faster drift this explanation requires. Second, the signature was tested in human brain, the organ that should age fastest on this view, and still failed except for negative-direction microglia (companion paper). Third, concordance is measured within tissue, so different rates across organs cannot explain the human concordance null. The human drift null is still compatible with a smaller real effect under our power, and the mature-only muscle findings are consistent with aligning windows by life stage. The organ-schedule premise is supported by the cited literatures, which show weak coupling between organs, in plasma protein clocks \cite{ref68,ref69}, longitudinal ageotypes \cite{ref70}, organ-specific hallmark timing in mice \cite{ref71}, Whitehall II organ gaps \cite{ref72}, and organ-specific genetic effects \cite{ref73}.

First, cell types with replicated RNA changes should show coupled regulatory changes in same-cell multiome measurements. Interneurons are a direct human test case, with the replicated subtype-level correlations as the finding to test first; TRMT11 is a replicated association of unknown significance, not a mechanistic lead, and mouse per-organ drift results reported in Results, where organs disagree in sign, are a complementary test case. This prediction is motivated by epigenetic-information and reprogramming studies \cite{ref74,ref75}, but the present data do not measure chromatin or assess upstream causes.

Second, genuine age-associated fraction changes should replicate across studies with the same anatomical sampling and donor-level inference. Study-matched lung sampling should clarify whether the club-cell association persists independently of study composition.

Third, naive CD8 T cells in blood should be tested directly because donor-cloud distance increased in the Yazar et al. blood cohort and their share fell in the Thomson et al. PBMC cohort. The two signals do not replicate each other: one is a donor-cloud increase in the Yazar et al. blood cohort, and the other is a share fall in the Thomson et al. PBMC cohort, so they point at the same cell type through different measurements. A targeted cohort with batch adjustment and cell-state resolution prespecified can evaluate both signals without the multiple-testing burden of a full atlas, and any scatter claim must prespecify cell-count adjustment, which the present scatter signal does not survive.

Fourth, a mouse-derived signature should be validated in held-out mouse donors across derivation methods and tested in an accelerated-aging model. The held-out validation already done for the transport analysis, reported in the companion paper, re-derived signatures across organs within normal aging, so the proposed test differs in two ways: it varies the derivation method itself, and it tests an accelerated-aging model. Our paper has no progeroid or accelerated-aging positive control. Failure there could reflect an unstable probe, normal-aging scope, or species divergence; success would support transport only in the tested model. Any future mature signature must also be derived with both sexes at old age.

Fifth, the microglia transport signals (companion paper) should replicate in independent cohorts with batch adjustment prespecified before any claim of a conserved transport program, and their negative direction must be explained.

Of these five, the accelerated-aging test carries the most weight, because a failure there would raise questions about the probe itself as well as its transport, even though failure could also reflect normal-aging scope or species divergence.

\textbf{Design.} The study is cross-sectional and observational throughout. There is no perturbation, no longitudinal follow up, and no causal identification. Age associations can reflect cohort composition, technical variation, development, disease, or postmortem effects.

The human overall vector interval cannot distinguish no effect from the mouse frequentist estimate of minus 0.0137 standard deviations per tenth of lifespan, and it is reported as imprecise rather than as evidence of absence. The mouse lung cross-lineage marker leakage and Shannon entropy nulls are likewise imprecise rather than evidence of stability.

Fly and worm samples are pools, not individually tracked animals, so within-pool variation is not available to the inference. These arms cannot support claims of stability, protection, or species difference.

PsychAD and the public MSSM and HBCC cohorts contain exact-identifier-confirmed overlapping donors, so PsychAD analyses are not independent replication of the public cohorts. The MSSM to HBCC interneuron comparison uses different source banks.

Sampling location within the dorsolateral prefrontal cortex was not recorded: the Census carries no subregion or dissection-site field, the source study took one 25 mg piece per donor with no finer location, and the source authors themselves correct for dissection biases across brain banks. Because cell-type shares vary across cortical layers and grey-white matter domains, a shift in which part of the region was sampled could move a fraction without any change in the tissue, most of all for L6b neurons, which live in the deepest layer beside white matter.

Fractions measure shares of recovered nuclei, rather than shares of cells in the tissue. Nuclei were isolated from frozen tissue by homogenization, straining, ultracentrifugation and fluorescence sorting, then kept only above a 1,500-molecule floor, and each step loses nuclei differently by type. Because captured depth falls with age in MSSM neurons, more neuronal nuclei fall below the floor with age, so a fraction shift can reflect recovery rather than tissue composition; the total-cell refit adjusts for total captured nuclei but not for loss that hits one type more than another.

Annotation is fixed while marker expression changes with age, and excluded cell fractions differ by age in at least two datasets. Identity loss therefore cannot be excluded as an explanation for any affected composition result.

Cell turnover was not measured. Published turnover estimates vary widely by cell type \cite{ref76}, so no result is attributed to division history. No direct senescent-cell identification was performed; senescence gene sets \cite{ref77} are not interchangeable with the mature-silent ectopic endpoint.

\textbf{Power and precision.} Several follow-up nulls are weak because their cohorts are small: skin, pancreas, retina, and Tabula Sapiens 2.0 remainder tissues rest on five to nine donors. Several cohorts could not be analyzed at all: controlled-access skin and adipose data, a three-donor gut cohort, liver and heart cohorts with age brackets only, a muscle cohort whose file could not be downloaded, and a testis cohort with no barcode crosswalk. The Baylor lungs also remain untested, because the published atlas has no public cell labels.

The per-cell concentration tests were not run in mice. The mouse atlas holds only four animals at 18 months and four at 30 months, too few at 80 percent power to detect effects of the size seen in human heart and blood. The one mouse concentration-type test that did run, cross-lineage marker leakage in lung, was inconclusive: no cell type passed correction.

The MSSM brain null is powered at 80 percent for effects the size of those in the Gao et al. heart cohort (Genome Biology 2026) and larger, but not for effects the size of those in the Yazar et al. blood cohort, which would need approximately 453 donors, and the microglial rows are exploratory.

Several targeted follow-ups remain inconclusive rather than null. Gene coordination is unresolved in both follow-up cohorts, Gao et al. heart profile-cloud dispersion is underpowered relative to its technical floor, and Yazar et al. depth candidates, distinct from the untestable coordination types, were untestable. The Gao et al. heart reverse-transport arm (companion paper) lacked an up-direction component. The moderated mature interneuron intersection is unverified, because a check that compared re-estimated empirical-Bayes priors with the frozen values failed, so only the unmoderated intersection is claimed. Cleaned-signature empirical comparisons were confined to units with existing matched-null families. These restrictions limit inference and are not evidence of absence.

Mature drift estimates are imprecise, and no direct young-to-mature comparison establishes a young-to-mature transition. Power loss from the 30-plus restriction weakens mouse fraction signals below the passing bar and leaves the Gao et al. heart cohort inconclusive in several targeted tests, and many transport units (companion paper) are untestable.

\textbf{Confounding.} Depth, sequencing platform, and reference choice affect the measurements throughout. Platform and age are partly entangled in worm, and the worm vector effect changes size and statistical support with the reference age.

Residual batch confounding cannot be excluded even after adjustment. Pool and cohort effects were large in blood, and the human lung cohorts mix studies, sites, and sampling methods.

MSSM neuronal depth models adjust only for sex and use cells passing a 1,500-count eligibility filter. Postmortem interval, brain bank, RNA quality, processing batch, and technical principal components were unavailable in the input. The four units are nested, and postmortem and selection explanations remain unresolved. The finding is an age-associated captured-library-depth decline, not evidence of a biological change in transcriptional output.

The stress analysis lacks matched random-cell and non-stress-score removal controls, alternative-percentile tests, formal slope-change inference, and independent apoptotic markers. Removing the most stressed cells and refitting the models is score stratification only: it suggests a pattern but does not test a mechanism, and it is not evidence that the removed cells were dying. Neither the stress-score stratification step nor the cross-type localization step establishes survivor bias.

\textbf{Scope.} Cross-species effect sizes are standardized within each dataset. They are not directly comparable as measures of biological importance, because tissues, age windows, assays, annotation resolution, and lifespan coverage differ between species.

No progeroid or accelerated-aging model was included, so the transport test (companion paper) covers normal aging only. A signature derived from a fast-aging mouse might behave differently, and this paper cannot distinguish those cases.

Bulk tissue results mix composition shifts with within-cell change and carry postmortem confounding, as shown by the Genotype-Tissue Expression sensitivity analysis in the Supporting Information, where adjusting for manner of death and tissue breakdown cut significant-gene counts by more than half in several tissues. Bulk signature signals are therefore reported as bulk-tissue scope only, not as single-cell replication.

The primary pooled mature 577-test composition family combines four species under one joint Benjamini-Hochberg correction, but fly and worm rows use their own mature clocks measured in days (30 days and older in fly; 6 days and older in worm) rather than months in mouse (18 months and older) or years in human (30 years and older) and pool-level libraries rather than individual donors or animals. Pooling non-mammalian rows with mammalian rows shifts Benjamini-Hochberg ranks, so three human rows pass the pooled bar only through pooling (kidney cortex collecting duct epithelial cells, which fail total-cell and propeller checks, and MSSM GABAergic neurons and sst GABAergic cortical interneurons, which pass leave-one-donor-out but fail the total-cell refit (q 0.052 and 0.051)), none of which is placed among the primary rows. Propeller was corrected once across all 577 tests, so it is not a strict subset confirmation of the scan: it passes rows the scan does not pass, because it tests the own-share logit slope while the scan tests the slope relative to the cross-type mean and because it adjusts for total cells. No study-aware check is possible for fly or worm because each comes from a single study; the worm row was checked against sequencing platform instead and the fly rows against sex. Mouse limb-muscle macrophages were removed from the primary fraction list: a subtissue analysis shows the decline is a processing-batch artifact. The row was removed from the primary list only; its data are retained.

The pathway-level uniformity test gave 0 agree, 0 disagree, and 1,423 unclear of 1,423 rows, and counting directions without a significance threshold showed functions going opposite, so pathway-level uniformity is not supported either. The Tyshkovskiy et al. chronological and mortality clocks, the Dobner et al. pan-endothelial gene set, the Buckley et al. per-cell-type clocks, and the disease-associated microglia gene set were not benchmarked or tested for transport (companion paper); the transport failure covers only the fixed cleaned signature. The GTEx whole-blood positive transport was not tested for composition confounding.

Cleaned-signature membership and signs are estimator- and donor-sensitive. The cleaned signature is marrow-dominated, with most genes supported only by marrow. No rationale for the three-mouse and 50-cell eligibility floors is stated in the Methods, and no sensitivity analysis varies them. The cause of the size difference from the young-to-old signature is not established.

Batch and study adjustment changes the size of many apparent aging signals. Study-aware models attenuated the human lung fraction shifts to non-significance. Unadjusted results do not generally bound the adjusted effects from above, because adjustment can remove true signal or reverse signs. In heart and blood, depth slopes are near zero after batch adjustment, and the apparent between-donor widening in blood lost statistical support after pool residualization. Age-pool collinearity limits separation of technical and biological effects. Adjustment therefore changes the size of reported age signals, and the direction of that change is not always toward smaller effects. Gene-level counts show the size of the change: in the Yazar et al. blood cohort, pool adjustment removes 82.8 percent of age hits across the full age range (10,123 to 1,741) and cuts cross-cell-type concordance by more than half, and in the Perez et al. blood cohort, cohort adjustment removes more than 96 percent across the full age range (10,021 to 391 under the cohort-multihot model; 295 under the cohort-level model). Harries et al. and Peters et al., the two published signatures that survive batch adjustment, survive in blood only. Neither survivor passes in the Gao et al. heart cohort: Harries et al. pass 0 of 13 units, and Peters et al. pass 0 of 14 units.

Of these limits, three most constrain the primary claims: pooling species on different mature clocks qualifies the primary fraction count, the all-male old mouse group qualifies the signature, and the missing progeroid control leaves transport (companion paper) without a positive control.

\section*{Conclusions}

In heart and blood, per-cell expression concentrates on fewer genes instead of growing noisier; in brain it does not; microglia move the other way. Interneuron age effects replicate across two brain cohorts. From maturity onward, three MSSM associations passed the prespecified internal sensitivity checks: brain L6b glutamatergic neurons, oligodendrocytes, and oligodendrocyte precursor cells. None obtained corrected statistical significance in the three smaller independent follow-up cohorts. The precursor fall alongside the oligodendrocyte rise is consistent with precursor differentiation, though the paired pattern reaches significance in no replication cohort and no experiment here measures differentiation. Twenty fly cell types and one worm cluster pass every runnable check. Four mammalian rows stand with one disclosed check failure each.

Aging acts locally. Age effects agree within one tissue in mouse, fly, and worm but not human, and across tissues only in fly; mouse-human pairs go opposite more than chance. Pathway test: 0 agree, 0 disagree, 1,423 unclear of 1,423 rows. In the two blood cohorts, most per-gene age hits across the full age range lose statistical support after pool or cohort adjustment. Pool adjustment removes 82.8 percent of Yazar et al. hits, and cohort adjustment removes more than 96 percent of Perez et al. hits (cohort-multihot model; the cohort-level model gives 295 hits). Harries et al. and Peters et al., the two published signatures that survive batch adjustment, survive in blood only. Neither survivor passes in the Gao et al. heart cohort (Genome Biology 2026): Harries et al. pass 0 of 13 units, and Peters et al. pass 0 of 14 units. Whole-profile drift shows no significant slope in human, with equivalence not established, and is undecided in mouse. Test age claims from maturity onward, in single cells, with donor-level inference and prespecified batch adjustment, before calling any response shared.

\section*{Data Availability}

Analysis code and aggregate result tables are in the repository at https://github.com/Abolfazl-Alipour/agescape. Public data are the CELLxGENE Census (release 2025-11-08), Tabula Muris Senis, the Aging Fly Cell Atlas, GTEx version 8, SEA-AD, the Gao et al. heart cohort (GEO GSE290367), the Yazar et al. OneK1K blood cohort, and the Gao et al. worm atlas (GEO GSE229022). Controlled-access PsychAD donor-level values (Synapse syn52396927, pseudobulk resource syn62064518) are available from the source resource under its own terms and were not redistributed; only aggregate results are shared here. The results published here are in whole or in part based on data obtained from the AD Knowledge Portal (NIH-NIA, U24AG061340).

\section*{Funding}

This work received no external funding. The computational analyses were performed on the Kavox Labs computing infrastructure.

\section*{Competing Interests}

The author is the founder of Kavox Labs.

\section*{Ethics Statement}

This study performed no new human or animal work. All data analyzed are from published public cohorts and controlled access resources used under their own terms, as described in the Materials and Methods. No new human participants or animals were recruited, no interventions were performed, and no identifiable individual level data are reported. No ethics approval was required for this secondary analysis of de-identified data, and no approval number is claimed.

\section*{Supporting Information}

Supporting figures.

S1 Fig. Genes in the cleaned mature-to-old signature (1,914 genes), by number of supporting tissue-by-cell-type units. One tissue-by-cell-type unit is one mouse tissue-by-cell-type group, and the signature is built from mouse age effects from maturity to old age (18 to 30 months). 1,212 genes have support in exactly one group; 702 in two or more; 361 in three or more; 132 in five or more. The maximum is 11 tissue-by-cell-type units. The full distribution is 1 group 1,212 genes, 2 groups 341, 3 groups 163, 4 groups 66, 5 groups 48, 6 groups 27, 7 groups 24, 8 groups 18, 9 groups 9, 10 groups 5, and 11 groups 1. 57 genes have support in both directions, up in some groups and down in others. Conclusion: most signature genes rest on a single group, so the signature is not broadly shared across tissue-by-cell-type units. (figures-si/s1-multi-unit-support.pdf)

\begin{center}
\includegraphics[width=0.92\textwidth,height=0.75\textheight,keepaspectratio]{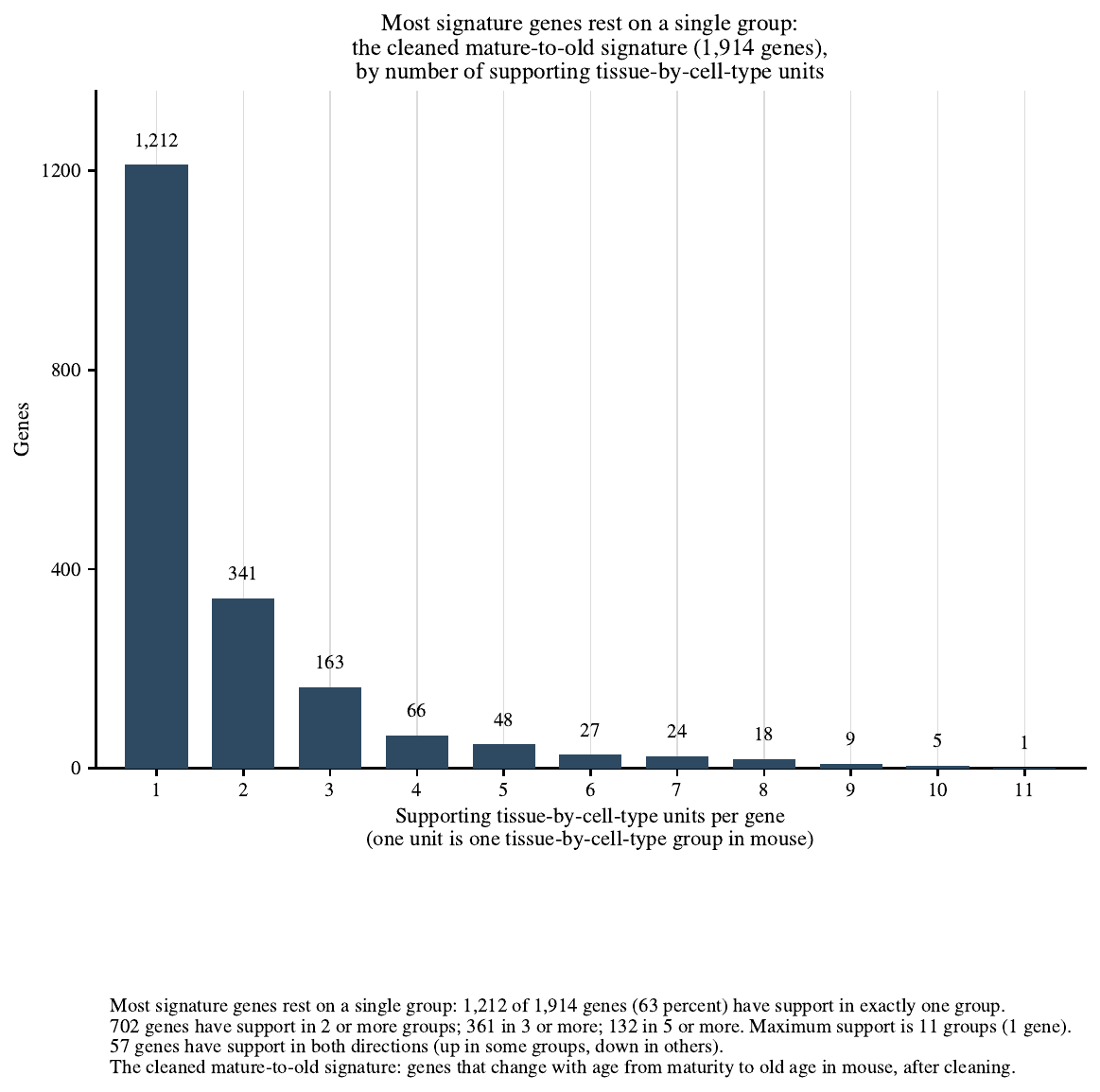}
\end{center}

S2 Fig. Mature-silent ectopic count: genes a cell expresses that its cell type keeps silent in mature cells, defined as genes detected in under 1 percent of mature cells of the target type at matched depth. Method: the count uses a depth-matched comparison, so its fall is not a depth artifact. The mature-silent ectopic count falls with age in both cohorts: Gao et al. heart cohort (Genome Biology 2026) slope minus 0.127 standard deviations (SD) per decade (95 percent interval minus 0.242 to minus 0.012, p 0.031, 103 donors) and the Yazar et al. blood slope minus 0.033 SD per decade (interval minus 0.054 to minus 0.011, p 0.0031, 919 donors). The 103 and 919 donors are the mature-silent ectopic count stratum donors; the selected mature donors are 109 in heart and 932 in blood (Figure 5). 981 is the full-range Yazar et al. total. Slopes are standard deviations per decade. Conclusion: the mature-silent ectopic count falls with age in heart and blood, opposite the off-program rise prediction. (figures-si/s2-ectopic-count.pdf)

\begin{center}
\includegraphics[width=0.92\textwidth,height=0.75\textheight,keepaspectratio]{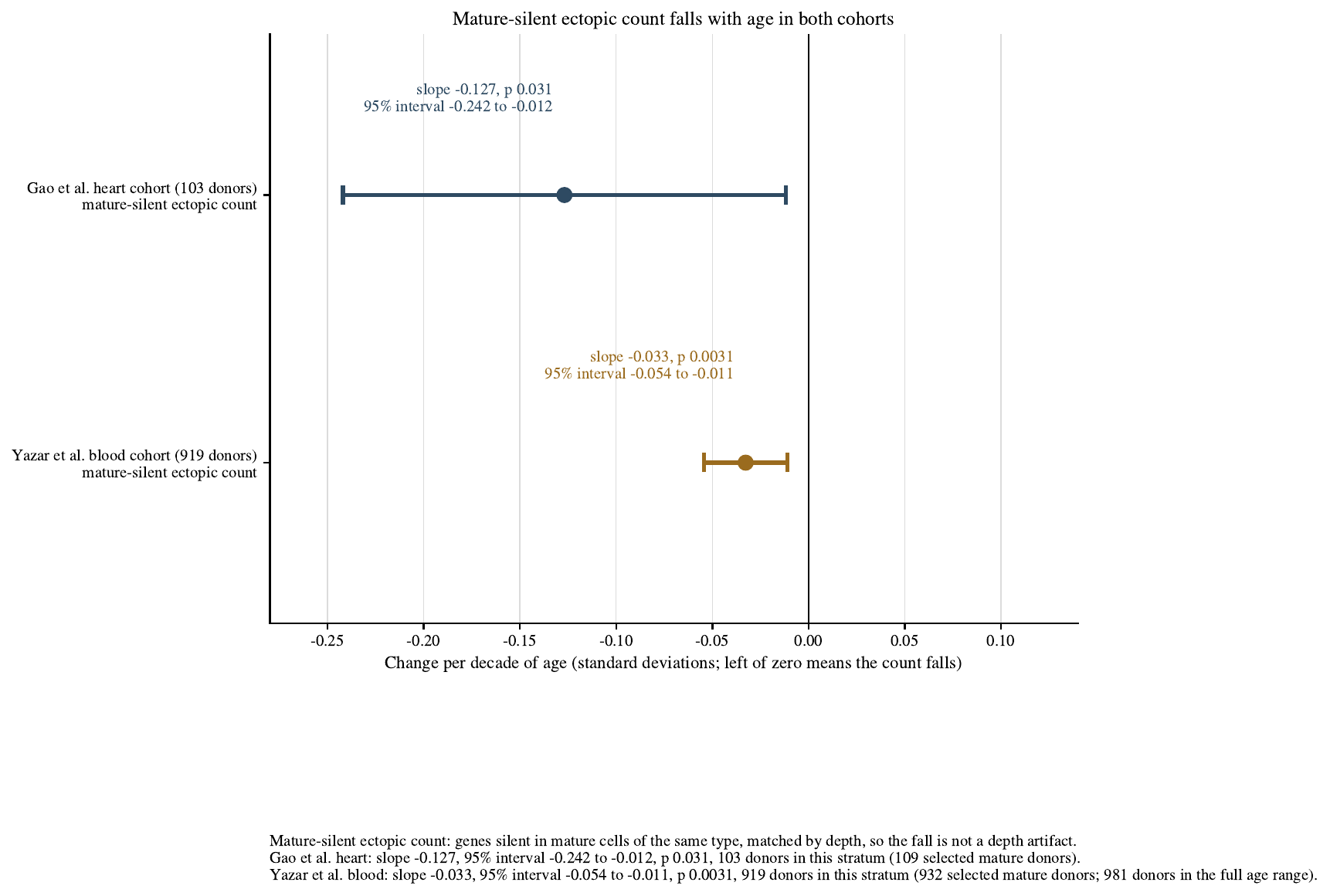}
\end{center}

S3 Fig. Between-donor distances shrink and within-donor spread falls with age in blood. Distance between donors is the Hellinger distance between two donors' expression profiles, where Hellinger distance is a distance between two expression profiles that is 0 when the profiles share the same gene shares and 1 when they share no genes. Method: slopes are change per decade in standard deviations (SD), fit on full-depth data from donors aged 30 years and older. In the Yazar et al. blood cohort (925 donors), the distance slope is minus 0.026 SD per decade (95 percent interval minus 0.037 to minus 0.015, p 3.55e-06) and the within-donor spread slope is minus 0.078 per decade (interval minus 0.098 to minus 0.057, p 1.97e-13). The Gao et al. heart cohort shows no clear change: distance slope minus 0.008 (p 0.77, 104 donors) and spread slope minus 0.062 (p 0.085, 105 donors). Conclusion: donors grow more alike, not more different, with age in blood, and within-donor spread falls too; heart shows no clear change. (figures-si/s3-between-subject-shrinkage.pdf)

\begin{center}
\includegraphics[width=0.92\textwidth,height=0.75\textheight,keepaspectratio]{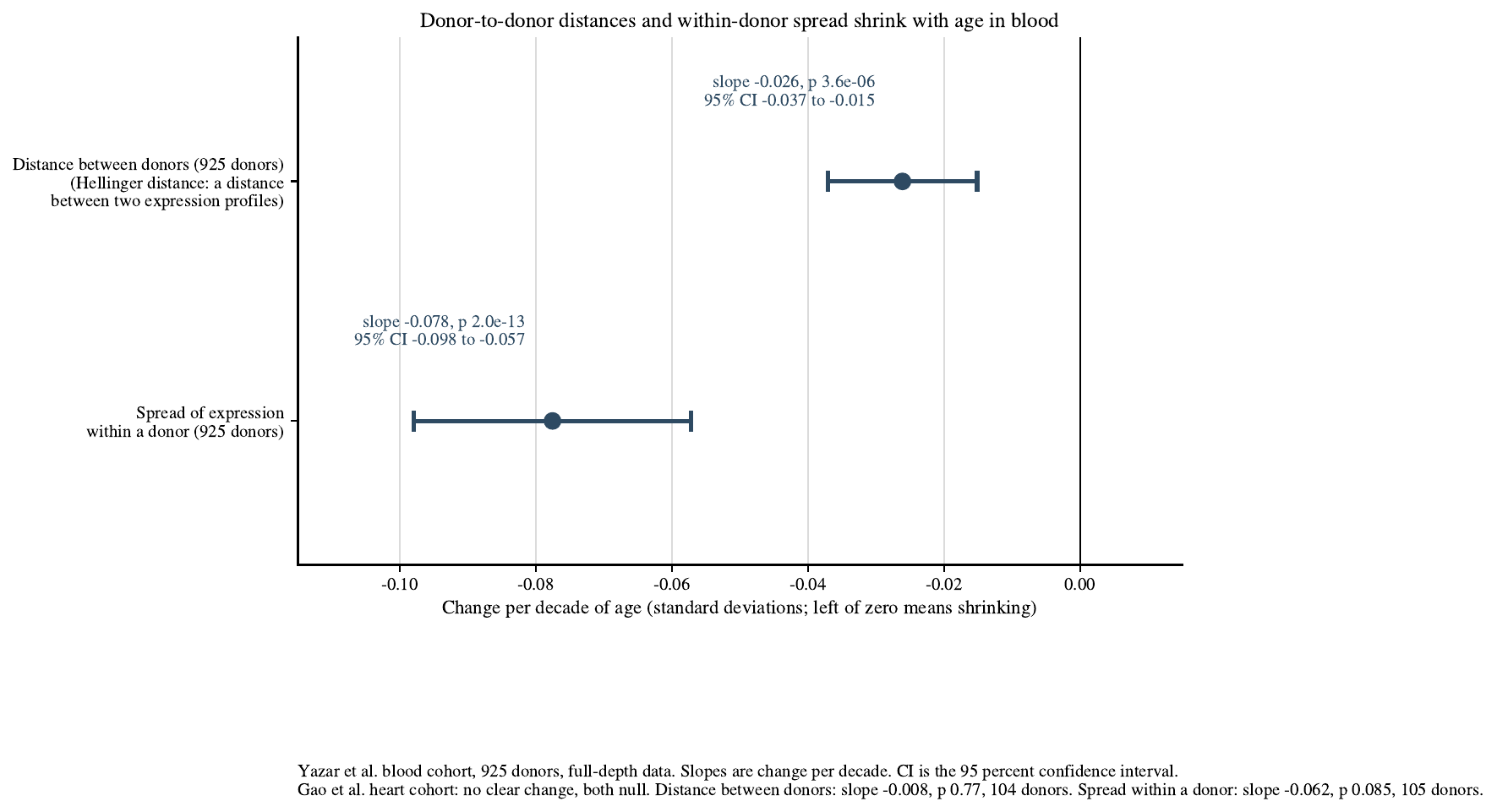}
\end{center}

S4 Fig. Four published aging signatures, tested in the Gao et al. heart cohort (Genome Biology 2026) and the Yazar et al. blood cohort. Method: each signature is scored in each cell group, and passing both tests means the age signal beats both the composite test and the matched-random test, a test against matched random gene sets. Results are shown before and after batch adjustment, which adjusts for processing batch. Harries et al. 2011 (6 genes) holds up: it passes both tests in 5 blood cell groups after batch adjustment and 7 before, of 17 Yazar et al. blood groups tested, and in 0 of 13 Gao et al. heart groups in either arm. Peters et al. 2015 (1,497 genes) holds up: it passes both tests in 16 blood cell groups, with and without batch adjustment, of 17 Yazar et al. groups, and in 0 of 14 Gao et al. heart groups in either arm. Sood et al. 2015 (150 probes) is lost with batch adjustment: 4 groups pass before adjustment (3 in the Gao et al. heart cohort, 1 in the Yazar et al. blood cohort), 0 after, including 0 of 14 in the Gao et al. heart cohort and 0 of 17 in the Yazar et al. blood cohort. de Magalhaes et al. 2009 (73 genes) gives no result: 0 groups pass both tests in either cohort, before or after adjustment. Conclusion: only Harries et al. and Peters et al. survive batch adjustment, and only in blood. Two cohorts and four signatures cannot support a claim about all published signatures. (figures-si/s4-published-signatures.pdf)

\begin{center}
\includegraphics[width=0.92\textwidth,height=0.75\textheight,keepaspectratio]{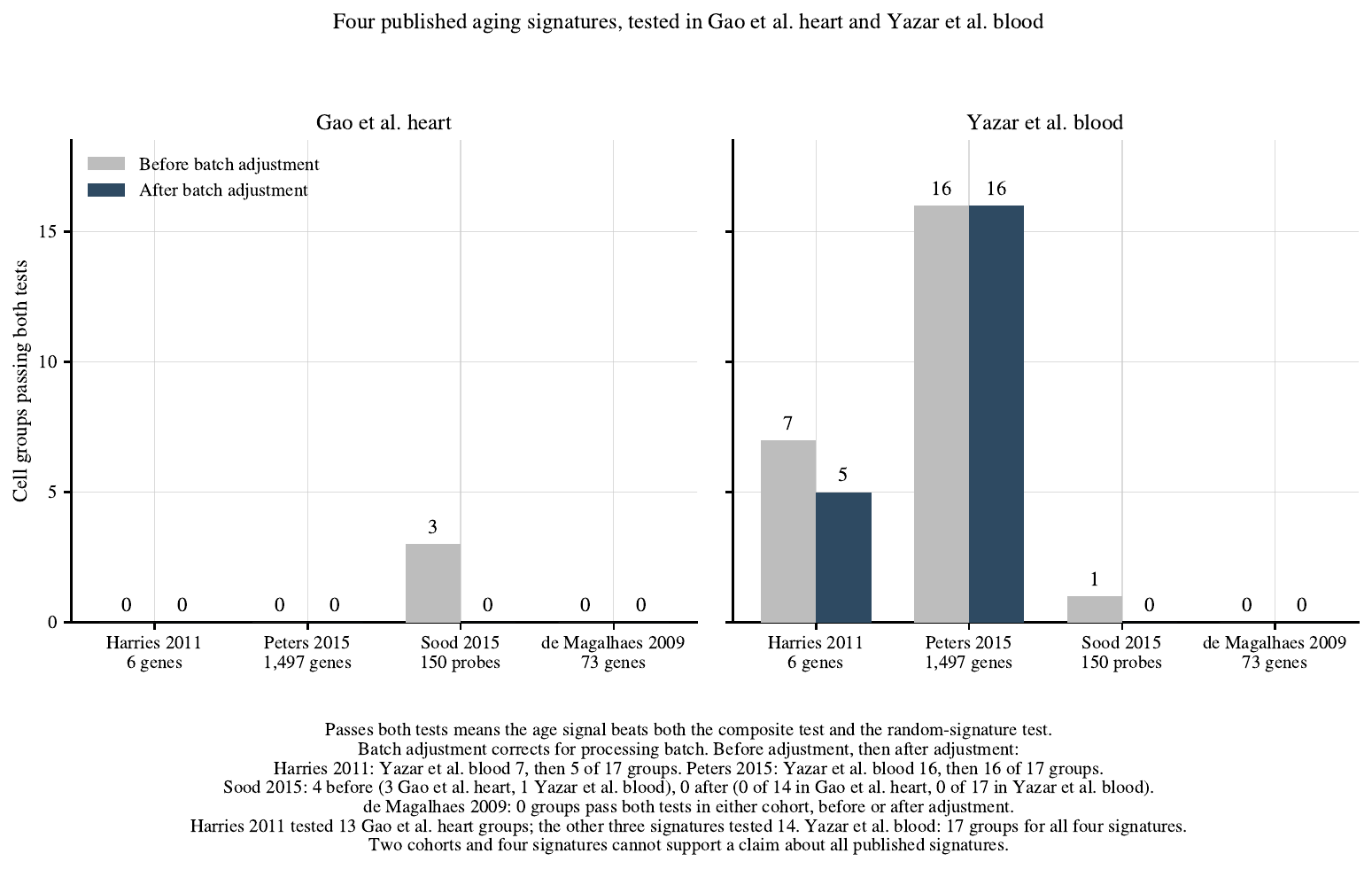}
\end{center}

S5 Fig. Age-signal agreement across cell types, observed versus a joint donor-permutation null, in mouse and human only. Method: each bar is the mean Pearson correlation of per-gene age slopes between cell types in one tissue or cohort. The null assigns one permuted age to each donor and shares it across all of that donor's cell types; it permutes ages, not genes. Error bars are the null 95 percent confidence intervals. Mouse within-tissue concordance passes the primary two-test family (mouse within-tissue and human within-cohort), with a false-discovery-rate-adjusted p value (q) of 0.0440: observed correlation 0.2105 against a null mean of 0.1465 (null interval 0.101 to 0.206, p 0.022). Mouse cross-tissue observed is 0.0604 against a null of 0.0297 (null interval 0.0006 to 0.0826, p 0.103); it is a separate scope and carries no q in the primary family. Human within-cohort observed is 0.1793 against a null of 0.2126 (null interval 0.154 to 0.286, p 0.815, q 0.815). The human result is null. Mouse uses 59 tissue-by-cell-type units and 14 mice; human uses 127 tissue-by-cell-type units, 416 donors, and 7 cohorts. Conclusion: age slopes agree across cell types within mouse tissues, but not across mouse tissues and not within human cohorts. (figures-si/s5-concordance.pdf)

\begin{center}
\includegraphics[width=0.92\textwidth,height=0.75\textheight,keepaspectratio]{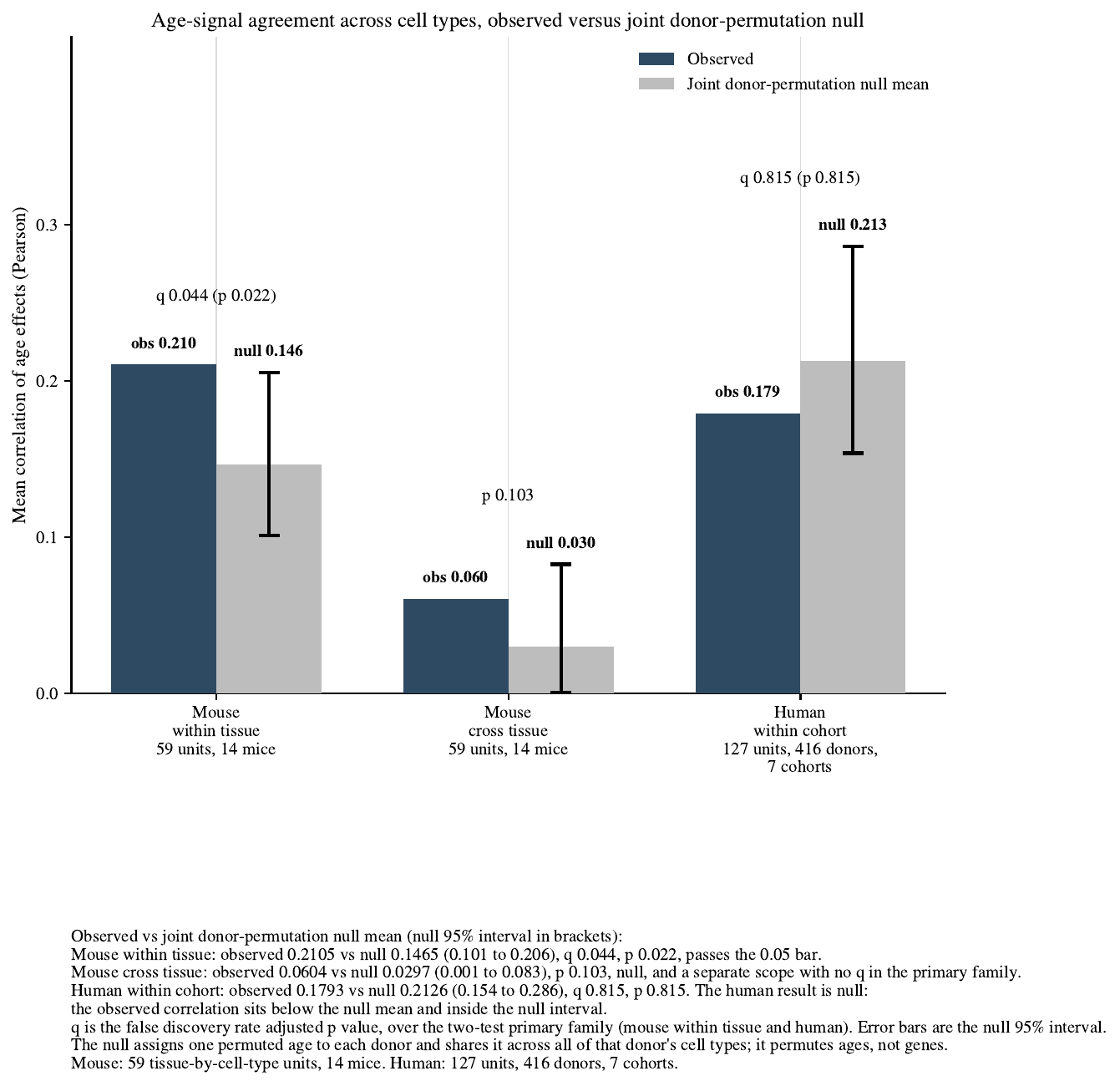}
\end{center}

S6 Fig. Mammalian subset of mature cell-type fraction slopes: all 399 mouse and human rows (114 mouse, 285 human), with the 13 mammalian rows (2 mouse, 11 human) that clear a false-discovery-rate-adjusted p value (q) below 0.05 under the primary pooled mature 577-test family highlighted (39 tests pass overall across mouse, human, fruit fly with 162 tests and 25 passes, and Caenorhabditis elegans (C. elegans) worm with 16 tests and 1 pass; the other 386 mammalian rows are shown in grey). Method: each point is one cell type's centered log-ratio (CLR) slope, a log scale for that type's share of cells, ranked within its own species panel by slope, 1 equals most negative. Mouse slopes are per month and human slopes are per year. The 13 highlighted rows, by rank in panel, are mouse rank 8 limb-muscle macrophage minus 0.143 per month (q 0.012) and rank 15 limb-muscle mesenchymal stem cell minus 0.100 (q 0.0081); human rank 6 lung club cell minus 0.080 per year (q 0.0042), rank 21 lung multiciliated epithelial cell minus 0.047 (q 0.012), rank 26 lung multiciliated columnar cell minus 0.038 (q 0.025), rank 51 Seattle Alzheimer's Disease Brain Cell Atlas (SEA-AD) L5 extratelencephalic projecting glutamatergic cortical neuron minus 0.021 (q 0.025), rank 77 Mount Sinai School of Medicine (MSSM) sst (somatostatin) GABAergic (gamma-aminobutyric acid-ergic) cortical interneuron minus 0.013 (q 0.047), rank 81 MSSM oligodendrocyte precursor cell minus 0.012 (q 0.0042), rank 82 MSSM GABAergic neuron minus 0.012 (q 0.029), rank 219 MSSM oligodendrocyte plus 0.017 (q 0.0045), rank 227 MSSM L6b (layer 6b) glutamatergic neuron plus 0.020 (q 0.0042), rank 237 lung conventional dendritic cell plus 0.023 (q 0.014), and rank 282 kidney cortex collecting duct epithelial cell plus 0.080 (q 0.041). Status: three pass every prespecified internal sensitivity check and stand as primary claims (L6b glutamatergic neurons, oligodendrocytes, and oligodendrocyte precursor cells, all MSSM brain); four stand with one disclosed check failure each (mouse limb-muscle mesenchymal stem cells fail propeller, q 0.155; SEA-AD L5 neurons, GABAergic neurons, and sst GABAergic cortical interneurons fail the total-cell refit, q 0.065, 0.052, and 0.051); one, mouse limb-muscle macrophages, is set aside as a processing-batch artifact; and four integrated lung rows and one kidney living-donor row (kidney cortex collecting duct epithelial cells) fail sensitivity checks and are not primary claims. Of the four standing rows, the two MSSM brain rows (GABAergic neurons and sst GABAergic cortical interneurons) pass mature propeller and leave-one-donor-out but fail the total-cell refit (q 0.052 and 0.051) and are not retained as primary. Conclusion: only three mammalian rows stand as primary claims, all in MSSM brain, and none replicated with corrected significance in smaller cohorts (Figure 8). (figures-si/s6-fraction-scan.pdf)

\begin{center}
\includegraphics[width=0.92\textwidth,height=0.75\textheight,keepaspectratio]{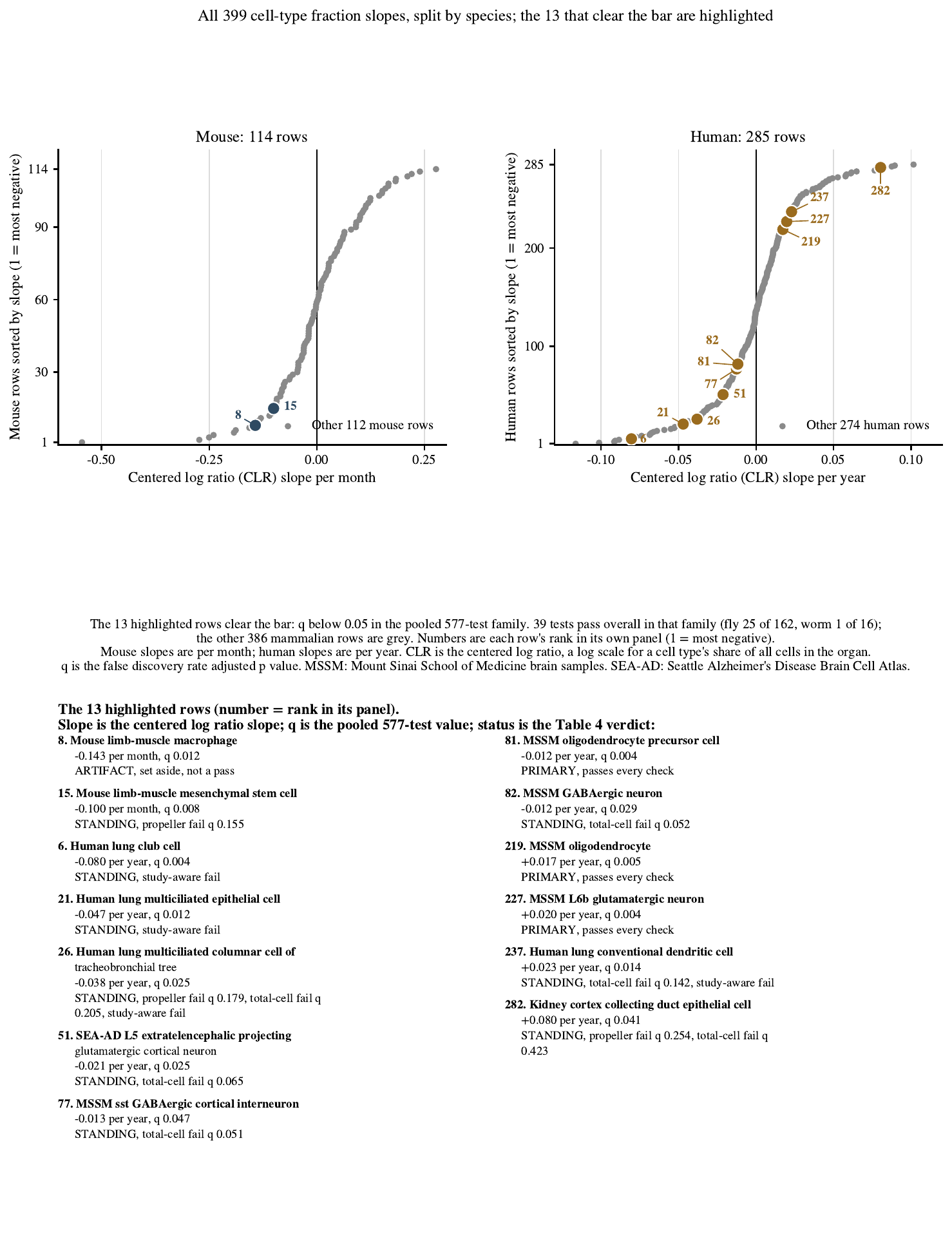}
\end{center}

Appendix A. Young-reference comparisons.

Young-reference comparisons are reported here only, so that reference dependence is visible. They are not used as evidence in the main text, which uses mature references throughout.

The earlier 139-gene signature was derived from mouse differential expression across the full young-to-old range, so its membership reflects young-versus-mature contrast as well as mature-to-old change. It contained 89 up-regulated and 50 down-regulated genes after technical and biotype filtering, with 118 mapping one-to-one to human. Signature derivation was method-sensitive. Moderated weighted least squares called 151 genes, DESeq2 called 312, and unmoderated weighted least squares called one across the same 17 mouse units. In leave-one-donor-out refits, 310 of 765 gene-by-unit instances changed sign. It is therefore one method-dependent gene set, not a fixed biological program. Its transport results, computed on the full age range, were three composite passes in 252 tests: Mount Sinai (MSSM) layer 2/3 neurons (q = 0.0208), MSSM oligodendrocytes (q = 0.0346), and PsychAD layer 3 to 5 intratelencephalic neurons (q = 0.0208). In the 2,000-draw matched-null analysis, MSSM oligodendrocytes passed both tests (composite q = 0.0346; empirical q = 0.0105). The signature also transported in heart endocardium (plus 0.0879 per decade, q = 0.0150) and five blood cell types after batch adjustment on the full range.

This record gives the full-range published-signature benchmark, scored from young to old. It is not a mature-to-old result. The main text reports the mature rerun, which scores donors aged 30 and older only. Harries et al. 6-gene passed both tests in 4 of 17 Yazar et al. blood units after batch adjustment, and in 7 of 17 before adjustment. Its pooled all-cells slope was plus 0.182 per decade, with composite q = 1.009e-56, empirical q = 0.01274, and N = 981. Peters et al. 1,497-gene passed both tests in 16 of 17 Yazar et al. blood units after batch adjustment. Its pooled all-cells slope was plus 0.09345 per decade, with composite q = 3.192e-45, empirical q = 0.0005664, and N = 981. Sood et al. 150-probe passed both tests in 1 of 14 Gao et al. heart units after batch adjustment, and in 0 of 17 Yazar et al. blood units. The one Gao et al. heart unit was Adipocyte, with slope plus 0.1807 per decade, composite q = 0.003978, empirical q = 0.006997, and N = 46. Before adjustment, Sood et al. passed in 1 Gao et al. heart unit and in 0 Yazar et al. blood units. Harries et al. and Peters et al. passed in no Gao et al. heart unit in either arm. de Magalhaes et al. 73-gene passed in no unit in any arm in either cohort. The full-range verdict was DOES NOT PROVE: 3 signatures survived, 0 were lost with batch adjustment, and 1 had no majority category.

The mouse drift estimate of plus 0.1028 standard deviations per 10 percent of maximum lifespan used young references (p = 0.000004). Against an 18-month reference, the unrestricted estimate was plus 0.0072 (95 percent interval minus 0.0270 to plus 0.0415, p = 0.67), but that estimate uses all 23 mice aged 1 to 30 months and is a mixed-age comparator, not a mature estimate. The restricted mature estimate is reported in the main text. The human full-range vector effect was plus 0.0365 standard deviations (p = 0.2218), with a 95 percent interval of minus 0.0221 to plus 0.0951. The mouse minus human interaction was minus 0.0663 unadjusted (p = 0.0515; bootstrap p = 0.072) and minus 0.0447 after depth adjustment (p = 0.0051; bootstrap p = 0.03). The full-range Bayesian refits gave a mouse depth-adjusted posterior mean of plus 0.0782 per 10 percent of maximum lifespan (94 percent interval plus 0.0399 to plus 0.1163, probability of a positive effect 0.999) and a human depth-adjusted posterior mean of plus 0.0133 (interval minus 0.0081 to plus 0.0344, probability 0.88).

Full-range survivor-bias test. Before restriction to the mature window, the mouse share-loss versus signed-drift slope correlation was plus 0.250 (Pearson r, p = 0.0498, N = 62). The mature-window value, minus 0.057 (p = 0.689, N = 51), is reported in the main text.

Full-range concordance was mouse within-tissue plus 0.1855 against a null mean of plus 0.1378 (p = 0.0440) across 78 units and 22 mice, which did not survive correction across the four primary species tests (q = 0.0586). Mouse cross-tissue was plus 0.0362 against plus 0.0231 (p = 0.153). Human was plus 0.1891 against a null mean of plus 0.2076 (p = 0.7003) across 131 units and 480 donors (the vector analysis in Table 1 uses 479 donors; one additional donor meets concordance eligibility). Fly was plus 0.2191 against plus 0.0384 (p = 0.001). Worm was plus 0.3718 against plus 0.1841 (p = 0.003).

Full-range interneuron replication, shown here as context, gave genome-wide Mount Sinai (MSSM)-to-Human Brain Collection Core (HBCC) correlations of 0.7217 for VIP, 0.6839 for parvalbumin, and 0.7614 for somatostatin, with same-direction counts of 76, 66, and 249 genes passing false discovery rate in both cohorts. Empirical-Bayes moderation gave similar overlaps of 77, 65, and 239 genes, with block-permutation p = 0.001 for each subtype. The six genes shared across all three subtypes under moderation were FBN1, GABRB1, IGF1R, PHF3, TRMT11, and ZBTB16. The mature result, with one shared gene on the unmoderated test, is reported in the main text.

Full-range naive CD4 dispersion calibration. In the full-range analysis, finite-cell-count calibration accounts for 66.4 percent (0.000302 per decade) of the naive CD4 residual-dispersion primary slope, leaving a remaining slope of 0.000153 per decade (p = 0.0469), and 0.000131 per decade (p = 0.0818, null) after depth adjustment. The Long re-analysis is reported in the main text.

The young-reference cross-lineage marker leakage depth sweep in mouse lung with markers built from 1- and 3-month-old mice is tabulated below (Table 6). Effects are per 15 months. No depth produced a significant positive global cross-lineage marker leakage association, and the full-depth minimum detectable effect at 80 percent power was 0.6191 standard deviations.

{\scriptsize\begin{longtable}{lllllll}
\caption{Young-reference cross-lineage marker leakage depth sweep in mouse lung. Effects are per 15 months.}\label{tab:depthsweep}\\
Depth & Cross-lineage marker leakage effect & 95 percent CI & p value & Shannon entropy effect & 95 percent CI & p value \\

\hline

500 UMIs & +0.2537 & -0.2237 to +0.7311 & 0.2751 & -0.0716 & -0.4992 to +0.3559 & 0.7260 \\

1,500 UMIs & +0.2438 & -0.2349 to +0.7225 & 0.2948 & -0.0789 & -0.5135 to +0.3557 & 0.7041 \\

3,000 UMIs & +0.1726 & -0.3506 to +0.6958 & 0.4928 & +0.0080 & -0.4144 to +0.4304 & 0.9683 \\

Full depth & +0.1743 & -0.3557 to +0.7044 & 0.4940 & -0.0906 & -0.5517 to +0.3704 & 0.6812 \\

Full depth, lib. size adj. & +0.1590 & -0.3358 to +0.6539 & 0.5038 & -0.0602 & -0.3522 to +0.2318 & 0.6668 \\

\end{longtable}}

Nonlinear age models and annotation stability were assessed on the full age range and are reported here as context. Nonlinear models used a fixed three degree of freedom cubic B spline. MSSM had two linear false discovery rate hits and no nonlinear hits in the vector analysis, and six linear hits and one nonlinear hit in the composition analysis. Integrated lung had two linear composition hits and no nonlinear hits. These results should not be summarized as confirmation of linear age effects, because nonlinearity and cohort-specific age coverage can change individual conclusions. No per-cell annotation confidence probability was available in the mouse or public human inputs. Age-related differences in excluded or unassigned cells were detected in integrated human lung (Spearman rho = +0.4334, q = 0.0251 across 48 donor ages) and in mouse pancreas (rho = +1.0 across four age groups, a result with only four groups that should not be generalized). A fixed canonical marker analysis found eight false-discovery-rate-significant changes across 187 tests, seven in human and one in mouse, including increased microglial C1QA in MSSM (slope +0.00522 log counts per 10,000 per year, q = 0.000280) and decreased mouse cardiac fibroblast COL1A1 (slope -0.0397, q = 0.00617). These findings do not demonstrate identity loss, because marker expression can change without loss of cell identity. They do mean that identity loss cannot be excluded as an explanation for any affected composition result.

Appendix B. Follow-up cohorts. Donor counts and results for every follow-up cohort. Results are stated per cohort and test family; blocked cohorts were not analyzed. Rows for the Gao et al. heart cohort, the Yazar et al. blood cohort, the Perez et al. blood cohort, HRCA retina, GTEx bulk, retinal pigment epithelium, and PBMC report mature 30-plus results. Their transport results are reported in full in the companion paper. Other rows report results from their original age ranges because those cohorts were not retested at 30-plus.

{\scriptsize\setlength{\tabcolsep}{3pt}\begin{longtable}{p{0.24\textwidth}p{0.20\textwidth}p{0.12\textwidth}p{0.36\textwidth}}
\caption{Follow-up cohorts. Results are stated per cohort and test family.}\label{tab:followup}\\
Cohort & Accession & Donors & Result \\ \hline
\endfirsthead
Cohort & Accession & Donors & Result \\ \hline
\endhead
Skin, Sole-Boldo & GSE130973 & 5 & Pericyte fraction shift; 0 gene hits; signature null \\ \hline
Skin fibroblasts, bulk & GSE307377 & 9 & 0 gene hits; signature null \\ \hline
Skin, Zou & HRA000395 & 9 & Blocked: controlled access \\ \hline
Pancreas, Enge & GSE81547 & 8 & 0 gene hits; alpha flag fragile, not a finding \\ \hline
Bone marrow, Adelman, bulk sorted & GSE104406 & 19 (of 20 samples) & 72 gene hits, sex-confounded; signature null \\ \hline
Bone marrow, Safina & GSE302126 & 9 & Pooled signature explained by composition \\ \hline
Retina, Yan & GSE148077 & 6 (of 7 donors) & 0 gene hits; fraction shift is dissection variation \\ \hline
Retinal pigment epithelium, bulk & GSE159435 & 13 & 2 gene hits; signature negative, survives under the cleaned signature \\ \hline
Retina cohort & HRA014708, Figshare matrices & 12 & Concordance flag, answered by retina atlas \\ \hline
Retina atlas, HRCA & CELLxGENE Single cell atlas of the human retina & 86 macular, 50 peripheral & Transport: see the companion paper; concordance null \\ \hline
Adipose stem cells & GSE276163, GSE276164 & 6 & Blocked: label swaps, passaged cells \\ \hline
Adipose, Zhou & HRA001279 & 14 & Blocked: controlled access \\ \hline
Gut & GSE185224 & 3 & Blocked: too few donors \\ \hline
Liver & GSE210077 & 40 samples & Blocked: age brackets only \\ \hline
Liver, SenNet & Portal & 43 & Blocked: protected data \\ \hline
Heart, Kanemaru & CELLxGENE & 25 & Blocked: age brackets only \\ \hline
Heart, Gao et al. & GSE290367 & 117 & Transport: see the companion paper; 0 fraction shifts \\ \hline
Blood, OneK1K & GSE196830 & 981 & Transport: see the companion paper. \\ \hline
Blood, Perez et al. & GSE174188 & 99 & Transport: see the companion paper; 61 mature donors \\ \hline
PBMC, Zhu et al. \cite{ref78} and Thomson et al. \cite{ref48} & GSE213516, GSE214546 & 10 and 20 at 30-plus & Transport: see the companion paper; Thomson et al. CD8 naive share falls \\ \hline
Tabula Sapiens 2.0 remainder & GSE306755 & 9 & 0 genes pass in 688,294 tests \\ \hline
GTEx bulk & Open portal & 17,382 samples & Transport: see the companion paper. \\ \hline
Muscle, Kedlian & E-MTAB-13874 & 17 & Blocked: download stalled, brackets only \\ \hline
Testis, Cui & n/a & n/a & Blocked: no barcode crosswalk \\ \hline
\end{longtable}}

Appendix C. Datasets not analyzed. Datasets not analyzed: Zou skin and Zhou adipose (controlled access), Burclaff gut (three donors), GSE210077 liver and Kanemaru heart (age brackets only), Kedlian muscle (file download stalled and five-year age brackets only), Cui testis (no barcode crosswalk), and the Baylor lungs of GSE281219 (no public cell labels).

\end{document}